\documentclass[prd,preprint,superscriptaddress,nofootinbib,showpacs]{revtex4-2}

\usepackage[english]{babel}

\usepackage[utf8]{inputenc}
\usepackage{amsmath,amssymb}
\usepackage{bbold}
\usepackage{slashed}
\usepackage{subfigure}
\usepackage[colorlinks=true,
breaklinks=true,
urlcolor=blue,
citecolor=blue]{hyperref}
\usepackage[usenames,dvipsnames]{color}
\usepackage{appendix}   
\usepackage{braket,bm}
\usepackage{multirow}
\usepackage{enumitem}
\usepackage{color}
\usepackage{cancel}
\usepackage{dsfont}
\usepackage{orcidlink}
\usepackage{array}
\usepackage{indentfirst}
\usepackage{bbm}
\usepackage{epstopdf}
\usepackage{graphicx}
\usepackage{float}
\usepackage{booktabs}
\usepackage{caption}

\DeclareCaptionLabelFormat{figprefix}{FIG.#2.} 
\allowdisplaybreaks          

\AtBeginDocument{}

\begin{document}

\title{Light-meson properties in a thermodynamically constrained holographic QCD model}

\author{Wen-Yuan Peng}
\affiliation{School of Physics and Electronics, Hunan University, Changsha 410082, China}
\affiliation{Hunan Provincial Key Laboratory of High-Energy Scale Physics and Applications, Hunan University, Changsha 410082, China}

\author{Jin-Yang Shen}
\affiliation{School of Physics and Electronics, Hunan University, Changsha 410082, China}
\affiliation{Hunan Provincial Key Laboratory of High-Energy Scale Physics and Applications, Hunan University, Changsha 410082, China}

\author{Zhen Fang}
\affiliation{School of Physics and Electronics, Hunan University, Changsha 410082, China}
\affiliation{Hunan Provincial Key Laboratory of High-Energy Scale Physics and Applications, Hunan University, Changsha 410082, China}

\begin{abstract}
We construct a thermodynamically constrained improved soft-wall holographic framework based on an Einstein--dilaton gravitational background. By adopting a suitable dilaton potential and numerically solving the background field equations, we obtain a QCD equation of state at vanishing chemical potential in good agreement with lattice results. Within this background, we employ the improved soft-wall AdS/QCD model to calculate the mass spectra and decay constants of pseudoscalar, vector, and axial-vector mesons, as well as the transition form factor of the neutral pion. The resulting predictions are in good agreement with experimental data. To improve the description of the scalar meson spectrum, we further refine the soft-wall sector by introducing a $z$-dependent quartic coupling for the bulk scalar field and modifying its five-dimensional mass term. These modifications allow for a simultaneous description of the pseudoscalar, scalar, vector, and axial-vector meson spectra within a unified holographic framework.
\end{abstract}

\maketitle
\newpage

\section{Introduction}

Quantum chromodynamics (QCD), as the fundamental theory of the strong interaction, can be treated perturbatively at high energies due to asymptotic freedom~\cite{Gross:1973id,Politzer:1973fx,Wilczek:2005az}. However, in the low-energy regime, the coupling becomes strong and the conventional perturbative expansion breaks down. As a consequence, a number of essential phenomena, including hadron spectra, spontaneous chiral symmetry breaking, and the phase structure of QCD at finite temperature and density, remain difficult to address from first principles in a systematic and controlled manner~\cite{BMW:2008jgk,Nambu:1961tp,Goldstone:1961eq,Pisarski:1983ms,Laermann:2003cv,Ding:2015ona,Fukushima:2010bq,Fischer:2018sdj}. Therefore, the development of reliable nonperturbative approaches to explore the low-energy dynamics of QCD is of central importance.

At present, several theoretical frameworks have been employed to investigate nonperturbative QCD. Lattice QCD, as a first-principles method, has achieved remarkable success in describing thermodynamic properties at vanishing or small chemical potential~\cite{Aoki:2006we,Borsanyi:2010cj,Bazavov:2011nk,Bhattacharya:2014ara,Borsanyi:2013bia,HotQCD:2014kol}. However, its extension to finite baryon density is hindered by the notorious sign problem, which severely limits its applicability in dense matter~\cite{Muroya:2003qs,Stephanov:2004wx}. Effective field theories provide controlled descriptions based on symmetry principles and low-energy expansions, but their predictive power is typically restricted to a limited energy range and depends on truncation schemes~\cite{Hatsuda:1994pi,Gasser:1984gg,Weinberg:1978kz,Scherer:2002tk,Bernard:2007zu}. Functional approaches such as Dyson-Schwinger equations also provide complementary nonperturbative information, but they rely on truncation schemes and model inputs~\cite{Fischer:2018sdj}. These limitations highlight the need for alternative theoretical frameworks capable of providing a more comprehensive description of strongly coupled QCD.

Over the past few decades, the holographic approach based on the anti-de Sitter/conformal field theory (AdS/CFT) correspondence has provided a novel framework for investigating strongly coupled gauge theories~\cite{Maldacena:1997re,Gubser:1998bc,Witten:1998qj,Aharony:1999ti,Erdmenger:2007cm}. This duality relates a weakly coupled gravitational theory in higher dimensions to a strongly coupled quantum field theory in lower dimensions, thereby allowing nonperturbative problems in quantum field theory to be addressed through classical gravity calculations in appropriate limits. Inspired by this correspondence, a variety of holographic QCD (AdS/QCD) models have been developed~\cite{DaRold:2005mxj,Erlich:2005qh,Karch:2006pv,Kruczenski:2003be,Sakai:2004cn,Sakai:2005yt}. By incorporating bulk fields that encode the relevant symmetries of QCD into a five-dimensional gravitational background, these models provide a unified framework for describing various aspects of low-energy hadron physics.

Within the bottom-up approach to holographic QCD, the hard-wall and soft-wall models constitute two prototypical realizations~\cite{DaRold:2005mxj,Erlich:2005qh,Karch:2006pv}. The hard-wall model introduces an infrared cutoff in AdS space, providing a simple framework for implementing chiral symmetry breaking and capturing basic features of low-energy hadron physics. However, it fails to reproduce the linear Regge behavior observed in the meson spectrum, as the squared meson masses increase quadratically with the radial excitation number. To overcome this limitation, the soft-wall model incorporates a background dilaton field with a quadratic profile in the infrared (IR), thereby successfully generating linear Regge trajectories in agreement with experimental observations~\cite{Karch:2006pv,Gherghetta:2009ac}. Nevertheless, in the standard soft-wall framework, the implementation of chiral symmetry breaking is closely tied to the dilaton background. In particular, the vacuum expectation value (VEV) of the bulk scalar field is typically constrained by the prescribed background profile, making it difficult to disentangle spontaneous and explicit chiral symmetry breaking~\cite{Gherghetta:2009ac}. Consequently, although the hard-wall and soft-wall models capture different essential features of QCD, developing a unified and self-consistent framework that simultaneously accommodates linear confinement and a realistic description of chiral symmetry breaking remains an open challenge.

To address these issues, various extensions and improvements of the soft-wall AdS/QCD model have been proposed~\cite{Fang:2016uer,Cui:2013xva,Fang:2016nfj,Colangelo:2008us,Sui:2010ay,Kelley:2010mu,Li:2012ay,Fang:2019lmd,Li:2013oda,Chelabi:2015gpc,Fang:2018vkp,Bartz:2014oba,Chelabi:2015cwn,Li:2016gfn,Bartz:2016ufc,Chen:2018vty,Fang:2021ucy}. In particular, these studies have shown that meson spectra, decay constants, and the chiral phase structure of QCD can be described within a more unified holographic framework. More recently, holographic models incorporating two- and 2+1-flavor dynamics, axial anomaly effects, and applications to compact stars have further extended the scope of holographic investigations of QCD and enriched our understanding of its phase structure~\cite{Liu:2023pbt,Shen:2025yrn,Liu:2024efy,Shen:2025zkj,Liu:2026cpr}. Beyond the study of hadron spectra and QCD thermodynamics, holographic approaches have also been employed to investigate electromagnetic properties of hadrons, including the transition form factors of pseudoscalar mesons~\cite{Grigoryan:2007wn,Brodsky:2011xx,Zuo:2011sk,Grigoryan:2008up,Leutgeb:2019zpq,Colangelo:2023een,Cappiello:2010uy}.

The electromagnetic structure of hadrons provides an important probe of their internal dynamics. In particular, the transition form factor (TFF) of pseudoscalar mesons, which characterizes their coupling to two electromagnetic currents, plays a crucial role in evaluating the hadronic light-by-light scattering contribution to the anomalous magnetic moment of the muon~\cite{Hoferichter:2014vra,Melnikov:2003xd,Jegerlehner:2009ry,Knecht:2001qf,Nyffeler:2016gnb,Masjuan:2017tvw,Hoferichter:2018kwz,Bijnens:2016hgx,Aoyama:2020ynm}. Considerable progress has also been made in holographic studies of pseudoscalar-meson TFFs and their contributions to HLbL scattering~\cite{Hong:2009jv,Cappiello:2010uy,Leutgeb:2019zpq,Colangelo:2023een,Shen:2026bko}. Experimental measurements from CELLO, CLEO, BaBar, Belle, and BESIII provide important constraints on theoretical predictions for these observables~\cite{CELLO:1990klc,CLEO:1997fho,BaBar:2009rrj,Belle:2012wwz,Redmer:2018uew}. Therefore, a unified holographic description of both hadron spectra and electromagnetic observables provides a stringent test of the consistency and predictive power of the underlying model.

A further important aspect of developing a unified holographic framework is to incorporate the thermodynamic properties of QCD. Holographic models based on the Einstein-dilaton or Einstein-Maxwell-dilaton system have been shown to reproduce the equation of state obtained from lattice QCD with good accuracy~\cite{Gubser:2008ny,DeWolfe:2010he,Gursoy:2007cb,Cai:2012xh,He:2013qq,Critelli:2017oub,Gursoy:2009jd,Li:2011hp,Gursoy:2007er,Yang:2014bqa,Rougemont:2015oea}. However, in most existing studies, the gravitational background and hadronic dynamics are treated separately, making it difficult to achieve a unified description of QCD thermodynamics and hadronic observables. It is therefore desirable to develop a self-consistent holographic framework that connects the thermodynamic properties of QCD with the spectra and electromagnetic properties of hadrons.

In this work, we construct such a framework by combining an Einstein-dilaton system with an improved soft-wall AdS/QCD model. By choosing an appropriate dilaton potential and numerically solving the background field equations, we obtain a thermal background whose equation of state at vanishing chemical potential is in good agreement with lattice QCD results. Based on this background, we systematically investigate the light-meson sector, calculating the mass spectra and decay constants of pseudoscalar, vector, and axial-vector mesons. We further study the transition form factor of the neutral pion in the same fixed-background setup, considering both single-and double-virtual kinematic configurations, and obtain results in good agreement with experimental data. However, the resulting model does not provide a satisfactory description of the scalar meson spectrum. To address this limitation, we further refine the soft-wall sector by introducing a $z$-dependent quartic coupling for the bulk scalar field and modifying its five-dimensional mass term. After refitting the model parameters, we achieve a simultaneous description of the mass spectra in the pseudoscalar, scalar, vector, and axial-vector meson sectors.

This paper is organized as follows. In Sec.~II, we introduce the holographic background and discuss its thermodynamic properties, including the equation of state and its comparison with lattice QCD results. In Sec.~III, we construct the improved soft-wall AdS/QCD model on this background and study the spectra and decay constants of pseudoscalar, vector, and axial-vector mesons. In Sec.~IV, we compute the neutral pion TFF within the same framework and analyze its behavior in different kinematic configurations. In Sec.~V, we further fit the scalar meson spectrum by introducing a $z$-dependent quartic coupling and a modified 5D mass. Finally, we summarize our results and discuss possible future directions in Sec.~VI.

\section{Holographic setup and equation of state}

In the five-dimensional holographic QCD model, the total action is decomposed into gravitational and matter contributions:
\begin{equation}
S = S_G + S_M,
\end{equation}
where $S_G$ describes the gravitational background, while $S_M$ represents the flavor matter sector, which is responsible for describing low-energy hadronic properties, including the meson spectrum.

At vanishing chemical potential, the Abelian gauge field is set to zero, and the background dynamics is governed by the Einstein-dilaton system. In the Einstein frame, the gravitational action takes the form
\begin{equation}
S_G=\frac{1}{2\kappa_5^2}\int d^5x \sqrt{-g_E}\left[R_E-\frac{4}{3}(\partial\phi)^2-V_E(\phi)\right],
\label{eq:SG}
\end{equation}
where $\kappa_5$ is the five-dimensional gravitational coupling, related to the five-dimensional Newton constant by $\kappa_5^2=8\pi G_5$. Here, $V_E(\phi)$ denotes the dilaton potential, for which we adopt the following form~\cite{Gubser:2008ny}:
\begin{equation}
V_E(\phi)
=\frac{1}{L^2}\left(-12\cosh(\gamma\phi_c)+b_2\phi_c^2+b_4\phi_c^4\right),
\label{eq:VE}
\end{equation}
with $\phi_c = \sqrt{8/3}\,\phi$. The parameter $L$ represents the radius of the asymptotically AdS$_5$ spacetime and is set to unity throughout the subsequent calculations.

The quadratic coefficient $b_2$ is constrained by the standard AdS/CFT mass-dimension relation and is given by
\begin{equation}
b_2=6\gamma^2+\frac{\Delta(\Delta-4)}{2},
\label{eq:b2relation}
\end{equation}
where $\Delta$ denotes the scaling dimension of the operator dual to the bulk dilaton field. In the present work, we take $\Delta=3$, hence $b_2$ is not an independent parameter but is determined by Eq.~\eqref{eq:b2relation} once $\gamma$ is specified.

To describe the finite-temperature gravitational background, we adopt the following metric ansatz:
\begin{equation}
ds^2=\frac{L^2e^{2A_E(z)}}{z^2}\left[-f(z)dt^2+d x^i d x^i+\frac{dz^2}{f(z)}\right],
\label{eq:metric}
\end{equation}
where $A_E(z)$ is the warp factor in the Einstein frame, and $z$ denotes the holographic radial coordinate, which extends from the asymptotic AdS boundary at $z=0$ to the black-hole horizon at $z=z_h$.

Varying the action with respect to the metric and the dilaton field yields the following equations of motion:
\begin{align}
&f''(z)+3A_E'(z)f'(z)-\frac{3}{z}f'(z)=0,
\label{eq:eqf}\\
&A_E''(z)+\frac{2}{z}A_E'(z)-A_E'(z)^2+\frac{4}{9}\phi'(z)^2=0,
\label{eq:eqAE}\\
&\phi''(z)+\left(3A_E'(z)+\frac{f'(z)}{f(z)}-\frac{3}{z}\right)\phi'(z)-\frac{3e^{2A_E(z)}V_E'(\phi(z))}{8z^2f(z)}=0.
\label{eq:eqphi}
\end{align}
To obtain a regular finite-temperature solution, we impose the following boundary conditions on the background fields:
\begin{equation}
f(0)=1,\qquad f(z_h)=0,\qquad \phi'(0)=p_1,
\label{eq:uvbc}
\end{equation}
where the first and third conditions specify the ultraviolet (UV) boundary behavior, while the second identifies the black-hole horizon. The background equations are then solved numerically, subject to these boundary conditions and the regularity requirement at the horizon. Once the background solution is obtained, the temperature $T$ and entropy density $s$ can be determined from
\begin{equation}
T=\frac{|f'(z_h)|}{4\pi},\qquad
s=\frac{2\pi e^{3A_E(z_h)}}{\kappa_5^2 z_h^3}.
\label{eq:TS}
\end{equation}
At vanishing chemical potential, the pressure $p$ and energy density $\epsilon$ are subsequently determined using the thermodynamic relations
\begin{equation}
dp=s\,dT,\qquad \epsilon=Ts-p.
\label{eq:thermo}
\end{equation}

\begin{figure}[htpb]
    \centering
    \includegraphics[width=0.4\textwidth]{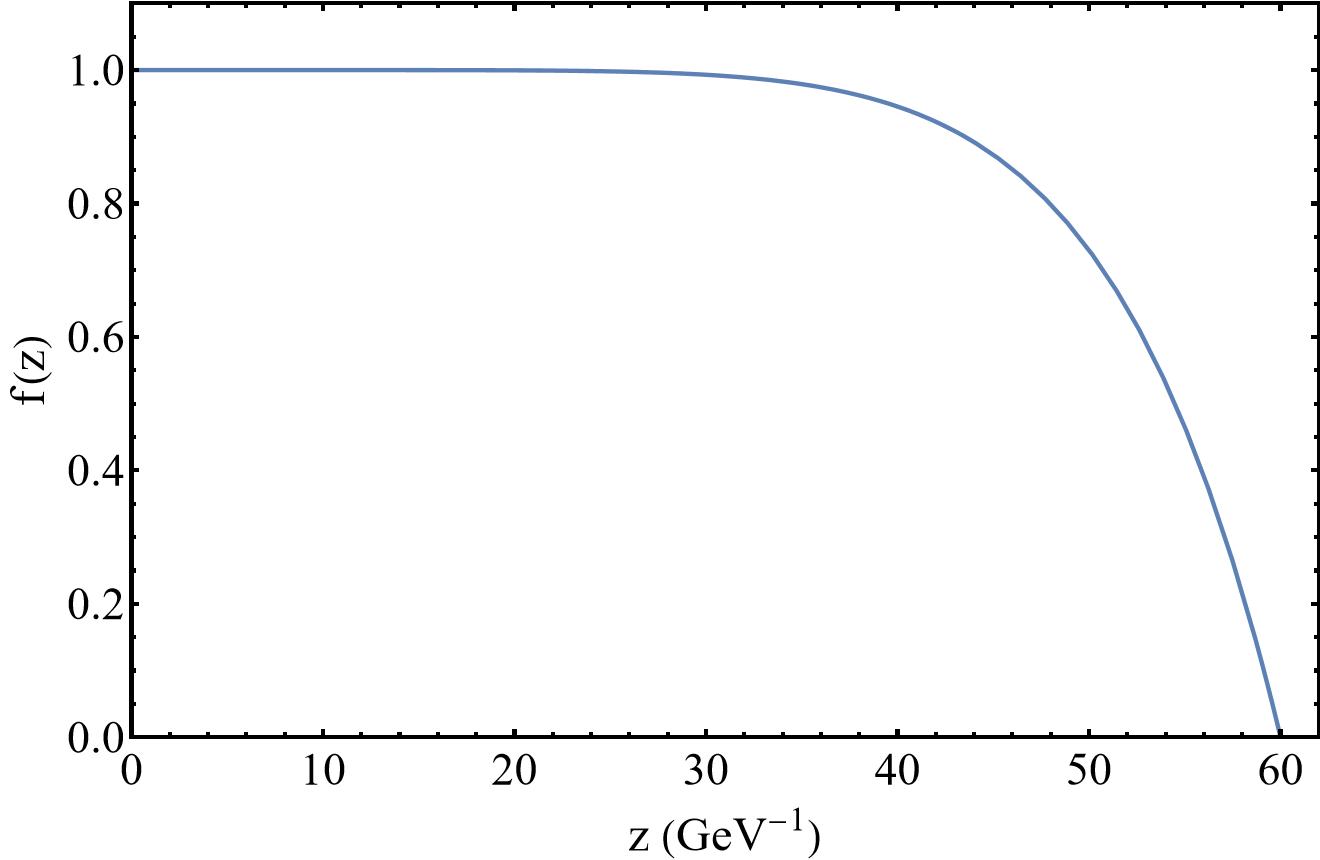}
    \includegraphics[width=0.4\textwidth]{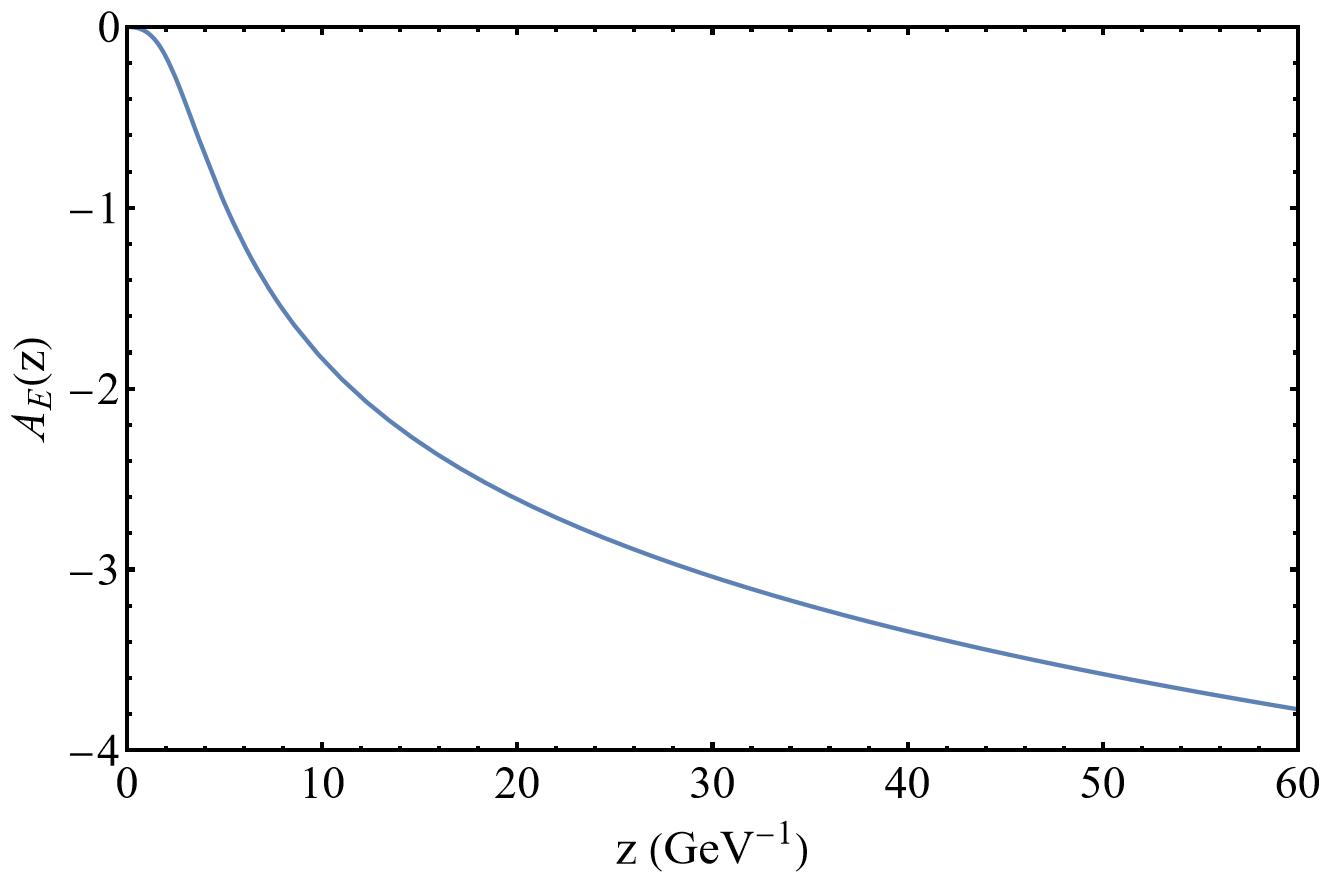}
    \includegraphics[width=0.4\textwidth]{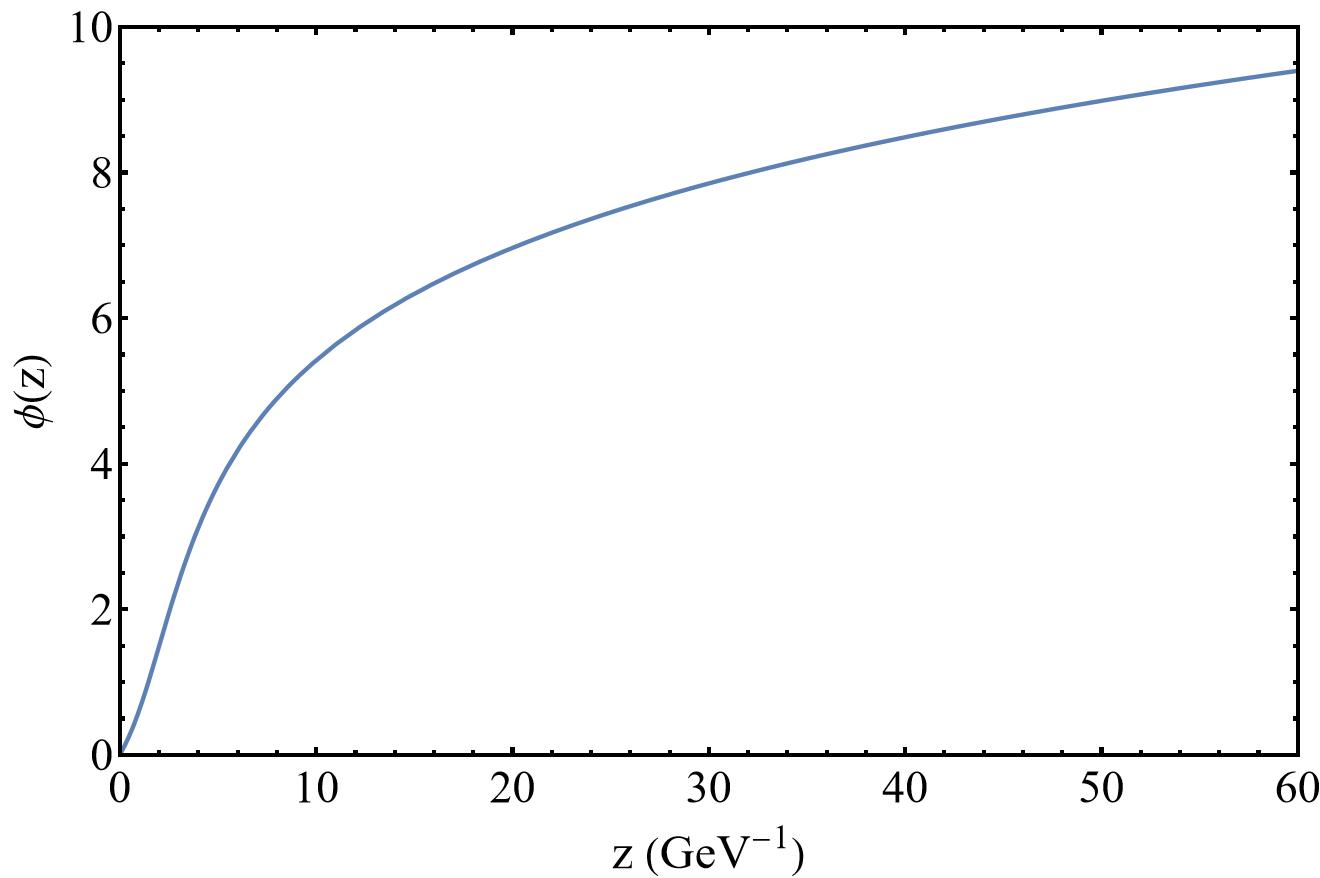}
    \includegraphics[width=0.4\textwidth]{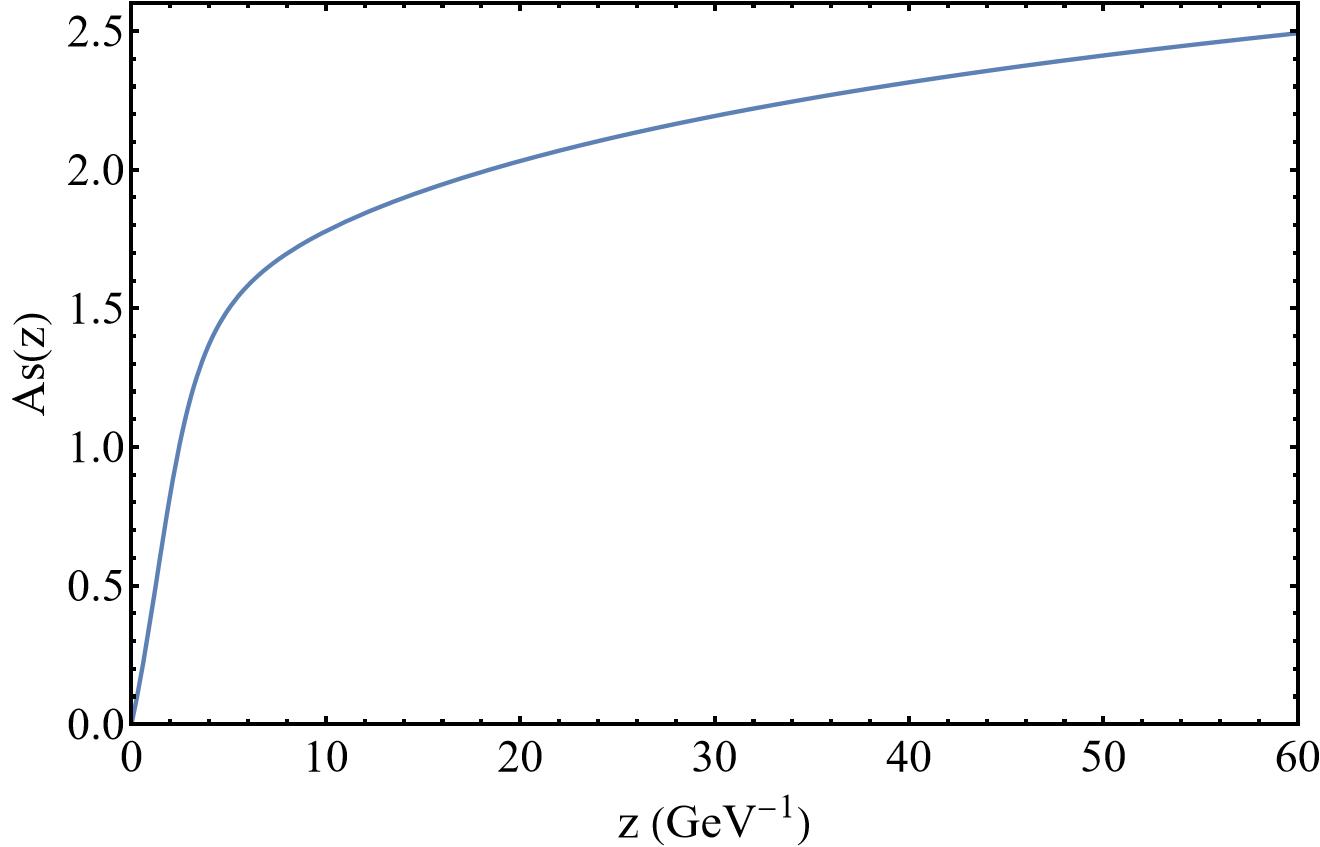}
    \caption{Numerical solutions for the background functions $f(z)$, $A_E(z)$, $\phi(z)$, and $A_s(z)$.}
    \label{fig:bgprofiles}
\end{figure}

\begin{figure}[htpb]
    \centering
    \includegraphics[width=0.6\textwidth]{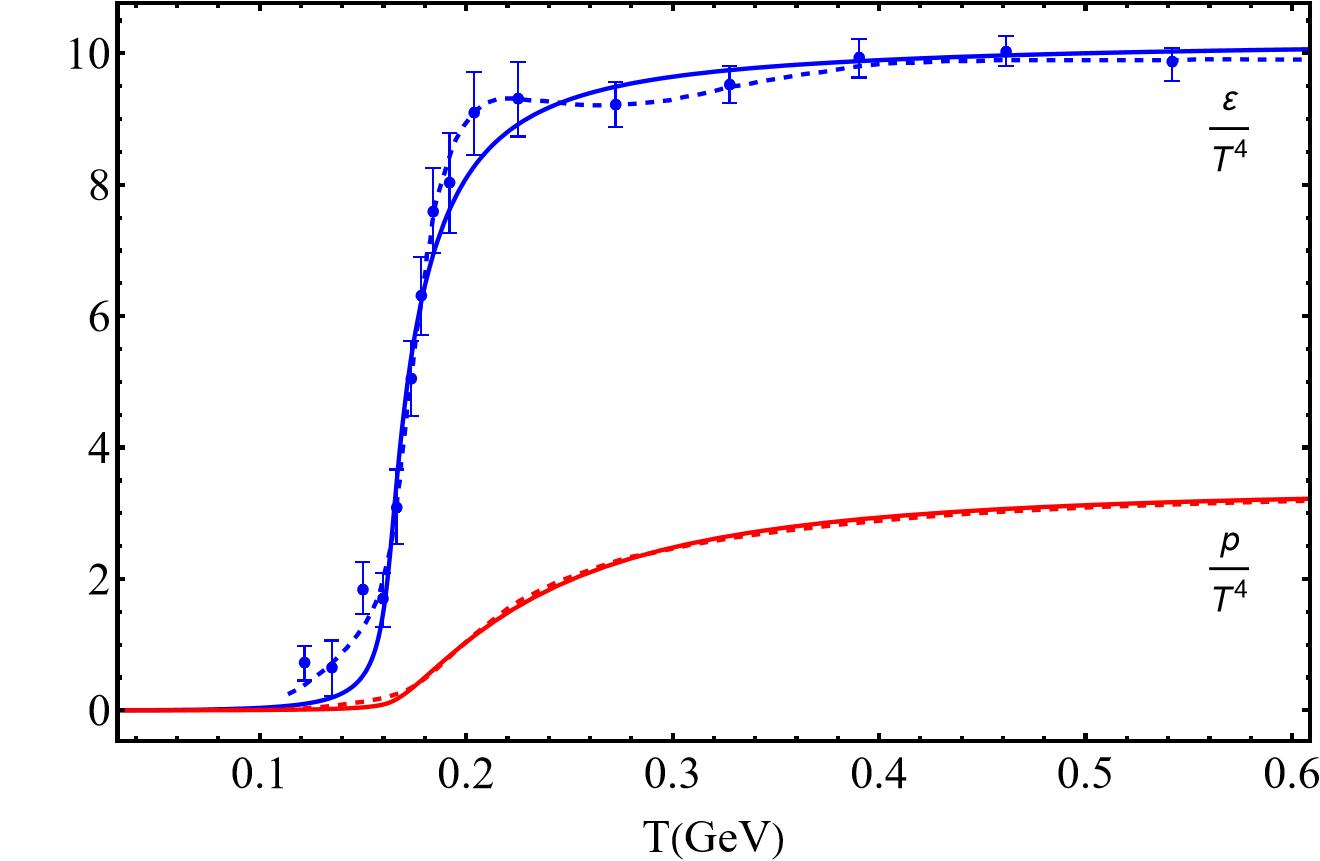}
    \caption{Comparison of the model predictions for the energy density $\epsilon/T^4$ and pressure $p/T^4$ with lattice QCD data. The solid lines represent the model results, while the lattice data are shown as dashed lines or data points with error bars~\cite{Karsch:2001vs}.}
    \label{fig:ep}
\end{figure}

For the numerical analysis, the model parameters are fixed by fitting the equation of state to lattice QCD results at zero chemical potential~\cite{Karsch:2001vs}. The parameter set adopted in this work is $\gamma=0.619$, $b_4=-0.098$, $p_1=0.516$, and $G_5=0.57$. The resulting thermodynamic observables are presented in Fig.~\ref{fig:ep}. Among these parameters, $\gamma$ and $b_4$ control the shape of the dilaton potential, $p_1$ determines the leading UV behavior of the dilaton field, and $G_5$ sets the overall normalization of the thermodynamic quantities through the gravitational coupling. With these parameters fixed, the background functions $f(z)$, $A_E(z)$, and $\phi(z)$ are obtained by numerically solving the equations of motion. The corresponding string-frame warp factor $A_s(z)$ is then constructed using the relation $A_s(z)=A_E(z)+\frac{2}{3}\phi(z)$. The resulting background profiles are displayed in Fig.~\ref{fig:bgprofiles}.

\section{Mesons in improved soft-wall AdS/QCD model}

\subsection{Model setup}

The meson sector is described by an improved soft-wall AdS/QCD model formulated in the string frame. The background metric is given by
\begin{equation}
ds^2=\frac{L^2e^{2A_s(z)}}{z^2}\left[-f(z)dt^2+d x^i d x^i+\frac{dz^2}{f(z)}\right],
\label{eq:stringmetric}
\end{equation}
with the profiles of $f(z)$ and $A_s(z)$ shown in Fig.~\ref{fig:bgprofiles}. The five-dimensional action governing the meson sector takes the form
\begin{equation}
S_M=-\int d^5x\,\sqrt{-g_s}\,e^{-\Phi(z)}\,\mathrm{Tr}\!\left[|D_MX|^2+m_5^2(z)|X|^2+\lambda|X|^4 +\frac{1}{4g_5^2}\left(F_L^2+F_R^2\right)\right],
\label{eq:SM}
\end{equation}
where $X$ is the bulk scalar field dual to the quark bilinear operator, and $A_L^M$ and $A_R^M$ are the left- and right-handed gauge fields, respectively. The covariant derivative is defined as
\begin{equation}
D_M X=\partial_M X-iA_{L,M}X+iX A_{R,M},
\end{equation}
while the corresponding field strengths are given by
\begin{equation}
F_{MN}^{L,R}=\partial_M A_N^{L,R}-\partial_N A_M^{L,R}-i[A_M^{L,R},A_N^{L,R}].
\end{equation}
The five-dimensional gauge coupling is fixed by $g_5^2=12\pi^2/N_c$, where $N_c$ denotes the number of colors~\cite{Erlich:2005qh}.

The dilaton field $\Phi(z)$ is required to vanish in the UV limit ($z\to 0$) and exhibit a quadratic growth in the IR region ($z\to\infty$), ensuring that the mass spectra of highly excited mesons follow approximately linear Regge trajectories~\cite{Karch:2006pv}. To satisfy these asymptotic requirements and improve the description of the vector meson spectrum, we adopt the following parametrization for the dilaton field:
\begin{equation}
\Phi(z)=\mu_1^2 z^2\left(\frac{1}{2}+e^{-\mu_1^2 z^2}\right)+2\tanh(\mu_2^2 z^2),
\label{eq:PhiSW}
\end{equation}

In the improved soft-wall AdS/QCD model, to achieve a self-consistent description of the meson spectrum and the chiral phase transition, it is necessary to specify the bulk mass term $m_5^2(z)$ of the five-dimensional scalar field $X$. According to the AdS/CFT duality, the bulk mass of a scalar field and the scaling dimension of the dual operator satisfy the relation $m_5^2 = (\Delta - p)(\Delta + p - 4)$. For the quark bilinear operator $\bar{q}_R q_L$~\cite{Erlich:2005qh}, its dimension is $\Delta = 3$ and $p = 0$, which yields the constant value of the five-dimensional scalar mass in the UV region as $m_5^2 = -3$, corresponding to the conformal limit.

However, the presence of the background dilaton field and the quartic self-interaction term of the scalar field break the conformal symmetry in the IR region. Consequently, $m_5^2(z)$ requires appropriate modifications in both the UV and IR regions. Inspired by the asymptotic behavior of the equations of motion, we adopt the following phenomenological parametrization:
\begin{equation}
m_5^2(z) = -3 + \nu_1 z - \mu_1^2 z^2 - \nu_2^2z^2 e^{-\frac{1}{2}\mu_2^2 z^2},
\end{equation}
where the constant term $-3$ is fixed by the mass-dimension relation in the AdS/CFT duality. The quadratic term $-\mu_1^2 z^2$ dominates the evolution of the mass term in the IR region, reflecting the breaking of conformal symmetry.

In the two-flavor case, the VEV of the bulk scalar field $X$ is taken to be $\langle X\rangle=\frac{\chi(z)}{2}\mathbf{1}_2$, where $\mathbf{1}_2$ denotes the $2\times2$ identity matrix~\cite{Erlich:2005qh}. Substituting this ansatz into the action yields the equation of motion for the bulk scalar profile $\chi(z)$:
\begin{equation}
\chi''(z)+\left(3A_s'(z)+\frac{f'(z)}{f(z)}-\Phi'(z)-\frac{3}{z}\right)\chi'(z)-\frac{e^{2A_s(z)}}{z^2f(z)}\left(m_5^2(z)\chi(z)+\frac{\lambda}{2}\chi^3(z)\right)=0.
\label{eq:chi}
\end{equation}
Near the UV boundary, the solution admits the asymptotic expansion
\begin{equation}
\chi(z\to 0)=m_q\zeta z+\frac{\sigma}{\zeta}z^3+\cdots,
\label{eq:chiuv}
\end{equation}
where $m_q$ denotes the current quark mass, $\sigma$ is the chiral condensate, and $\zeta=\sqrt{N_c}/(2\pi)$ is the normalization factor relating the bulk scalar field to the corresponding QCD operator~\cite{Cherman:2008eh}. In the IR region, the bulk scalar field is required to exhibit an asymptotically linear behavior, $\chi(z\to\infty)\sim\mu_{\mathrm{IR}}z$.

The model parameters are determined by fitting the meson mass spectra and the corresponding decay constants. In particular, the current quark mass $m_q$ primarily controls the ground-state meson masses, while $\mu_1$ and $\mu_2$ are constrained by the vector meson spectrum. The remaining parameters $\nu_1$, $\nu_2$, and $\lambda$ are determined by simultaneously fitting the pseudoscalar and axial-vector meson spectra, together with the corresponding decay constants. The resulting best-fit parameter values are summarized in Table~\ref{tab:modelparams}.

\begin{table}[htpb]
    \centering
    \caption{Best-fit parameters of the improved soft-wall model obtained by fitting the light-meson spectra and decay constants.}
    \label{tab:modelparams}
    \begin{tabular}{ccccccc}
        \toprule
        Parameter & $\mu_1$ (MeV) & $\mu_2$ (MeV) & $\nu_1$ (MeV) & $\nu_2$ (MeV) & $m_q$ (MeV) & $\lambda$ \\
        \midrule
        Value & $595.5$ & $160$ & $1330$ & $1110$ & $1.534$ & $922$ \\
        \bottomrule
    \end{tabular}
\end{table}

\subsection{Pseudoscalar sector}

The pseudoscalar sector is governed by the phase fluctuations of the bulk scalar field coupled to the longitudinal component of the axial-vector field. The bulk scalar field $X$ is parametrized in terms of the pseudoscalar meson field $\pi(x,z)=\pi^a(x,z)t^a$ and the scalar meson field $S(x,z)$ as
\begin{equation}
X(x,z)=\left(\frac{\chi(z)}{2}+S(x,z)\right)e^{2i\pi(x,z)}.
\end{equation}
To separate the transverse axial-vector modes from the pseudoscalar sector, we decompose the axial-vector field as $A_\mu^a=A_\mu^{a\perp}+\partial_\mu\phi^a$, with $\partial^\mu A_\mu^{a\perp}=0$. Adopting the axial gauge $A_z=0$ and performing the Kaluza-Klein (KK) decomposition, $\pi^a(x,z)=\sum_n\varphi_n(x)\pi_n^a(z)$ and $\phi^a(x,z)=\sum_n\varphi_n(x)\phi_n^a(z)$, we obtain the coupled equations of motion for the pseudoscalar modes:
\begin{align}
&\partial_z\!\left(\frac{e^{A_s(z)-\Phi(z)}}{z}\partial_z\phi_n\right)
+g_5^2\frac{e^{3A_s(z)-\Phi(z)}}{z^3f(z)}\chi^2(z)(\pi_n-\phi_n)=0,
\label{eq:pse1}\\
&g_5^2\frac{e^{2A_s(z)}}{z^2}f(z)\chi^2(z)\partial_z\pi_n-m_n^2\partial_z\phi_n=0.
\label{eq:pse2}
\end{align}

\begin{figure}[H]
    \centering
    \includegraphics[width=0.6\textwidth]{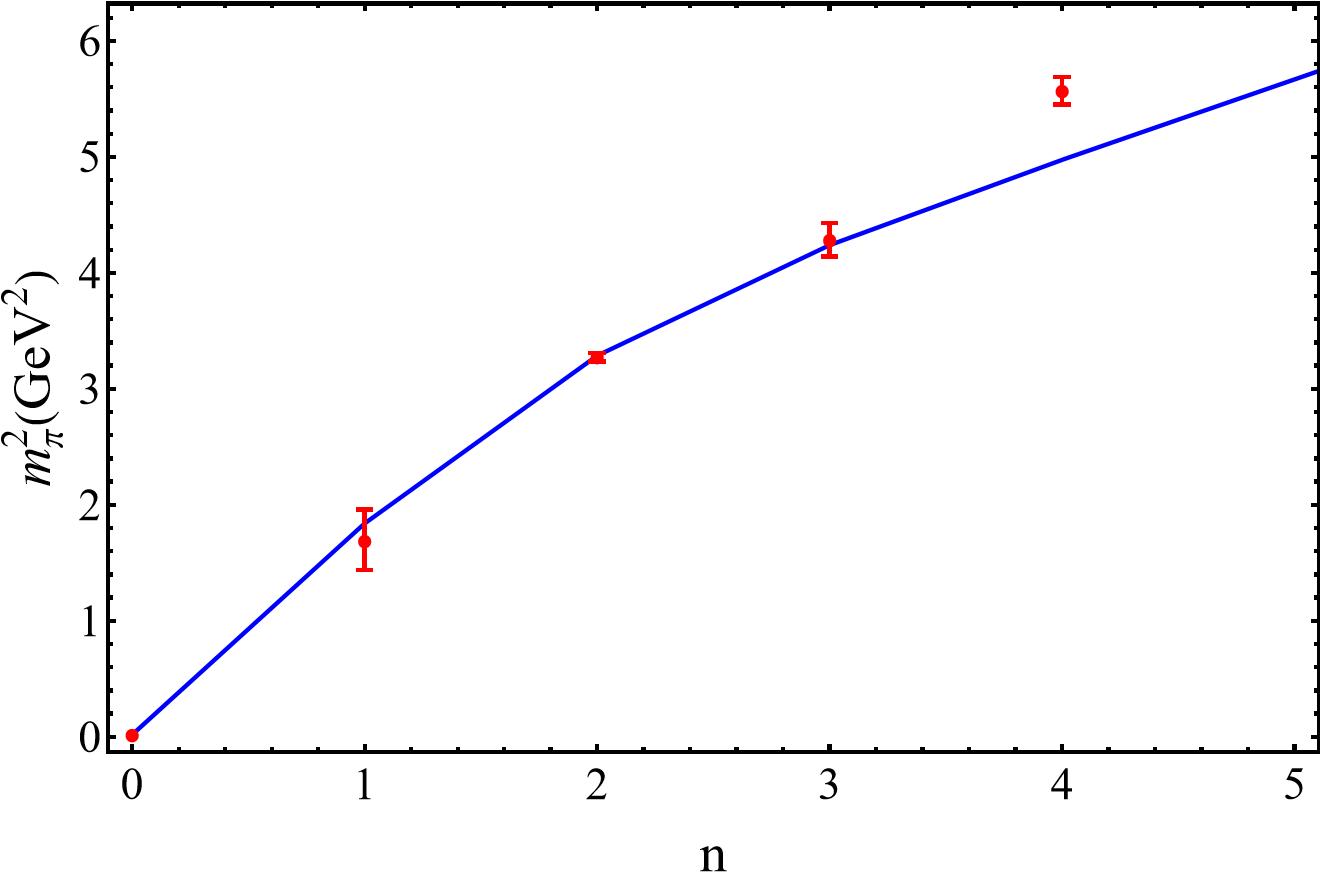}
    \caption{Mass spectrum of pseudoscalar mesons. The red data points with error bars represent the experimental results~\cite{ParticleDataGroup:2024cfk}.}
    \label{fig:mn1p}
\end{figure}

For the calculation of the vacuum meson spectrum, we work in the zero-temperature limit, with $f(z)=1$. By imposing the boundary conditions $\phi_n^a(0)=0$, $\partial_z\phi_n^a(z\to\infty)=0$, and $\pi_n^a(0)=0$, we solve the coupled eigenvalue equations numerically using the spectral method to obtain the pseudoscalar meson mass spectrum. The resulting mass spectrum is compared with experimental data in Table~\ref{tab:pseudo} and Fig.~\ref{fig:mn1p}.

\begin{table}[H]
    \centering
    \caption{Comparison of the predicted pseudoscalar meson mass spectrum with experimental data~\cite{ParticleDataGroup:2024cfk}.}
    \label{tab:pseudo}
    \begin{tabular}{ccccccc}
        \toprule
        $\pi$ & 0 & 1 & 2 & 3 & 4 & 5 \\
        \midrule
        Exp. (MeV) & $135$ & $1300 \pm 100$ & $1800^{+9}_{-11}$ & $2070 \pm 35$ & $2360 \pm 25$ & --- \\
        Model (MeV) & $135$ & $1356$ & $1813$ & $2059$ & $2230$ & $2381$ \\
        \bottomrule
    \end{tabular}
\end{table}

\subsection{Vector sector}

\begin{figure}[H]
    \centering
    \includegraphics[width=0.6\textwidth]{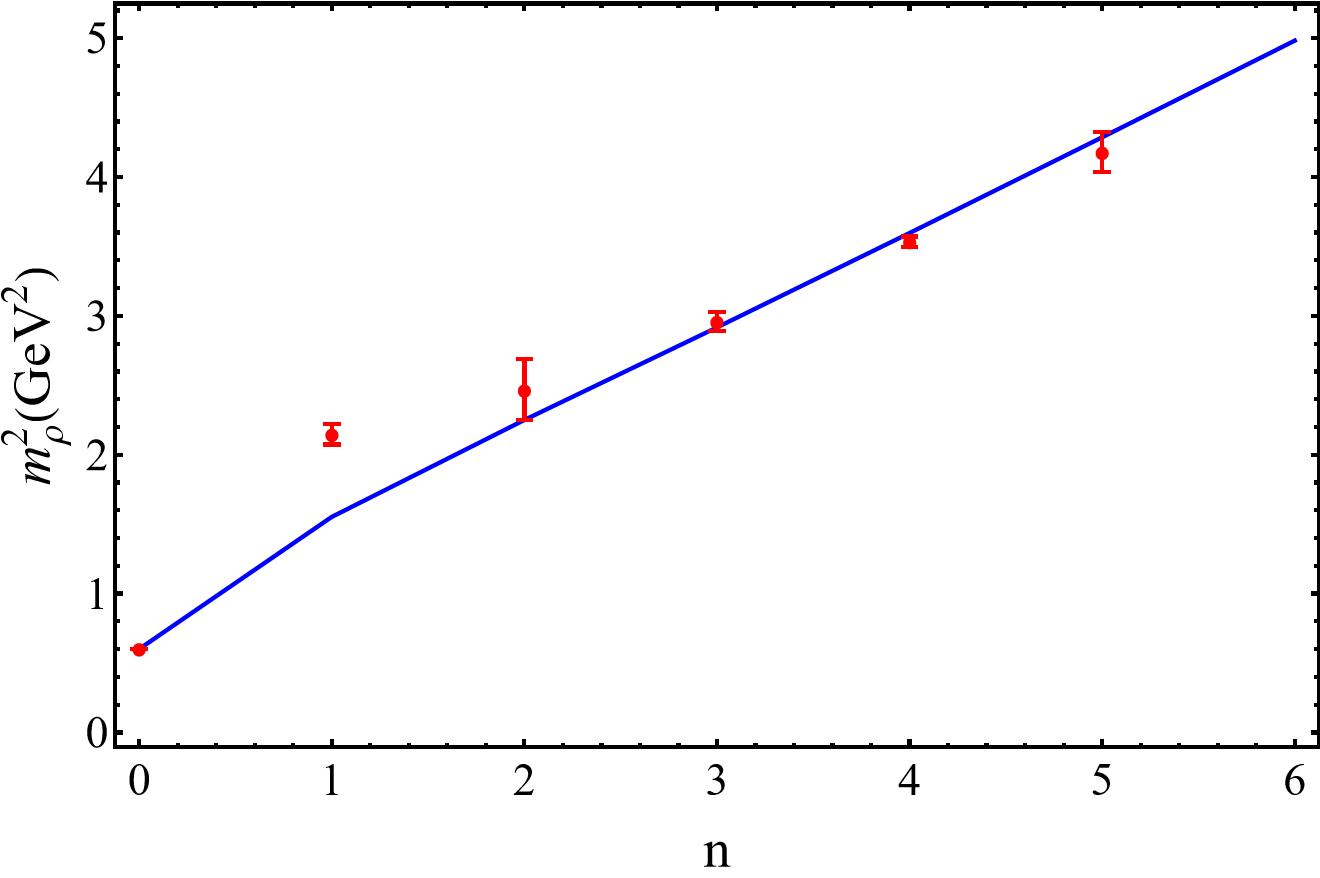}
    \caption{Mass spectrum of vector mesons. The red data points with error bars represent the experimental results~\cite{ParticleDataGroup:2024cfk}.}
    \label{fig:mn1v}
\end{figure}

In the axial gauge $V_5=0$, the equation of motion for the vector meson modes can be derived from the action as
\begin{equation}
\partial_z \left(\frac{e^{A_s(z)-\Phi(z)}}{z} f(z) \partial_z V_n\right) + \frac{e^{A_s(z)-\Phi(z)}}{z f(z)} m_n^2 V_n = 0.
\label{eq:vector}
\end{equation}
The vector meson mass spectrum is obtained by solving this eigenvalue equation subject to the boundary conditions $V_n(0)=0$ and $\partial_z V_n(z\to\infty)=0$. Since Eq.~\eqref{eq:vector} is independent of the chiral background $\chi(z)$, the vector meson sector is governed solely by the geometric and dilaton backgrounds encoded in $A_s(z)$, $f(z)$, and $\Phi(z)$. The numerical results are summarized in Table~\ref{tab:vector}, and the corresponding mass spectrum is displayed in Fig.~\ref{fig:mn1v}.

\begin{table}[H]
    \centering
    \caption{Comparison of the predicted vector meson mass spectrum with experimental data~\cite{ParticleDataGroup:2024cfk}.}
    \label{tab:vector}
    \begin{tabular}{ccccccc}
        \toprule
        $\rho$ & 0 & 1 & 2 & 3 & 4 & 5 \\
        \midrule
        Exp. (MeV) & $775.26 \pm 0.23$ & $1465 \pm 25$ & $1570 \pm 70$ & $1720 \pm 20$ & $1880 \pm 10$ & $2044 \pm 31$ \\
        Model (MeV) & $775.37$ & $1246$ & $1500$ & $1708$ & $1897$ & $2070$ \\
        \bottomrule
    \end{tabular}
\end{table}

\subsection{Axial-vector sector}

\begin{figure}[H]
    \centering
    \includegraphics[width=0.6\textwidth]{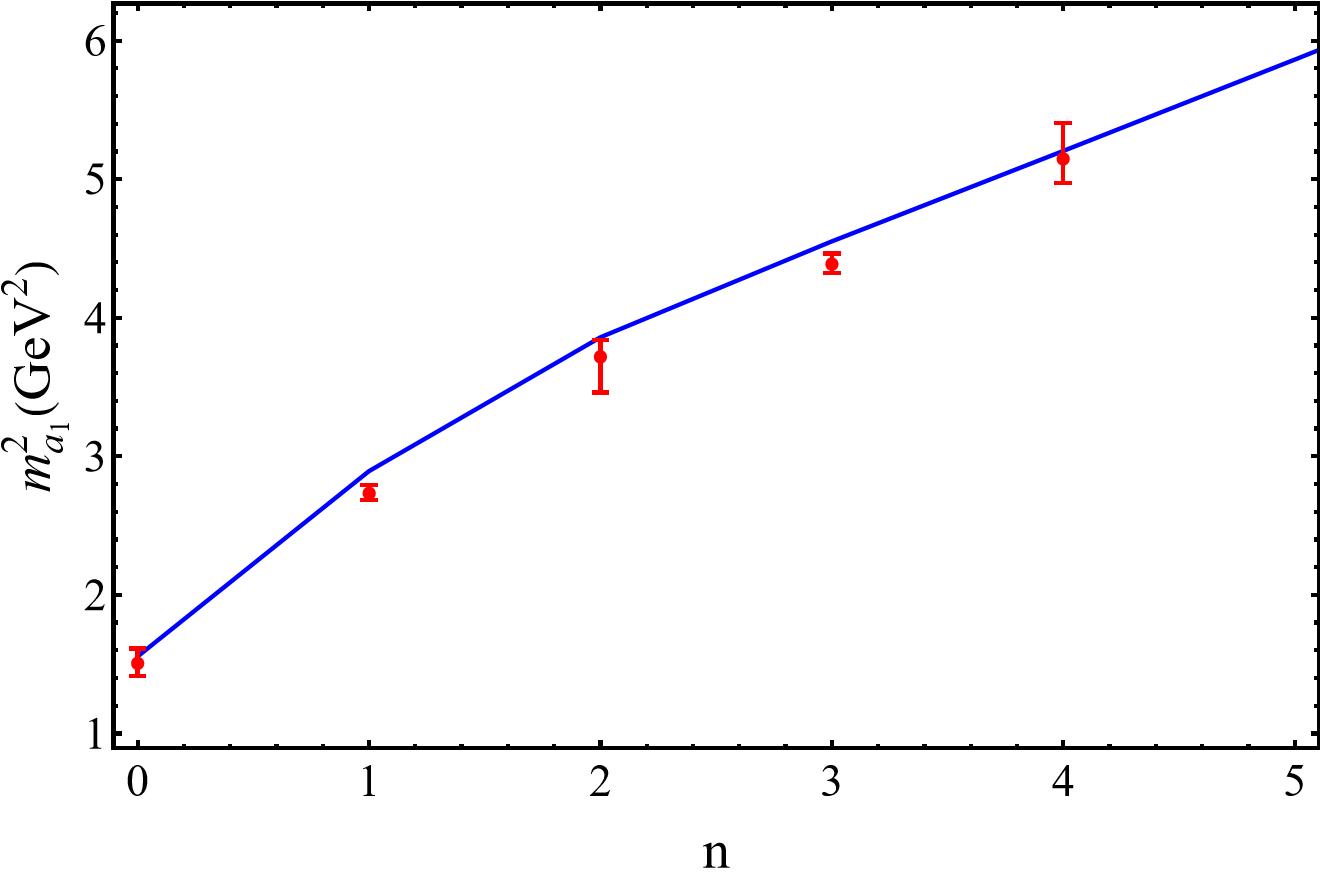}
    \caption{Mass spectrum of axial-vector mesons. The red data points with error bars represent the experimental results~\cite{ParticleDataGroup:2024cfk}.}
    \label{fig:mn1a}
\end{figure}

In the axial gauge $A_z=0$, the equation of motion for the transverse axial-vector meson modes takes the form
\begin{equation}
\partial_z \left( \frac{e^{A_s(z) - \Phi(z)}}{z} f(z) \partial_z A_n \right) + \frac{e^{A_s(z) - \Phi(z)}}{z f(z)} m_n^2 A_n - g_5^2 \frac{e^{3A_s(z) - \Phi(z)}}{z^3} \chi^2(z) A_n = 0.
\label{eq:axial}
\end{equation}
The axial-vector meson mass spectrum is obtained by solving Eq.~\eqref{eq:axial} subject to the boundary conditions $A_n(0)=0$ and $\partial_z A_n(z\to\infty)=0$. In contrast to the vector meson sector, the axial-vector equation of motion contains an additional term proportional to $\chi^2(z)$, which encodes the effects of chiral symmetry breaking and accounts for the mass splitting between vector and axial-vector mesons. The numerical results are summarized in Table~\ref{tab:axial}, and the corresponding mass spectrum is displayed in Fig.~\ref{fig:mn1a}.

\begin{table}[H]
    \centering
    \caption{Comparison of the predicted axial-vector meson mass spectrum with experimental data~\cite{ParticleDataGroup:2024cfk}.}
    \label{tab:axial}
    \begin{tabular}{ccccccc}
        \toprule
        $a_1$ & 0 & 1 & 2 & 3 & 4 & 5 \\
        \midrule
        Exp. (MeV) & $1230 \pm 40$ & $1655 \pm 16$ & $1930^{+30}_{-70}$ & $2096 \pm 17$ & $2270^{+55}_{-40}$ & --- \\
        Model (MeV) & $1247$ & $1701$ & $1965$ & $2133$ & $2281$ & $2421$ \\
        \bottomrule
    \end{tabular}
\end{table}

\subsection{Decay constants}

The meson decay constants are extracted from the UV behavior of the corresponding bulk fields. Following the standard holographic prescription, the decay constants of the pion, the $\rho$ meson, and the $a_1$ meson are given by~\cite{Erlich:2005qh}
\begin{align}
f_\pi&=\frac{1}{g_5^2}\left.\frac{e^{A_s(z)-\Phi(z)}}{z}\partial_z\phi_n(z)\right|_{z\to 0},
\label{eq:fpi}\\
F_\rho^2&=\frac{1}{g_5^2}\left(\left.\frac{e^{A_s(z)-\Phi(z)}}{z}\partial_z V_\rho(z)\right|_{z\to 0}\right)^2,
\label{eq:frho}\\
F_{a_1}^2&=\frac{1}{g_5^2}\left(\left.\frac{e^{A_s(z)-\Phi(z)}}{z}\partial_z A_{a_1}(z)\right|_{z\to 0}\right)^2.
\label{eq:fa1}
\end{align}
Here, $\phi_n(z)$ denotes the longitudinal axial-vector mode associated with the ground-state pseudoscalar meson, while $V_\rho(z)$ and $A_{a_1}(z)$ denote the radial wave functions of the ground-state vector and axial-vector mesons, respectively. The pion mode functions satisfy the normalization condition
\begin{equation}
\int_0^\infty dz\,\frac{e^{A_s(z)-\Phi(z)}}{g_5^2}
\left[
\frac{\left(\partial_z\phi_n\right)^2}{z}
+\frac{g_5^2e^{2A_s(z)}\chi^2(z)}{z^3f(z)}
\left(\pi_n-\phi_n\right)^2
\right]=1,
\label{eq:normalize}
\end{equation}
whereas the vector and axial-vector mode functions are normalized according to
\begin{align}
&\int_0^\infty dz\,\frac{e^{A_s(z)-\Phi(z)}}{zf(z)}V_\rho^2(z)=1,\\
&\int_0^\infty dz\,\frac{e^{A_s(z)-\Phi(z)}}{zf(z)}A_{a_1}^2(z)=1.
\end{align}
All decay constants are evaluated in the zero-temperature limit, where $f(z)=1$. The resulting decay constants are summarized in Table~\ref{tab:decay}, together with their experimental values for comparison.

\begin{table}[htpb]
    \centering
    \caption{Comparison of the predicted meson decay constants with experimental values taken from Ref.~\cite{ParticleDataGroup:2024cfk}.}
    \label{tab:decay}
    \begin{tabular}{cccc}
        \toprule
         & $f_\pi$ (MeV) & $F_\rho^{1/2}$ (MeV) & $F_{a_1}^{1/2}$ (MeV) \\
        \midrule
        Exp. (MeV) & $92.4\pm0.35$ & $346.2\pm1.4$ & $433\pm13$ \\
        Model (MeV) & $92.4$ & $286.1$ & $395$ \\
        \bottomrule
    \end{tabular}
\end{table}

\section{Pion transition form factor}

The holographic framework developed above also allows us to investigate the neutral-pion transition form factor, which characterizes the coupling of the pion to two electromagnetic currents and provides important information on its internal structure~\cite{Grigoryan:2008up,Cappiello:2010uy,Leutgeb:2019zpq,Colangelo:2023een}. The transition form factor is defined through the matrix element
\begin{equation}
i\int d^4x\,e^{iq\cdot x}\,
\langle 0|T\{j_\mu(x)j_\nu(0)\}|\pi^0(p)\rangle
=\epsilon_{\mu\nu\alpha\beta}\,q^\alpha p^\beta\,
F_{\pi^0\gamma^\ast\gamma^\ast}\!\left(q^2,(p-q)^2\right),
\label{eq:tffdef}
\end{equation}
where $j_\mu(x)$ denotes the hadronic electromagnetic current. Introducing the spacelike photon virtualities $Q_1^2=-q^2$ and $Q_2^2=-(p-q)^2$, the holographic expression for the TFF can be derived from the Chern--Simons term encoding the axial anomaly and takes the standard form~\cite{Grigoryan:2007wn,Brodsky:2011xx,Zuo:2011sk,Colangelo:2023een}
\begin{equation}
F_{\pi^0\gamma^\ast\gamma^\ast}(Q_1^2,Q_2^2)
=-\frac{N_c}{12\pi^2}\,K(Q_1^2,Q_2^2),
\label{eq:tffmain}
\end{equation}
where the structure function $K(Q_1^2,Q_2^2)$ is given by the overlap integral of the derivative of the holographic pion wave function with two photon bulk-to-boundary propagators:
\begin{equation}
K(Q_1^2,Q_2^2)
=-\int_0^\infty dz\,V(Q_1,z)\,V(Q_2,z)\,\partial_z\phi(z).
\label{eq:KQQ}
\end{equation}
Here, $V(Q,z)$ denotes the bulk-to-boundary propagator associated with the vector current, which satisfies the equation of motion
\begin{equation}
\partial_z\left[\frac{e^{A_s(z)-\Phi(z)}}{z}f(z)\partial_zV(Q,z)\right]
-Q^2\frac{e^{A_s(z)-\Phi(z)}}{zf(z)}V(Q,z)=0,
\label{eq:Vbulk}
\end{equation}
subject to the ultraviolet boundary condition $V(Q,0)=1$ and the infrared regularity condition, with $\partial_zV(Q,z\to\infty)=0$ for nonzero spacelike virtualities. The function $\phi(z)$ denotes the normalized holographic pion wave function according to Eq.~\eqref{eq:normalize}. In the present framework, this function is determined consistently from the pion sector discussed above, allowing the TFF to be calculated without introducing additional model parameters.

The overlap integral in Eq.~\eqref{eq:KQQ} provides a transparent holographic interpretation of the transition process: the two electromagnetic probes propagate from the boundary into the bulk through the propagators $V(Q_1,z)$ and $V(Q_2,z)$, and their overlap with the pion profile determines the transition amplitude. The normalization of the TFF at vanishing photon virtualities is fixed by the axial anomaly, while its asymptotic behavior at large photon virtualities is governed by the UV behavior of the corresponding bulk fields.

Two kinematic configurations are of particular interest. In the single-virtual configuration, one photon is on shell, and the relevant quantity is $Q^2F_{\pi^0\gamma^\ast\gamma}(Q^2,0)$. In the symmetric double-virtual configuration, both photons carry the same spacelike virtuality, and the corresponding quantity is $Q^2F_{\pi^0\gamma^\ast\gamma^\ast}(Q^2,Q^2)$. These two configurations probe complementary aspects of the pion TFF~\cite{Brodsky:2011xx,Colangelo:2023een}. While the single-virtual form factor can be directly confronted with experimental measurements, the double-virtual form factor is of particular relevance to the evaluation of the pion-pole contribution to hadronic light-by-light scattering in the anomalous magnetic moment of the muon.

\begin{figure}[htpb]
    \centering
    \includegraphics[width=0.6\textwidth]{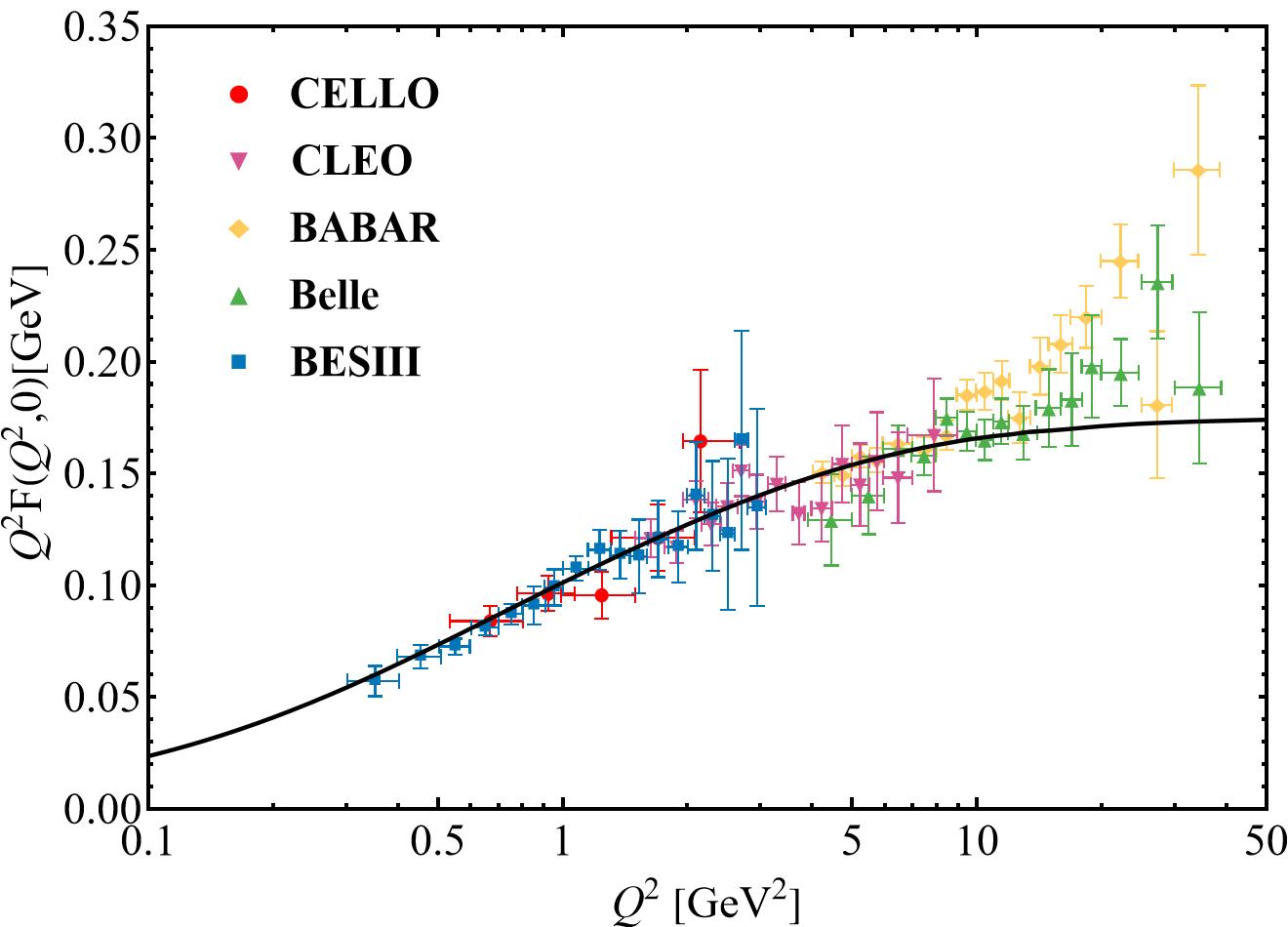}
    \caption{Singly virtual pion transition form factor $Q^2F_{\pi^0\gamma^\ast\gamma}(Q^2,0)$. The black solid curve represents the model prediction, while the data points correspond to experimental measurements~\cite{CELLO:1990klc,CLEO:1997fho,BaBar:2009rrj,Belle:2012wwz,Redmer:2018uew}.}
    \label{fig:tffsingle}
\end{figure}

Figure~\ref{fig:tffsingle} shows the singly virtual pion transition form factor obtained in the present model, together with the available experimental data. The model prediction is consistent with the experimental data up to $Q^2\simeq 10~\mathrm{GeV}^2$. Beyond this value, deviations from the experimental data become apparent, with the measured values exhibiting a more pronounced $Q^2$ dependence than the model prediction. At large momentum transfers, $Q^2F_{\pi^0\gamma^\ast\gamma}(Q^2,0)$ approaches the asymptotic limit of $2f_\pi$~\cite{Lepage:1980fj}, correctly reproducing the Brodsky--Lepage asymptotic behavior. Overall, the model provides a good description of the experimental data over a broad range of photon virtualities.

\begin{figure}[htpb]
    \centering
    \includegraphics[width=0.6\textwidth]{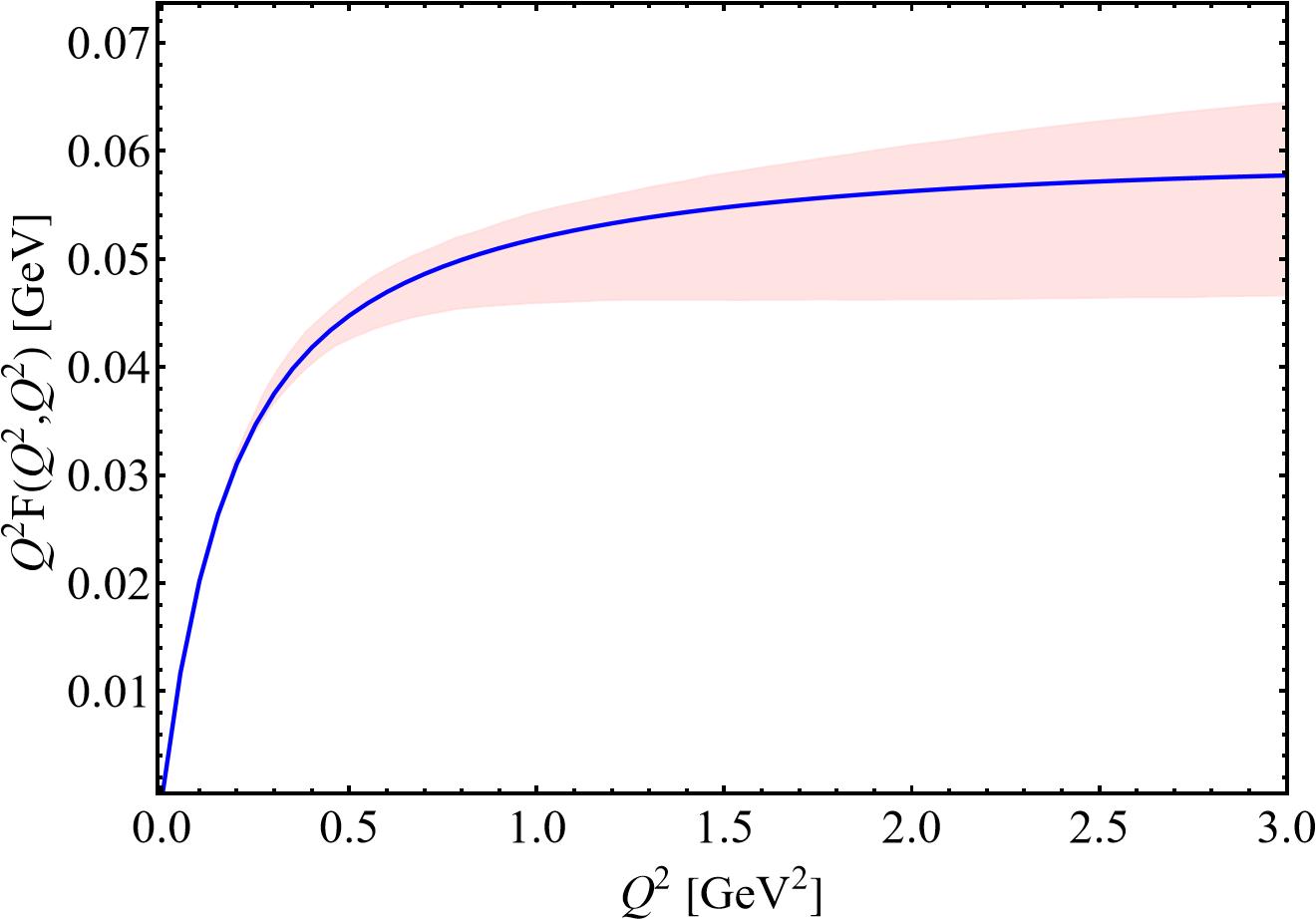}
    \caption{Doubly virtual pion transition form factor $Q^2F_{\pi^0\gamma^\ast\gamma^\ast}(Q^2,Q^2)$. The light-red error band denotes the result obtained from the dispersive approach~\cite{Hoferichter:2018kwz}.}
    \label{fig:tffdouble}
\end{figure}

Figure~\ref{fig:tffdouble} shows the pion transition form factor in the symmetric doubly virtual configuration ($Q_1^2=Q_2^2=Q^2$), together with the dispersive results and their associated uncertainties. Since both photons carry nonzero spacelike virtualities, contributions from the IR region to the overlap integral are more strongly suppressed than in the singly virtual case. Consequently, the doubly virtual form factor $Q^2F_{\pi^0\gamma^\ast\gamma^\ast}(Q^2,Q^2)$ is more sensitive to the intermediate- and short-distance structure of the holographic pion wave function. The model prediction is in good agreement with the dispersive determinations over the range of photon virtualities considered.

\section{Extension to the scalar sector}

The results presented above demonstrate that the improved soft-wall model with the chosen gravitational background provides a good description of the pseudoscalar, vector, and axial-vector meson spectra while reproducing the experimental value of the pion decay constant $f_\pi$. However, with the current parametrization, it is difficult to achieve a simultaneous description of the scalar meson spectrum and those of the other three meson sectors.

To overcome this limitation, we further refine the chiral potential while keeping both the geometric and dilaton backgrounds unchanged. The key modification is to promote the constant quartic coupling $\lambda$ of the bulk scalar field to a $z$-dependent function, $\lambda=\lambda(z)$~\cite{Cui:2013xva}. To ensure that the quartic interaction is suppressed in the ultraviolet region, we require the coupling to exhibit the following UV asymptotic behavior: $\lambda(z\to0)\sim \lambda_g\nu_2^2 z^2$,
which is consistent with the asymptotically conformal behavior of the model. In the IR region, the quartic coupling is required to approach a finite constant, $\lambda(z\to\infty)\to\lambda_g$. This choice is motivated primarily by phenomenological simplicity and facilitates comparison with previous improved soft-wall studies employing a constant quartic coupling. It is also reminiscent of the dimensionless quartic coupling commonly employed in four-dimensional effective chiral models of low-energy QCD. Based on these considerations, we adopt the following parametrization:
\begin{equation}
\lambda(z)=\frac{\nu_2^2 z^2}{1+\nu_2^2 z^2}\lambda_g.
\label{eq:lambdaz}
\end{equation}

Meanwhile, we also modify the parametrization of the effective five-dimensional mass term $m_5^2(z)$. In the resulting model, the dilaton profile and the bulk scalar mass are given by
\begin{align}
\Phi(z)&=\mu_1^2 z^2\left(\frac{1}{2}+e^{-\mu_1^2 z^2}\right)+2\tanh(\mu_2^2 z^2),\\
m_5^2(z)&=-3+\nu_1 z-\nu_2^2 z^2\left(1-\frac{1}{2}\tanh(\mu_2^2 z^2)\right).
\label{eq:ScalarFit}
\end{align}
Both the functional form of $\Phi(z)$ and the values of its parameters $\mu_1$ and $\mu_2$ remain unchanged from those adopted in Eq.~\eqref{eq:PhiSW}. With the geometric and dilaton backgrounds fixed, the remaining model parameters are determined by simultaneously fitting the pseudoscalar, scalar, vector, and axial-vector meson spectra, together with the available meson decay constants. The resulting best-fit parameter values are summarized in Table~\ref{tab:scalarfitparams}.

\begin{table}[htpb]
    \centering
    \caption{Best-fit parameters of the modified model including the scalar meson spectrum in the fit.}
    \label{tab:scalarfitparams}
    \begin{tabular}{ccccccc}
        \toprule
        Parameter & $\mu_1$ (MeV) & $\mu_2$ (MeV) & $\nu_1$ (MeV) & $\nu_2$ (MeV) (MeV) & $m_q$ (MeV) & $\lambda_g$ \\
        \midrule
        Value & 595.5 & 160 & 2000 & 694.8 & 3.11 & 43 \\
        \bottomrule
    \end{tabular}
\end{table}

The scalar meson spectrum is obtained by considering fluctuations of the bulk scalar field around its vacuum expectation value. As introduced above, the bulk scalar field is parametrized as $X(x,z)=\left[\chi(z)/2+S(x,z)\right]e^{2i\pi(x,z)}$, where $S(x,z)$ denotes the scalar fluctuation. Performing the KK decomposition $S(x,z)=\sum_n s_n(x)S_n(z)$ and expanding the action to quadratic order in the scalar fluctuations, we obtain the equation of motion for the scalar meson modes:
\begin{equation}
\partial_z \left( \frac{e^{3A_s-\Phi}}{z^3} f \partial_z S_n \right)
- \frac{e^{5A_s-\Phi}}{z^5}
\left(m_5^2 +\frac{3}{2} \lambda\chi^2\right)S_n
+ \frac{e^{3A_s-\Phi}}{z^3f}m_n^2 S_n=0,
\label{eq:scalarfit}
\end{equation}

\begin{table}[htpb]
    \centering
    \setlength{\tabcolsep}{3pt}
    \caption{Comparison of the pseudoscalar, scalar, vector, and axial-vector meson mass spectra obtained with the modified $\lambda(z)$ and $m_{5}^2(z)$ with experimental data taken from Ref.~\cite{ParticleDataGroup:2024cfk}.}
    \label{tab:allspectra_scalarfit}
    \begin{tabular}{cccccccc}
        \toprule
         & 0 & 1 & 2 & 3 & 4 & 5 \\
        \midrule
        $\pi$ Exp. (MeV) & $135$ & $1300\pm100$ & $1800^{+9}_{-11}$ & $2070\pm35$ & $2360\pm25$ & -- \\
        Model (MeV) & $135$ & $1400$ & $1815$ & $2059$ & $2253$ & $2447$ \\
        \midrule
        $f_0$ Exp. (MeV) & $400$--$800$ & $1200$--$1500$ & $1733^{+8}_{-7}$ & $2095^{+17}_{-19}$ & $2312^{+10}_{-7.6}$ & -- \\
        Model (MeV) & $702$ & $1442$ & $1843$ & $2090$ & $2294$ & $2493$ \\
        \midrule
        $\rho$ Exp. (MeV) & $775.26\pm0.23$ & $1465\pm25$ & $1570\pm70$ & $1720\pm20$ & $1880\pm10$ & $2044\pm31$ \\
        Model (MeV) & $775.37$ & $1246$ & $1500$ & $1708$ & $1896$ & $2070$ \\
        \midrule
        $a_1$ Exp. (MeV) & $1230\pm40$ & $1655\pm16$ & $1930^{+30}_{-70}$ & $2096\pm17$ & $2270^{+55}_{-40}$ & -- \\
        Model (MeV) & $1146$ & $1650$ & $1946$ & $2160$ & $2363$ & $2560$ \\
        \bottomrule
    \end{tabular}
\end{table}

\begin{figure}[htpb]
    \centering
    \subfigure[$\pi$]{
        \includegraphics[width=0.47\textwidth]{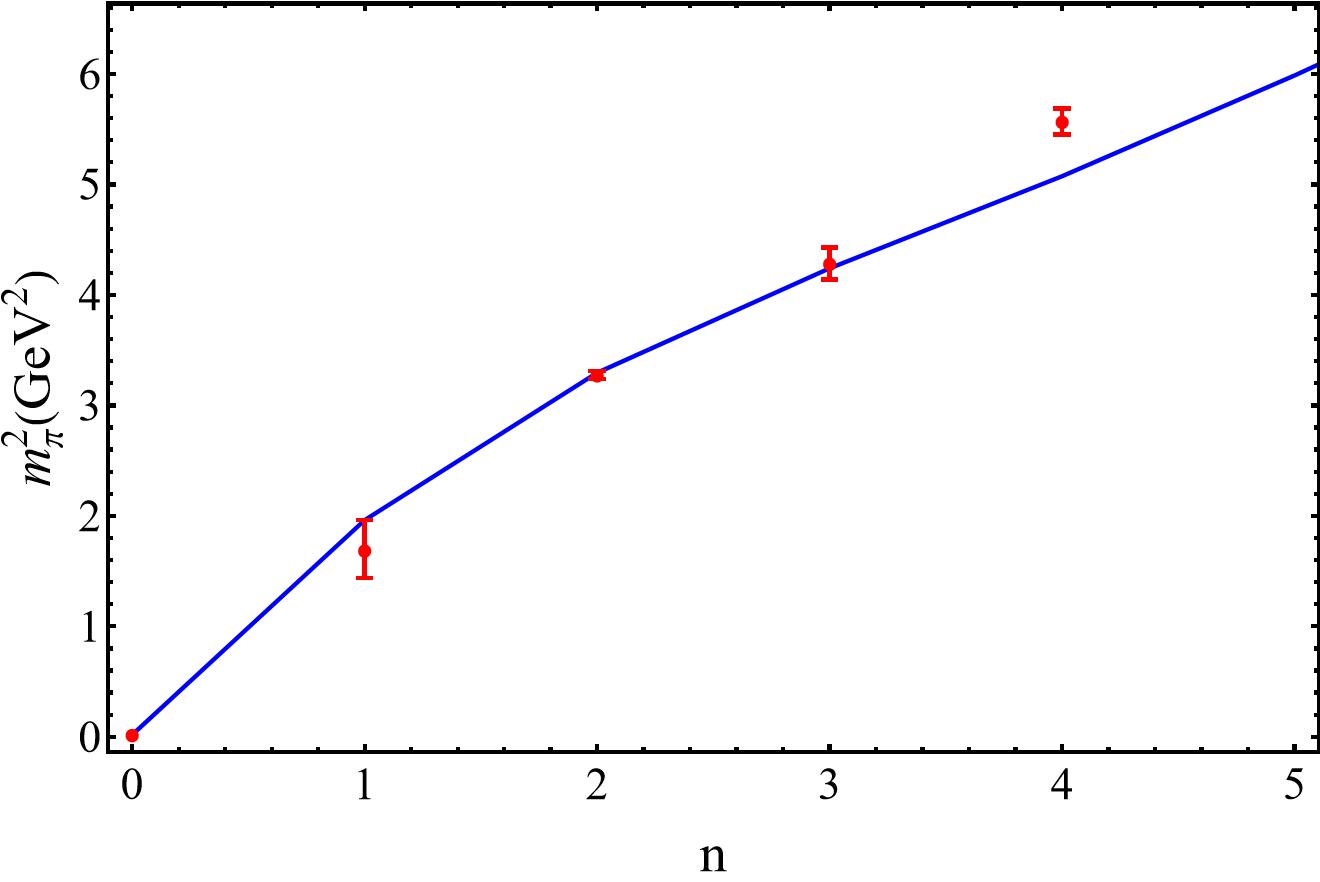}}
    \subfigure[$f_0$]{
        \includegraphics[width=0.47\textwidth]{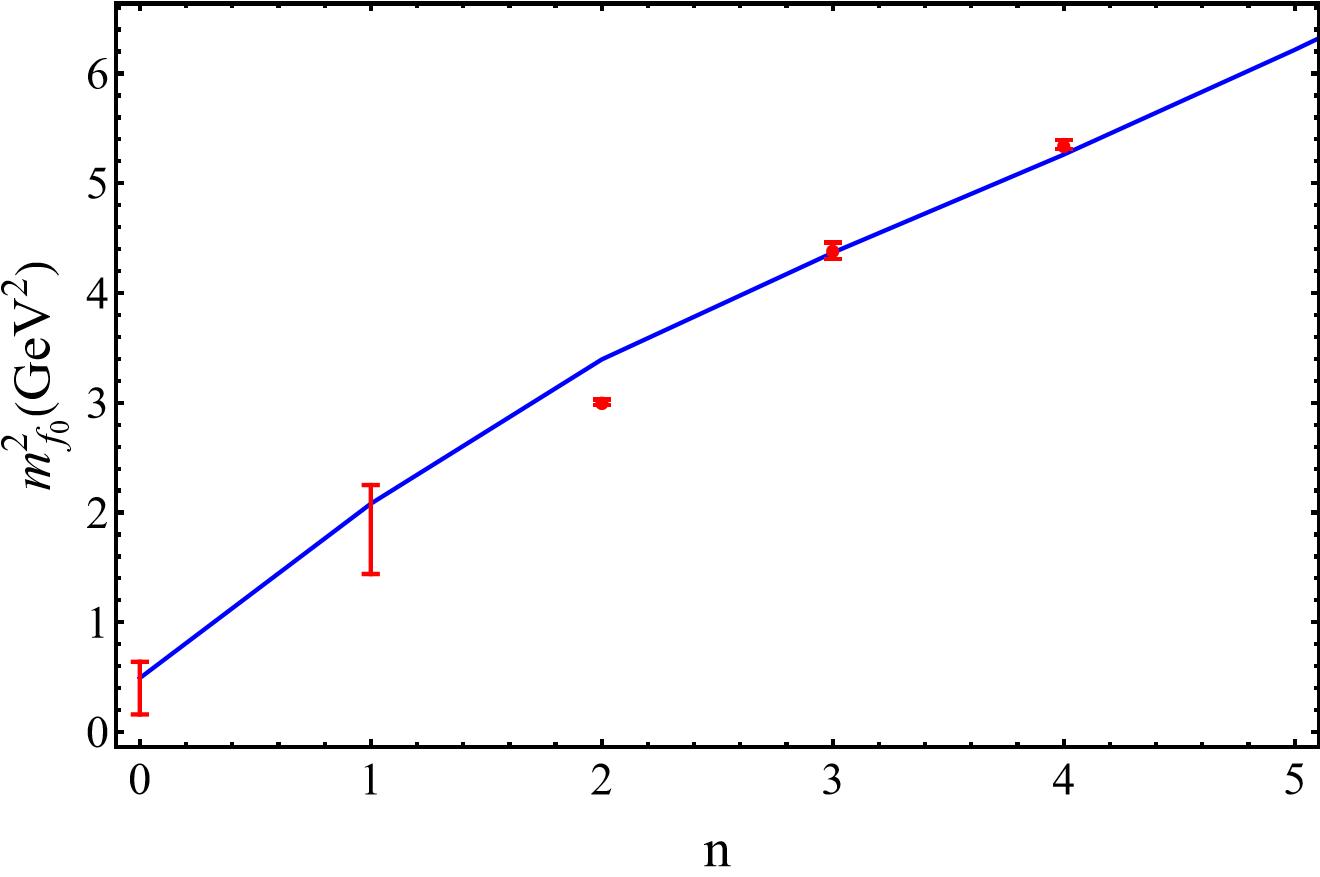}}
    \subfigure[$\rho$]{
        \includegraphics[width=0.47\textwidth]{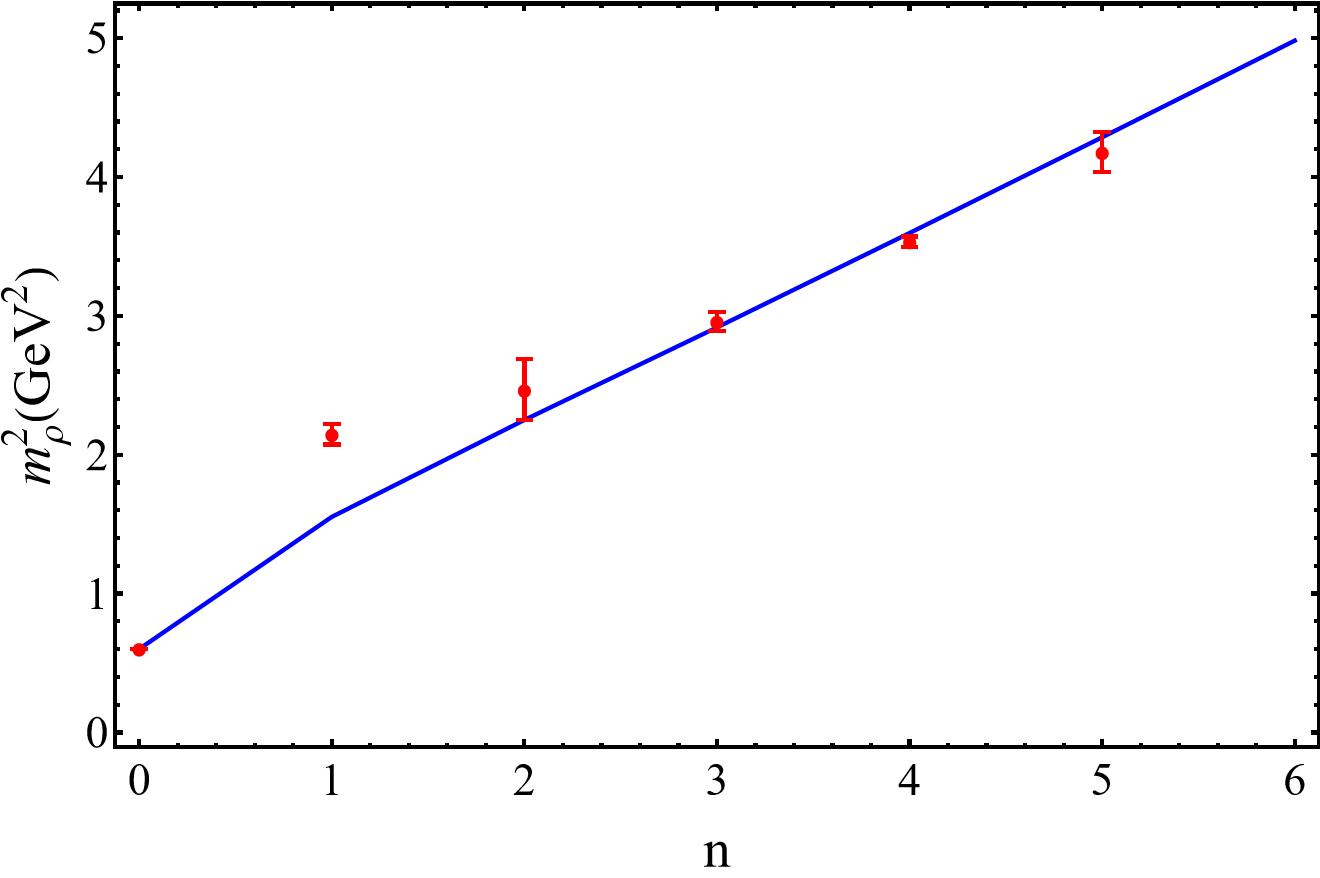}}
    \subfigure[$a_1$]{
        \includegraphics[width=0.47\textwidth]{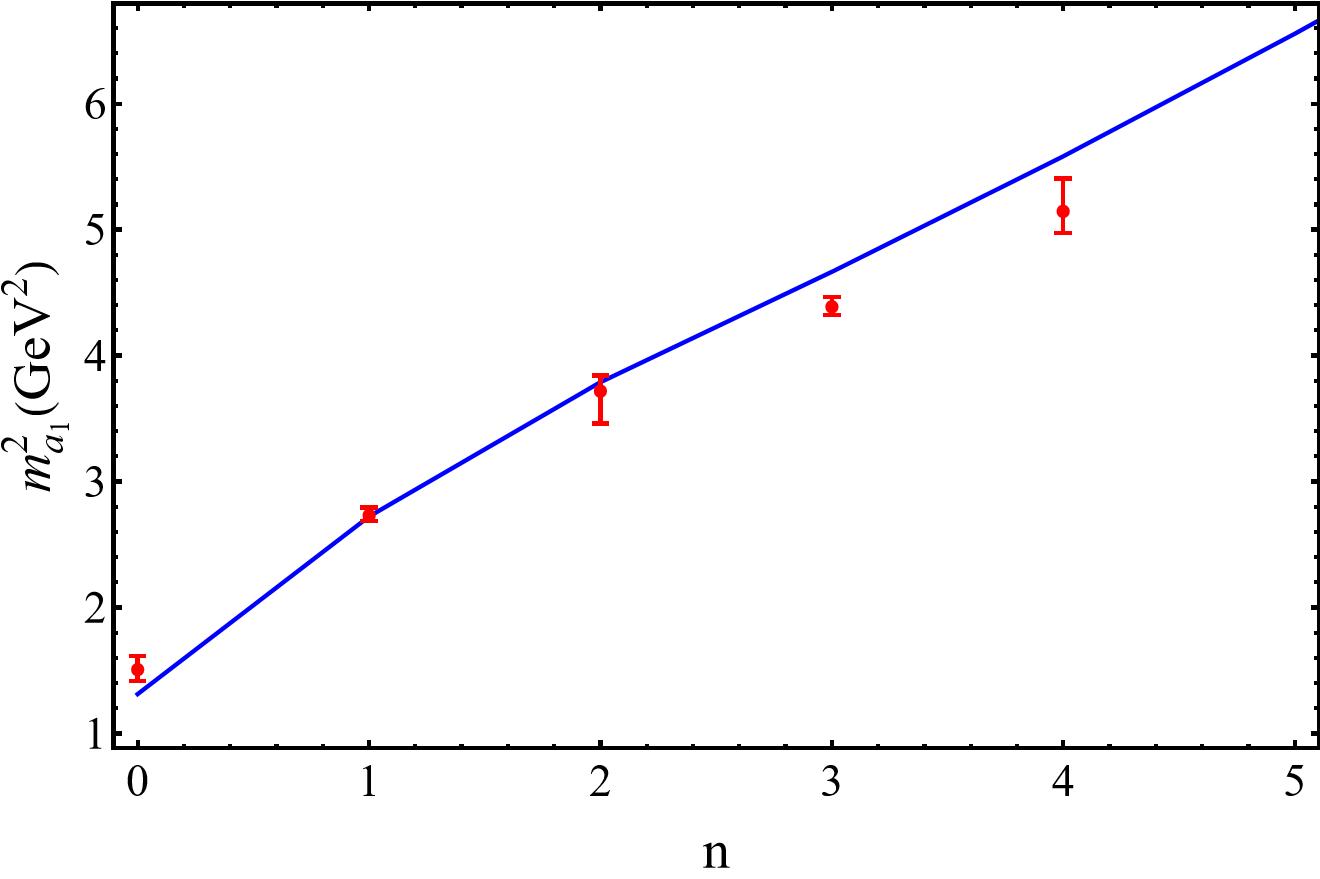}}
    \caption{Mass spectra of the $\pi$, $f_0$, $\rho$, and $a_1$ mesons obtained from a simultaneous fit with the modified parametrizations of $\lambda(z)$ and $m_5^2(z)$.}
    \label{fig:mn_all_scalarfit}
\end{figure}

\begin{table}[htpb]
    \centering
    \caption{Comparison of the meson decay constants obtained from the simultaneous fit including the scalar sector with their experimental values.}
    \label{tab:decay_scalarfit}
    \begin{tabular}{cccc}
        \toprule
         & $f_\pi$ (MeV) & $F_\rho^{1/2}$ (MeV) & $F_{a_1}^{1/2}$ (MeV) \\
        \midrule
        Exp. (MeV) & $92.4\pm0.35$ & $346.2\pm1.4$ & $433\pm13$ \\
        Model (MeV) & 66 & 286 & 391 \\
        \bottomrule
    \end{tabular}
\end{table}

The corresponding boundary conditions are chosen as $S_n(z\to0)=0$ and $\partial_z S_n(z\to\infty)=0$. The resulting mass spectra of pseudoscalar, scalar, vector, and axial-vector mesons are presented in Table~\ref{tab:allspectra_scalarfit} and Fig.~\ref{fig:mn_all_scalarfit}. The results show that the modified model provides a simultaneous description of the mass spectra in all four meson channels, with good agreement with experimental data.

The meson decay constants are calculated using the same definitions as in Eqs.~\eqref{eq:fpi}--\eqref{eq:fa1}. However, the resulting pion decay constant reveals an important limitation of the modified model. With the parametrizations adopted in the previous sections, the pion decay constant can be accurately reproduced at its experimental value of $f_\pi=92.4~\text{MeV}$. After introducing the $z$-dependent quartic coupling $\lambda(z)$ and modifying the effective five-dimensional scalar mass $m_5^2(z)$, the description of the scalar meson spectrum is substantially improved, but the resulting value of $f_\pi$ decreases to approximately $66~\text{MeV}$, considerably below its experimental value. This discrepancy indicates that, despite the successful simultaneous description of all four meson spectra, achieving an equally satisfactory description of the meson decay constants remains a challenge within the present parametrization. The numerical results for the decay constants are summarized in Table~\ref{tab:decay_scalarfit}.

\section{Conclusion}

In this work, we have constructed a unified holographic QCD framework by combining an Einstein--dilaton gravitational background with an improved soft-wall AdS/QCD model. By adopting a suitable dilaton potential and numerically solving the background field equations, we obtained a family of black-hole solutions that yield a QCD equation of state at vanishing chemical potential in quantitative agreement with lattice QCD results. This construction provides a thermodynamically constrained gravitational background for the subsequent investigation of hadronic properties.

Within this framework, we have performed a systematic analysis of the light-meson sector. By introducing a suitable dilaton profile and a $z$-dependent bulk scalar mass, the improved soft-wall model provides a unified description of the mass spectra and decay constants of pseudoscalar, vector, and axial-vector mesons. In particular, both the ground-state masses and the radial excitation spectra are well reproduced, with the resulting Regge trajectories exhibiting the expected approximately linear behavior. The calculated decay constants are also in good agreement with experimental values, indicating that the model captures not only the spectral properties but also important dynamical features of light mesons. These results demonstrate the potential of the present framework to accommodate the essential features of confinement and chiral symmetry breaking within a thermodynamically constrained holographic setting.

We have further investigated the transition form factor of the neutral pion within the same framework. In the singly virtual case, the model prediction agrees well with the available experimental data and correctly reproduces the Brodsky--Lepage asymptotic behavior at large photon virtualities. In the symmetric doubly virtual case, the numerical results are also consistent with dispersive determinations. Compared with its singly virtual counterpart, the doubly virtual form factor is more sensitive to the intermediate- and short-distance structure of the holographic pion wave function. The pion transition form factor thus provides a complementary test of the physical consistency of the holographic wave functions obtained from the meson-sector fit and of the model's ability to describe the electromagnetic structure of hadrons.

Despite these encouraging results, the original parametrization does not provide a satisfactory description of the scalar meson spectrum. To overcome this limitation, we further refined the chiral potential by introducing a $z$-dependent quartic coupling $\lambda(z)$ and modifying the five-dimensional scalar mass term $m_5^2(z)$, while keeping the gravitational background and the soft-wall dilaton profile unchanged. With these modifications, the model achieves a simultaneous description of the pseudoscalar, scalar, vector, and axial-vector meson spectra in good agreement with experimental data. Nevertheless, the resulting pion decay constant is considerably smaller than its experimental value, indicating that a simultaneous and quantitatively accurate description of both the mass spectra and decay constants in all meson channels remains a challenge.

Several aspects of the present framework warrant further investigation. In particular, the current study is restricted to vanishing chemical potential. A natural extension would be to incorporate a Maxwell sector into the gravitational action, thereby extending the framework to finite baryon chemical potential and enabling a systematic investigation of the evolution of hadronic properties in dense QCD matter. Further improvements of the chiral potential are also desirable to achieve a more consistent description of meson spectra and decay constants. Ultimately, incorporating the backreaction of the flavor sector on the gravitational background would constitute an important step toward a fully self-consistent holographic description of QCD thermodynamics and hadronic properties.

\section*{Acknowledgments}
The authors are grateful to  Xin-Yi Liu for the technical assistance regarding numerical algorithms. This work is supported by Hunan Provincial Natural Science Foundation of China (Grant No.2024JJ3004) and the Hunan Province Major Basic Research Projects (Grant No.2026JC0006).

\bibliography{ref}

\begin{thebibliography}{96}%
\makeatletter
\providecommand \@ifxundefined [1]{%
 \@ifx{#1\undefined}
}%
\providecommand \@ifnum [1]{%
 \ifnum #1\expandafter \@firstoftwo
 \else \expandafter \@secondoftwo
 \fi
}%
\providecommand \@ifx [1]{%
 \ifx #1\expandafter \@firstoftwo
 \else \expandafter \@secondoftwo
 \fi
}%
\providecommand \natexlab [1]{#1}%
\providecommand \enquote  [1]{``#1''}%
\providecommand \bibnamefont  [1]{#1}%
\providecommand \bibfnamefont [1]{#1}%
\providecommand \citenamefont [1]{#1}%
\providecommand \href@noop [0]{\@secondoftwo}%
\providecommand \href [0]{\begingroup \@sanitize@url \@href}%
\providecommand \@href[1]{\@@startlink{#1}\@@href}%
\providecommand \@@href[1]{\endgroup#1\@@endlink}%
\providecommand \@sanitize@url [0]{\catcode `\\12\catcode `\$12\catcode
  `\&12\catcode `\#12\catcode `\^12\catcode `\_12\catcode `\%12\relax}%
\providecommand \@@startlink[1]{}%
\providecommand \@@endlink[0]{}%
\providecommand \url  [0]{\begingroup\@sanitize@url \@url }%
\providecommand \@url [1]{\endgroup\@href {#1}{\urlprefix }}%
\providecommand \urlprefix  [0]{URL }%
\providecommand \Eprint [0]{\href }%
\providecommand \doibase [0]{https://doi.org/}%
\providecommand \selectlanguage [0]{\@gobble}%
\providecommand \bibinfo  [0]{\@secondoftwo}%
\providecommand \bibfield  [0]{\@secondoftwo}%
\providecommand \translation [1]{[#1]}%
\providecommand \BibitemOpen [0]{}%
\providecommand \bibitemStop [0]{}%
\providecommand \bibitemNoStop [0]{.\EOS\space}%
\providecommand \EOS [0]{\spacefactor3000\relax}%
\providecommand \BibitemShut  [1]{\csname bibitem#1\endcsname}%
\let\auto@bib@innerbib\@empty
\bibitem [{\citenamefont {Gross}\ and\ \citenamefont
  {Wilczek}(1973)}]{Gross:1973id}%
  \BibitemOpen
  \bibfield  {author} {\bibinfo {author} {\bibfnamefont {D.~J.}\ \bibnamefont
  {Gross}}\ and\ \bibinfo {author} {\bibfnamefont {F.}~\bibnamefont
  {Wilczek}},\ }\bibfield  {title} {\bibinfo {title} {{Ultraviolet Behavior of
  Nonabelian Gauge Theories}},\ }\href
  {https://doi.org/10.1103/PhysRevLett.30.1343} {\bibfield  {journal} {\bibinfo
   {journal} {Phys. Rev. Lett.}\ }\textbf {\bibinfo {volume} {30}},\ \bibinfo
  {pages} {1343} (\bibinfo {year} {1973})}\BibitemShut {NoStop}%
\bibitem [{\citenamefont {Politzer}(1973)}]{Politzer:1973fx}%
  \BibitemOpen
  \bibfield  {author} {\bibinfo {author} {\bibfnamefont {H.~D.}\ \bibnamefont
  {Politzer}},\ }\bibfield  {title} {\bibinfo {title} {{Reliable Perturbative
  Results for Strong Interactions?}},\ }\href
  {https://doi.org/10.1103/PhysRevLett.30.1346} {\bibfield  {journal} {\bibinfo
   {journal} {Phys. Rev. Lett.}\ }\textbf {\bibinfo {volume} {30}},\ \bibinfo
  {pages} {1346} (\bibinfo {year} {1973})}\BibitemShut {NoStop}%
\bibitem [{\citenamefont {Wilczek}(2005)}]{Wilczek:2005az}%
  \BibitemOpen
  \bibfield  {author} {\bibinfo {author} {\bibfnamefont {F.}~\bibnamefont
  {Wilczek}},\ }\bibfield  {title} {\bibinfo {title} {{Asymptotic freedom: From
  paradox to paradigm}},\ }\href {https://doi.org/10.1103/RevModPhys.77.857}
  {\bibfield  {journal} {\bibinfo  {journal} {Proc. Nat. Acad. Sci.}\ }\textbf
  {\bibinfo {volume} {102}},\ \bibinfo {pages} {8403} (\bibinfo {year}
  {2005})},\ \Eprint {https://arxiv.org/abs/hep-ph/0502113}
  {arXiv:hep-ph/0502113} \BibitemShut {NoStop}%
\bibitem [{\citenamefont {Durr}\ \emph {et~al.}(2008)\citenamefont {Durr} \emph
  {et~al.}}]{BMW:2008jgk}%
  \BibitemOpen
  \bibfield  {author} {\bibinfo {author} {\bibfnamefont {S.}~\bibnamefont
  {Durr}} \emph {et~al.} (\bibinfo {collaboration} {BMW}),\ }\bibfield  {title}
  {\bibinfo {title} {{Ab-Initio Determination of Light Hadron Masses}},\ }\href
  {https://doi.org/10.1126/science.1163233} {\bibfield  {journal} {\bibinfo
  {journal} {Science}\ }\textbf {\bibinfo {volume} {322}},\ \bibinfo {pages}
  {1224} (\bibinfo {year} {2008})},\ \Eprint {https://arxiv.org/abs/0906.3599}
  {arXiv:0906.3599 [hep-lat]} \BibitemShut {NoStop}%
\bibitem [{\citenamefont {Nambu}\ and\ \citenamefont
  {Jona-Lasinio}(1961)}]{Nambu:1961tp}%
  \BibitemOpen
  \bibfield  {author} {\bibinfo {author} {\bibfnamefont {Y.}~\bibnamefont
  {Nambu}}\ and\ \bibinfo {author} {\bibfnamefont {G.}~\bibnamefont
  {Jona-Lasinio}},\ }\bibfield  {title} {\bibinfo {title} {{Dynamical Model of
  Elementary Particles Based on an Analogy with Superconductivity. 1.}},\
  }\href {https://doi.org/10.1103/PhysRev.122.345} {\bibfield  {journal}
  {\bibinfo  {journal} {Phys. Rev.}\ }\textbf {\bibinfo {volume} {122}},\
  \bibinfo {pages} {345} (\bibinfo {year} {1961})}\BibitemShut {NoStop}%
\bibitem [{\citenamefont {Goldstone}(1961)}]{Goldstone:1961eq}%
  \BibitemOpen
  \bibfield  {author} {\bibinfo {author} {\bibfnamefont {J.}~\bibnamefont
  {Goldstone}},\ }\bibfield  {title} {\bibinfo {title} {{Field Theories with
  Superconductor Solutions}},\ }\href {https://doi.org/10.1007/BF02812722}
  {\bibfield  {journal} {\bibinfo  {journal} {Nuovo Cim.}\ }\textbf {\bibinfo
  {volume} {19}},\ \bibinfo {pages} {154} (\bibinfo {year} {1961})}\BibitemShut
  {NoStop}%
\bibitem [{\citenamefont {Pisarski}\ and\ \citenamefont
  {Wilczek}(1984)}]{Pisarski:1983ms}%
  \BibitemOpen
  \bibfield  {author} {\bibinfo {author} {\bibfnamefont {R.~D.}\ \bibnamefont
  {Pisarski}}\ and\ \bibinfo {author} {\bibfnamefont {F.}~\bibnamefont
  {Wilczek}},\ }\bibfield  {title} {\bibinfo {title} {{Remarks on the Chiral
  Phase Transition in Chromodynamics}},\ }\href
  {https://doi.org/10.1103/PhysRevD.29.338} {\bibfield  {journal} {\bibinfo
  {journal} {Phys. Rev. D}\ }\textbf {\bibinfo {volume} {29}},\ \bibinfo
  {pages} {338} (\bibinfo {year} {1984})}\BibitemShut {NoStop}%
\bibitem [{\citenamefont {Laermann}\ and\ \citenamefont
  {Philipsen}(2003)}]{Laermann:2003cv}%
  \BibitemOpen
  \bibfield  {author} {\bibinfo {author} {\bibfnamefont {E.}~\bibnamefont
  {Laermann}}\ and\ \bibinfo {author} {\bibfnamefont {O.}~\bibnamefont
  {Philipsen}},\ }\bibfield  {title} {\bibinfo {title} {{The Status of lattice
  QCD at finite temperature}},\ }\href
  {https://doi.org/10.1146/annurev.nucl.53.041002.110609} {\bibfield  {journal}
  {\bibinfo  {journal} {Ann. Rev. Nucl. Part. Sci.}\ }\textbf {\bibinfo
  {volume} {53}},\ \bibinfo {pages} {163} (\bibinfo {year} {2003})},\ \Eprint
  {https://arxiv.org/abs/hep-ph/0303042} {arXiv:hep-ph/0303042} \BibitemShut
  {NoStop}%
\bibitem [{\citenamefont {Ding}\ \emph {et~al.}(2015)\citenamefont {Ding},
  \citenamefont {Karsch},\ and\ \citenamefont {Mukherjee}}]{Ding:2015ona}%
  \BibitemOpen
  \bibfield  {author} {\bibinfo {author} {\bibfnamefont {H.-T.}\ \bibnamefont
  {Ding}}, \bibinfo {author} {\bibfnamefont {F.}~\bibnamefont {Karsch}},\ and\
  \bibinfo {author} {\bibfnamefont {S.}~\bibnamefont {Mukherjee}},\ }\bibfield
  {title} {\bibinfo {title} {{Thermodynamics of strong-interaction matter from
  Lattice QCD}},\ }\href {https://doi.org/10.1142/S0218301315300076} {\bibfield
   {journal} {\bibinfo  {journal} {Int. J. Mod. Phys. E}\ }\textbf {\bibinfo
  {volume} {24}},\ \bibinfo {pages} {1530007} (\bibinfo {year} {2015})},\
  \Eprint {https://arxiv.org/abs/1504.05274} {arXiv:1504.05274 [hep-lat]}
  \BibitemShut {NoStop}%
\bibitem [{\citenamefont {Fukushima}\ and\ \citenamefont
  {Hatsuda}(2011)}]{Fukushima:2010bq}%
  \BibitemOpen
  \bibfield  {author} {\bibinfo {author} {\bibfnamefont {K.}~\bibnamefont
  {Fukushima}}\ and\ \bibinfo {author} {\bibfnamefont {T.}~\bibnamefont
  {Hatsuda}},\ }\bibfield  {title} {\bibinfo {title} {{The phase diagram of
  dense QCD}},\ }\href {https://doi.org/10.1088/0034-4885/74/1/014001}
  {\bibfield  {journal} {\bibinfo  {journal} {Rept. Prog. Phys.}\ }\textbf
  {\bibinfo {volume} {74}},\ \bibinfo {pages} {014001} (\bibinfo {year}
  {2011})},\ \Eprint {https://arxiv.org/abs/1005.4814} {arXiv:1005.4814
  [hep-ph]} \BibitemShut {NoStop}%
\bibitem [{\citenamefont {Fischer}(2019)}]{Fischer:2018sdj}%
  \BibitemOpen
  \bibfield  {author} {\bibinfo {author} {\bibfnamefont {C.~S.}\ \bibnamefont
  {Fischer}},\ }\bibfield  {title} {\bibinfo {title} {{QCD at finite
  temperature and chemical potential from Dyson{\textendash}Schwinger
  equations}},\ }\href {https://doi.org/10.1016/j.ppnp.2019.01.002} {\bibfield
  {journal} {\bibinfo  {journal} {Prog. Part. Nucl. Phys.}\ }\textbf {\bibinfo
  {volume} {105}},\ \bibinfo {pages} {1} (\bibinfo {year} {2019})},\ \Eprint
  {https://arxiv.org/abs/1810.12938} {arXiv:1810.12938 [hep-ph]} \BibitemShut
  {NoStop}%
\bibitem [{\citenamefont {Aoki}\ \emph {et~al.}(2006)\citenamefont {Aoki},
  \citenamefont {Endrodi}, \citenamefont {Fodor}, \citenamefont {Katz},\ and\
  \citenamefont {Szabo}}]{Aoki:2006we}%
  \BibitemOpen
  \bibfield  {author} {\bibinfo {author} {\bibfnamefont {Y.}~\bibnamefont
  {Aoki}}, \bibinfo {author} {\bibfnamefont {G.}~\bibnamefont {Endrodi}},
  \bibinfo {author} {\bibfnamefont {Z.}~\bibnamefont {Fodor}}, \bibinfo
  {author} {\bibfnamefont {S.~D.}\ \bibnamefont {Katz}},\ and\ \bibinfo
  {author} {\bibfnamefont {K.~K.}\ \bibnamefont {Szabo}},\ }\bibfield  {title}
  {\bibinfo {title} {{The Order of the quantum chromodynamics transition
  predicted by the standard model of particle physics}},\ }\href
  {https://doi.org/10.1038/nature05120} {\bibfield  {journal} {\bibinfo
  {journal} {Nature}\ }\textbf {\bibinfo {volume} {443}},\ \bibinfo {pages}
  {675} (\bibinfo {year} {2006})},\ \Eprint
  {https://arxiv.org/abs/hep-lat/0611014} {arXiv:hep-lat/0611014} \BibitemShut
  {NoStop}%
\bibitem [{\citenamefont {Borsanyi}\ \emph {et~al.}(2010)\citenamefont
  {Borsanyi}, \citenamefont {Endrodi}, \citenamefont {Fodor}, \citenamefont
  {Jakovac}, \citenamefont {Katz}, \citenamefont {Krieg}, \citenamefont
  {Ratti},\ and\ \citenamefont {Szabo}}]{Borsanyi:2010cj}%
  \BibitemOpen
  \bibfield  {author} {\bibinfo {author} {\bibfnamefont {S.}~\bibnamefont
  {Borsanyi}}, \bibinfo {author} {\bibfnamefont {G.}~\bibnamefont {Endrodi}},
  \bibinfo {author} {\bibfnamefont {Z.}~\bibnamefont {Fodor}}, \bibinfo
  {author} {\bibfnamefont {A.}~\bibnamefont {Jakovac}}, \bibinfo {author}
  {\bibfnamefont {S.~D.}\ \bibnamefont {Katz}}, \bibinfo {author}
  {\bibfnamefont {S.}~\bibnamefont {Krieg}}, \bibinfo {author} {\bibfnamefont
  {C.}~\bibnamefont {Ratti}},\ and\ \bibinfo {author} {\bibfnamefont {K.~K.}\
  \bibnamefont {Szabo}},\ }\bibfield  {title} {\bibinfo {title} {{The QCD
  equation of state with dynamical quarks}},\ }\href
  {https://doi.org/10.1007/JHEP11(2010)077} {\bibfield  {journal} {\bibinfo
  {journal} {JHEP}\ }\textbf {\bibinfo {volume} {11}},\ \bibinfo {pages}
  {077}},\ \Eprint {https://arxiv.org/abs/1007.2580} {arXiv:1007.2580
  [hep-lat]} \BibitemShut {NoStop}%
\bibitem [{\citenamefont {Bazavov}\ \emph {et~al.}(2012)\citenamefont {Bazavov}
  \emph {et~al.}}]{Bazavov:2011nk}%
  \BibitemOpen
  \bibfield  {author} {\bibinfo {author} {\bibfnamefont {A.}~\bibnamefont
  {Bazavov}} \emph {et~al.},\ }\bibfield  {title} {\bibinfo {title} {{The
  chiral and deconfinement aspects of the QCD transition}},\ }\href
  {https://doi.org/10.1103/PhysRevD.85.054503} {\bibfield  {journal} {\bibinfo
  {journal} {Phys. Rev. D}\ }\textbf {\bibinfo {volume} {85}},\ \bibinfo
  {pages} {054503} (\bibinfo {year} {2012})},\ \Eprint
  {https://arxiv.org/abs/1111.1710} {arXiv:1111.1710 [hep-lat]} \BibitemShut
  {NoStop}%
\bibitem [{\citenamefont {Bhattacharya}\ \emph {et~al.}(2014)\citenamefont
  {Bhattacharya} \emph {et~al.}}]{Bhattacharya:2014ara}%
  \BibitemOpen
  \bibfield  {author} {\bibinfo {author} {\bibfnamefont {T.}~\bibnamefont
  {Bhattacharya}} \emph {et~al.},\ }\bibfield  {title} {\bibinfo {title} {{QCD
  Phase Transition with Chiral Quarks and Physical Quark Masses}},\ }\href
  {https://doi.org/10.1103/PhysRevLett.113.082001} {\bibfield  {journal}
  {\bibinfo  {journal} {Phys. Rev. Lett.}\ }\textbf {\bibinfo {volume} {113}},\
  \bibinfo {pages} {082001} (\bibinfo {year} {2014})},\ \Eprint
  {https://arxiv.org/abs/1402.5175} {arXiv:1402.5175 [hep-lat]} \BibitemShut
  {NoStop}%
\bibitem [{\citenamefont {Borsanyi}\ \emph {et~al.}(2014)\citenamefont
  {Borsanyi}, \citenamefont {Fodor}, \citenamefont {Hoelbling}, \citenamefont
  {Katz}, \citenamefont {Krieg},\ and\ \citenamefont
  {Szabo}}]{Borsanyi:2013bia}%
  \BibitemOpen
  \bibfield  {author} {\bibinfo {author} {\bibfnamefont {S.}~\bibnamefont
  {Borsanyi}}, \bibinfo {author} {\bibfnamefont {Z.}~\bibnamefont {Fodor}},
  \bibinfo {author} {\bibfnamefont {C.}~\bibnamefont {Hoelbling}}, \bibinfo
  {author} {\bibfnamefont {S.~D.}\ \bibnamefont {Katz}}, \bibinfo {author}
  {\bibfnamefont {S.}~\bibnamefont {Krieg}},\ and\ \bibinfo {author}
  {\bibfnamefont {K.~K.}\ \bibnamefont {Szabo}},\ }\bibfield  {title} {\bibinfo
  {title} {{Full result for the QCD equation of state with 2+1 flavors}},\
  }\href {https://doi.org/10.1016/j.physletb.2014.01.007} {\bibfield  {journal}
  {\bibinfo  {journal} {Phys. Lett. B}\ }\textbf {\bibinfo {volume} {730}},\
  \bibinfo {pages} {99} (\bibinfo {year} {2014})},\ \Eprint
  {https://arxiv.org/abs/1309.5258} {arXiv:1309.5258 [hep-lat]} \BibitemShut
  {NoStop}%
\bibitem [{\citenamefont {Bazavov}\ \emph {et~al.}(2014)\citenamefont {Bazavov}
  \emph {et~al.}}]{HotQCD:2014kol}%
  \BibitemOpen
  \bibfield  {author} {\bibinfo {author} {\bibfnamefont {A.}~\bibnamefont
  {Bazavov}} \emph {et~al.} (\bibinfo {collaboration} {HotQCD}),\ }\bibfield
  {title} {\bibinfo {title} {{Equation of state in ( 2+1 )-flavor QCD}},\
  }\href {https://doi.org/10.1103/PhysRevD.90.094503} {\bibfield  {journal}
  {\bibinfo  {journal} {Phys. Rev. D}\ }\textbf {\bibinfo {volume} {90}},\
  \bibinfo {pages} {094503} (\bibinfo {year} {2014})},\ \Eprint
  {https://arxiv.org/abs/1407.6387} {arXiv:1407.6387 [hep-lat]} \BibitemShut
  {NoStop}%
\bibitem [{\citenamefont {Muroya}\ \emph {et~al.}(2003)\citenamefont {Muroya},
  \citenamefont {Nakamura}, \citenamefont {Nonaka},\ and\ \citenamefont
  {Takaishi}}]{Muroya:2003qs}%
  \BibitemOpen
  \bibfield  {author} {\bibinfo {author} {\bibfnamefont {S.}~\bibnamefont
  {Muroya}}, \bibinfo {author} {\bibfnamefont {A.}~\bibnamefont {Nakamura}},
  \bibinfo {author} {\bibfnamefont {C.}~\bibnamefont {Nonaka}},\ and\ \bibinfo
  {author} {\bibfnamefont {T.}~\bibnamefont {Takaishi}},\ }\bibfield  {title}
  {\bibinfo {title} {{Lattice QCD at finite density: An Introductory review}},\
  }\href {https://doi.org/10.1143/PTP.110.615} {\bibfield  {journal} {\bibinfo
  {journal} {Prog. Theor. Phys.}\ }\textbf {\bibinfo {volume} {110}},\ \bibinfo
  {pages} {615} (\bibinfo {year} {2003})},\ \Eprint
  {https://arxiv.org/abs/hep-lat/0306031} {arXiv:hep-lat/0306031} \BibitemShut
  {NoStop}%
\bibitem [{\citenamefont {Stephanov}(2004)}]{Stephanov:2004wx}%
  \BibitemOpen
  \bibfield  {author} {\bibinfo {author} {\bibfnamefont {M.~A.}\ \bibnamefont
  {Stephanov}},\ }\bibfield  {title} {\bibinfo {title} {{QCD Phase Diagram and
  the Critical Point}},\ }\href {https://doi.org/10.1143/PTPS.153.139}
  {\bibfield  {journal} {\bibinfo  {journal} {Prog. Theor. Phys. Suppl.}\
  }\textbf {\bibinfo {volume} {153}},\ \bibinfo {pages} {139} (\bibinfo {year}
  {2004})},\ \Eprint {https://arxiv.org/abs/hep-ph/0402115}
  {arXiv:hep-ph/0402115} \BibitemShut {NoStop}%
\bibitem [{\citenamefont {Hatsuda}\ and\ \citenamefont
  {Kunihiro}(1994)}]{Hatsuda:1994pi}%
  \BibitemOpen
  \bibfield  {author} {\bibinfo {author} {\bibfnamefont {T.}~\bibnamefont
  {Hatsuda}}\ and\ \bibinfo {author} {\bibfnamefont {T.}~\bibnamefont
  {Kunihiro}},\ }\bibfield  {title} {\bibinfo {title} {{QCD phenomenology based
  on a chiral effective Lagrangian}},\ }\href
  {https://doi.org/10.1016/0370-1573(94)90022-1} {\bibfield  {journal}
  {\bibinfo  {journal} {Phys. Rept.}\ }\textbf {\bibinfo {volume} {247}},\
  \bibinfo {pages} {221} (\bibinfo {year} {1994})},\ \Eprint
  {https://arxiv.org/abs/hep-ph/9401310} {arXiv:hep-ph/9401310} \BibitemShut
  {NoStop}%
\bibitem [{\citenamefont {Gasser}\ and\ \citenamefont
  {Leutwyler}(1985)}]{Gasser:1984gg}%
  \BibitemOpen
  \bibfield  {author} {\bibinfo {author} {\bibfnamefont {J.}~\bibnamefont
  {Gasser}}\ and\ \bibinfo {author} {\bibfnamefont {H.}~\bibnamefont
  {Leutwyler}},\ }\bibfield  {title} {\bibinfo {title} {{Chiral Perturbation
  Theory: Expansions in the Mass of the Strange Quark}},\ }\href
  {https://doi.org/10.1016/0550-3213(85)90492-4} {\bibfield  {journal}
  {\bibinfo  {journal} {Nucl. Phys. B}\ }\textbf {\bibinfo {volume} {250}},\
  \bibinfo {pages} {465} (\bibinfo {year} {1985})}\BibitemShut {NoStop}%
\bibitem [{\citenamefont {Weinberg}(1979)}]{Weinberg:1978kz}%
  \BibitemOpen
  \bibfield  {author} {\bibinfo {author} {\bibfnamefont {S.}~\bibnamefont
  {Weinberg}},\ }\bibfield  {title} {\bibinfo {title} {{Phenomenological
  Lagrangians}},\ }\href {https://doi.org/10.1016/0378-4371(79)90223-1}
  {\bibfield  {journal} {\bibinfo  {journal} {Physica A}\ }\textbf {\bibinfo
  {volume} {96}},\ \bibinfo {pages} {327} (\bibinfo {year} {1979})}\BibitemShut
  {NoStop}%
\bibitem [{\citenamefont {Scherer}(2003)}]{Scherer:2002tk}%
  \BibitemOpen
  \bibfield  {author} {\bibinfo {author} {\bibfnamefont {S.}~\bibnamefont
  {Scherer}},\ }\bibfield  {title} {\bibinfo {title} {{Introduction to chiral
  perturbation theory}},\ }\href@noop {} {\bibfield  {journal} {\bibinfo
  {journal} {Adv. Nucl. Phys.}\ }\textbf {\bibinfo {volume} {27}},\ \bibinfo
  {pages} {277} (\bibinfo {year} {2003})},\ \Eprint
  {https://arxiv.org/abs/hep-ph/0210398} {arXiv:hep-ph/0210398} \BibitemShut
  {NoStop}%
\bibitem [{\citenamefont {Bernard}(2008)}]{Bernard:2007zu}%
  \BibitemOpen
  \bibfield  {author} {\bibinfo {author} {\bibfnamefont {V.}~\bibnamefont
  {Bernard}},\ }\bibfield  {title} {\bibinfo {title} {{Chiral Perturbation
  Theory and Baryon Properties}},\ }\href
  {https://doi.org/10.1016/j.ppnp.2007.07.001} {\bibfield  {journal} {\bibinfo
  {journal} {Prog. Part. Nucl. Phys.}\ }\textbf {\bibinfo {volume} {60}},\
  \bibinfo {pages} {82} (\bibinfo {year} {2008})},\ \Eprint
  {https://arxiv.org/abs/0706.0312} {arXiv:0706.0312 [hep-ph]} \BibitemShut
  {NoStop}%
\bibitem [{\citenamefont {Maldacena}(1998)}]{Maldacena:1997re}%
  \BibitemOpen
  \bibfield  {author} {\bibinfo {author} {\bibfnamefont {J.~M.}\ \bibnamefont
  {Maldacena}},\ }\bibfield  {title} {\bibinfo {title} {{The Large $N$ limit of
  superconformal field theories and supergravity}},\ }\href
  {https://doi.org/10.4310/ATMP.1998.v2.n2.a1} {\bibfield  {journal} {\bibinfo
  {journal} {Adv. Theor. Math. Phys.}\ }\textbf {\bibinfo {volume} {2}},\
  \bibinfo {pages} {231} (\bibinfo {year} {1998})},\ \Eprint
  {https://arxiv.org/abs/hep-th/9711200} {arXiv:hep-th/9711200} \BibitemShut
  {NoStop}%
\bibitem [{\citenamefont {Gubser}\ \emph {et~al.}(1998)\citenamefont {Gubser},
  \citenamefont {Klebanov},\ and\ \citenamefont {Polyakov}}]{Gubser:1998bc}%
  \BibitemOpen
  \bibfield  {author} {\bibinfo {author} {\bibfnamefont {S.~S.}\ \bibnamefont
  {Gubser}}, \bibinfo {author} {\bibfnamefont {I.~R.}\ \bibnamefont
  {Klebanov}},\ and\ \bibinfo {author} {\bibfnamefont {A.~M.}\ \bibnamefont
  {Polyakov}},\ }\bibfield  {title} {\bibinfo {title} {{Gauge theory
  correlators from noncritical string theory}},\ }\href
  {https://doi.org/10.1016/S0370-2693(98)00377-3} {\bibfield  {journal}
  {\bibinfo  {journal} {Phys. Lett. B}\ }\textbf {\bibinfo {volume} {428}},\
  \bibinfo {pages} {105} (\bibinfo {year} {1998})},\ \Eprint
  {https://arxiv.org/abs/hep-th/9802109} {arXiv:hep-th/9802109} \BibitemShut
  {NoStop}%
\bibitem [{\citenamefont {Witten}(1998)}]{Witten:1998qj}%
  \BibitemOpen
  \bibfield  {author} {\bibinfo {author} {\bibfnamefont {E.}~\bibnamefont
  {Witten}},\ }\bibfield  {title} {\bibinfo {title} {{Anti de Sitter space and
  holography}},\ }\href {https://doi.org/10.4310/ATMP.1998.v2.n2.a2} {\bibfield
   {journal} {\bibinfo  {journal} {Adv. Theor. Math. Phys.}\ }\textbf {\bibinfo
  {volume} {2}},\ \bibinfo {pages} {253} (\bibinfo {year} {1998})},\ \Eprint
  {https://arxiv.org/abs/hep-th/9802150} {arXiv:hep-th/9802150} \BibitemShut
  {NoStop}%
\bibitem [{\citenamefont {Aharony}\ \emph {et~al.}(2000)\citenamefont
  {Aharony}, \citenamefont {Gubser}, \citenamefont {Maldacena}, \citenamefont
  {Ooguri},\ and\ \citenamefont {Oz}}]{Aharony:1999ti}%
  \BibitemOpen
  \bibfield  {author} {\bibinfo {author} {\bibfnamefont {O.}~\bibnamefont
  {Aharony}}, \bibinfo {author} {\bibfnamefont {S.~S.}\ \bibnamefont {Gubser}},
  \bibinfo {author} {\bibfnamefont {J.~M.}\ \bibnamefont {Maldacena}}, \bibinfo
  {author} {\bibfnamefont {H.}~\bibnamefont {Ooguri}},\ and\ \bibinfo {author}
  {\bibfnamefont {Y.}~\bibnamefont {Oz}},\ }\bibfield  {title} {\bibinfo
  {title} {{Large N field theories, string theory and gravity}},\ }\href
  {https://doi.org/10.1016/S0370-1573(99)00083-6} {\bibfield  {journal}
  {\bibinfo  {journal} {Phys. Rept.}\ }\textbf {\bibinfo {volume} {323}},\
  \bibinfo {pages} {183} (\bibinfo {year} {2000})},\ \Eprint
  {https://arxiv.org/abs/hep-th/9905111} {arXiv:hep-th/9905111} \BibitemShut
  {NoStop}%
\bibitem [{\citenamefont {Erdmenger}\ \emph {et~al.}(2008)\citenamefont
  {Erdmenger}, \citenamefont {Evans}, \citenamefont {Kirsch},\ and\
  \citenamefont {Threlfall}}]{Erdmenger:2007cm}%
  \BibitemOpen
  \bibfield  {author} {\bibinfo {author} {\bibfnamefont {J.}~\bibnamefont
  {Erdmenger}}, \bibinfo {author} {\bibfnamefont {N.}~\bibnamefont {Evans}},
  \bibinfo {author} {\bibfnamefont {I.}~\bibnamefont {Kirsch}},\ and\ \bibinfo
  {author} {\bibfnamefont {E.}~\bibnamefont {Threlfall}},\ }\bibfield  {title}
  {\bibinfo {title} {{Mesons in Gauge/Gravity Duals - A Review}},\ }\href
  {https://doi.org/10.1140/epja/i2007-10540-1} {\bibfield  {journal} {\bibinfo
  {journal} {Eur. Phys. J. A}\ }\textbf {\bibinfo {volume} {35}},\ \bibinfo
  {pages} {81} (\bibinfo {year} {2008})},\ \Eprint
  {https://arxiv.org/abs/0711.4467} {arXiv:0711.4467 [hep-th]} \BibitemShut
  {NoStop}%
\bibitem [{\citenamefont {Da~Rold}\ and\ \citenamefont
  {Pomarol}(2005)}]{DaRold:2005mxj}%
  \BibitemOpen
  \bibfield  {author} {\bibinfo {author} {\bibfnamefont {L.}~\bibnamefont
  {Da~Rold}}\ and\ \bibinfo {author} {\bibfnamefont {A.}~\bibnamefont
  {Pomarol}},\ }\bibfield  {title} {\bibinfo {title} {{Chiral symmetry breaking
  from five dimensional spaces}},\ }\href
  {https://doi.org/10.1016/j.nuclphysb.2005.05.009} {\bibfield  {journal}
  {\bibinfo  {journal} {Nucl. Phys. B}\ }\textbf {\bibinfo {volume} {721}},\
  \bibinfo {pages} {79} (\bibinfo {year} {2005})},\ \Eprint
  {https://arxiv.org/abs/hep-ph/0501218} {arXiv:hep-ph/0501218} \BibitemShut
  {NoStop}%
\bibitem [{\citenamefont {Erlich}\ \emph {et~al.}(2005)\citenamefont {Erlich},
  \citenamefont {Katz}, \citenamefont {Son},\ and\ \citenamefont
  {Stephanov}}]{Erlich:2005qh}%
  \BibitemOpen
  \bibfield  {author} {\bibinfo {author} {\bibfnamefont {J.}~\bibnamefont
  {Erlich}}, \bibinfo {author} {\bibfnamefont {E.}~\bibnamefont {Katz}},
  \bibinfo {author} {\bibfnamefont {D.~T.}\ \bibnamefont {Son}},\ and\ \bibinfo
  {author} {\bibfnamefont {M.~A.}\ \bibnamefont {Stephanov}},\ }\bibfield
  {title} {\bibinfo {title} {{QCD and a holographic model of hadrons}},\ }\href
  {https://doi.org/10.1103/PhysRevLett.95.261602} {\bibfield  {journal}
  {\bibinfo  {journal} {Phys. Rev. Lett.}\ }\textbf {\bibinfo {volume} {95}},\
  \bibinfo {pages} {261602} (\bibinfo {year} {2005})},\ \Eprint
  {https://arxiv.org/abs/hep-ph/0501128} {arXiv:hep-ph/0501128} \BibitemShut
  {NoStop}%
\bibitem [{\citenamefont {Karch}\ \emph {et~al.}(2006)\citenamefont {Karch},
  \citenamefont {Katz}, \citenamefont {Son},\ and\ \citenamefont
  {Stephanov}}]{Karch:2006pv}%
  \BibitemOpen
  \bibfield  {author} {\bibinfo {author} {\bibfnamefont {A.}~\bibnamefont
  {Karch}}, \bibinfo {author} {\bibfnamefont {E.}~\bibnamefont {Katz}},
  \bibinfo {author} {\bibfnamefont {D.~T.}\ \bibnamefont {Son}},\ and\ \bibinfo
  {author} {\bibfnamefont {M.~A.}\ \bibnamefont {Stephanov}},\ }\bibfield
  {title} {\bibinfo {title} {{Linear confinement and AdS/QCD}},\ }\href
  {https://doi.org/10.1103/PhysRevD.74.015005} {\bibfield  {journal} {\bibinfo
  {journal} {Phys. Rev. D}\ }\textbf {\bibinfo {volume} {74}},\ \bibinfo
  {pages} {015005} (\bibinfo {year} {2006})},\ \Eprint
  {https://arxiv.org/abs/hep-ph/0602229} {arXiv:hep-ph/0602229} \BibitemShut
  {NoStop}%
\bibitem [{\citenamefont {Kruczenski}\ \emph {et~al.}(2003)\citenamefont
  {Kruczenski}, \citenamefont {Mateos}, \citenamefont {Myers},\ and\
  \citenamefont {Winters}}]{Kruczenski:2003be}%
  \BibitemOpen
  \bibfield  {author} {\bibinfo {author} {\bibfnamefont {M.}~\bibnamefont
  {Kruczenski}}, \bibinfo {author} {\bibfnamefont {D.}~\bibnamefont {Mateos}},
  \bibinfo {author} {\bibfnamefont {R.~C.}\ \bibnamefont {Myers}},\ and\
  \bibinfo {author} {\bibfnamefont {D.~J.}\ \bibnamefont {Winters}},\
  }\bibfield  {title} {\bibinfo {title} {{Meson spectroscopy in AdS / CFT with
  flavor}},\ }\href {https://doi.org/10.1088/1126-6708/2003/07/049} {\bibfield
  {journal} {\bibinfo  {journal} {JHEP}\ }\textbf {\bibinfo {volume} {07}},\
  \bibinfo {pages} {049}},\ \Eprint {https://arxiv.org/abs/hep-th/0304032}
  {arXiv:hep-th/0304032} \BibitemShut {NoStop}%
\bibitem [{\citenamefont {Sakai}\ and\ \citenamefont
  {Sugimoto}(2005{\natexlab{a}})}]{Sakai:2004cn}%
  \BibitemOpen
  \bibfield  {author} {\bibinfo {author} {\bibfnamefont {T.}~\bibnamefont
  {Sakai}}\ and\ \bibinfo {author} {\bibfnamefont {S.}~\bibnamefont
  {Sugimoto}},\ }\bibfield  {title} {\bibinfo {title} {{Low energy hadron
  physics in holographic QCD}},\ }\href {https://doi.org/10.1143/PTP.113.843}
  {\bibfield  {journal} {\bibinfo  {journal} {Prog. Theor. Phys.}\ }\textbf
  {\bibinfo {volume} {113}},\ \bibinfo {pages} {843} (\bibinfo {year}
  {2005}{\natexlab{a}})},\ \Eprint {https://arxiv.org/abs/hep-th/0412141}
  {arXiv:hep-th/0412141} \BibitemShut {NoStop}%
\bibitem [{\citenamefont {Sakai}\ and\ \citenamefont
  {Sugimoto}(2005{\natexlab{b}})}]{Sakai:2005yt}%
  \BibitemOpen
  \bibfield  {author} {\bibinfo {author} {\bibfnamefont {T.}~\bibnamefont
  {Sakai}}\ and\ \bibinfo {author} {\bibfnamefont {S.}~\bibnamefont
  {Sugimoto}},\ }\bibfield  {title} {\bibinfo {title} {{More on a holographic
  dual of QCD}},\ }\href {https://doi.org/10.1143/PTP.114.1083} {\bibfield
  {journal} {\bibinfo  {journal} {Prog. Theor. Phys.}\ }\textbf {\bibinfo
  {volume} {114}},\ \bibinfo {pages} {1083} (\bibinfo {year}
  {2005}{\natexlab{b}})},\ \Eprint {https://arxiv.org/abs/hep-th/0507073}
  {arXiv:hep-th/0507073} \BibitemShut {NoStop}%
\bibitem [{\citenamefont {Gherghetta}\ \emph {et~al.}(2009)\citenamefont
  {Gherghetta}, \citenamefont {Kapusta},\ and\ \citenamefont
  {Kelley}}]{Gherghetta:2009ac}%
  \BibitemOpen
  \bibfield  {author} {\bibinfo {author} {\bibfnamefont {T.}~\bibnamefont
  {Gherghetta}}, \bibinfo {author} {\bibfnamefont {J.~I.}\ \bibnamefont
  {Kapusta}},\ and\ \bibinfo {author} {\bibfnamefont {T.~M.}\ \bibnamefont
  {Kelley}},\ }\bibfield  {title} {\bibinfo {title} {{Chiral symmetry breaking
  in the soft-wall AdS/QCD model}},\ }\href
  {https://doi.org/10.1103/PhysRevD.79.076003} {\bibfield  {journal} {\bibinfo
  {journal} {Phys. Rev. D}\ }\textbf {\bibinfo {volume} {79}},\ \bibinfo
  {pages} {076003} (\bibinfo {year} {2009})},\ \Eprint
  {https://arxiv.org/abs/0902.1998} {arXiv:0902.1998 [hep-ph]} \BibitemShut
  {NoStop}%
\bibitem [{\citenamefont {Fang}\ \emph
  {et~al.}(2016{\natexlab{a}})\citenamefont {Fang}, \citenamefont {Li},\ and\
  \citenamefont {Wu}}]{Fang:2016uer}%
  \BibitemOpen
  \bibfield  {author} {\bibinfo {author} {\bibfnamefont {Z.}~\bibnamefont
  {Fang}}, \bibinfo {author} {\bibfnamefont {D.}~\bibnamefont {Li}},\ and\
  \bibinfo {author} {\bibfnamefont {Y.-L.}\ \bibnamefont {Wu}},\ }\bibfield
  {title} {\bibinfo {title} {{IR-improved Soft-wall AdS/QCD Model for
  Baryons}},\ }\href {https://doi.org/10.1016/j.physletb.2016.01.045}
  {\bibfield  {journal} {\bibinfo  {journal} {Phys. Lett. B}\ }\textbf
  {\bibinfo {volume} {754}},\ \bibinfo {pages} {343} (\bibinfo {year}
  {2016}{\natexlab{a}})},\ \Eprint {https://arxiv.org/abs/1602.00379}
  {arXiv:1602.00379 [hep-ph]} \BibitemShut {NoStop}%
\bibitem [{\citenamefont {Cui}\ \emph {et~al.}(2016)\citenamefont {Cui},
  \citenamefont {Fang},\ and\ \citenamefont {Wu}}]{Cui:2013xva}%
  \BibitemOpen
  \bibfield  {author} {\bibinfo {author} {\bibfnamefont {L.-X.}\ \bibnamefont
  {Cui}}, \bibinfo {author} {\bibfnamefont {Z.}~\bibnamefont {Fang}},\ and\
  \bibinfo {author} {\bibfnamefont {Y.-L.}\ \bibnamefont {Wu}},\ }\bibfield
  {title} {\bibinfo {title} {{Infrared-Improved Soft-wall AdS/QCD Model for
  Mesons}},\ }\href {https://doi.org/10.1140/epjc/s10052-015-3866-y} {\bibfield
   {journal} {\bibinfo  {journal} {Eur. Phys. J. C}\ }\textbf {\bibinfo
  {volume} {76}},\ \bibinfo {pages} {22} (\bibinfo {year} {2016})},\ \Eprint
  {https://arxiv.org/abs/1310.6487} {arXiv:1310.6487 [hep-ph]} \BibitemShut
  {NoStop}%
\bibitem [{\citenamefont {Fang}\ \emph
  {et~al.}(2016{\natexlab{b}})\citenamefont {Fang}, \citenamefont {Wu},\ and\
  \citenamefont {Zhang}}]{Fang:2016nfj}%
  \BibitemOpen
  \bibfield  {author} {\bibinfo {author} {\bibfnamefont {Z.}~\bibnamefont
  {Fang}}, \bibinfo {author} {\bibfnamefont {Y.-L.}\ \bibnamefont {Wu}},\ and\
  \bibinfo {author} {\bibfnamefont {L.}~\bibnamefont {Zhang}},\ }\bibfield
  {title} {\bibinfo {title} {{Chiral phase transition and meson spectrum in
  improved soft-wall AdS/QCD}},\ }\href
  {https://doi.org/10.1016/j.physletb.2016.09.009} {\bibfield  {journal}
  {\bibinfo  {journal} {Phys. Lett. B}\ }\textbf {\bibinfo {volume} {762}},\
  \bibinfo {pages} {86} (\bibinfo {year} {2016}{\natexlab{b}})},\ \Eprint
  {https://arxiv.org/abs/1604.02571} {arXiv:1604.02571 [hep-ph]} \BibitemShut
  {NoStop}%
\bibitem [{\citenamefont {Colangelo}\ \emph {et~al.}(2008)\citenamefont
  {Colangelo}, \citenamefont {De~Fazio}, \citenamefont {Giannuzzi},
  \citenamefont {Jugeau},\ and\ \citenamefont {Nicotri}}]{Colangelo:2008us}%
  \BibitemOpen
  \bibfield  {author} {\bibinfo {author} {\bibfnamefont {P.}~\bibnamefont
  {Colangelo}}, \bibinfo {author} {\bibfnamefont {F.}~\bibnamefont {De~Fazio}},
  \bibinfo {author} {\bibfnamefont {F.}~\bibnamefont {Giannuzzi}}, \bibinfo
  {author} {\bibfnamefont {F.}~\bibnamefont {Jugeau}},\ and\ \bibinfo {author}
  {\bibfnamefont {S.}~\bibnamefont {Nicotri}},\ }\bibfield  {title} {\bibinfo
  {title} {{Light scalar mesons in the soft-wall model of AdS/QCD}},\ }\href
  {https://doi.org/10.1103/PhysRevD.78.055009} {\bibfield  {journal} {\bibinfo
  {journal} {Phys. Rev. D}\ }\textbf {\bibinfo {volume} {78}},\ \bibinfo
  {pages} {055009} (\bibinfo {year} {2008})},\ \Eprint
  {https://arxiv.org/abs/0807.1054} {arXiv:0807.1054 [hep-ph]} \BibitemShut
  {NoStop}%
\bibitem [{\citenamefont {Sui}\ \emph {et~al.}(2011)\citenamefont {Sui},
  \citenamefont {Wu},\ and\ \citenamefont {Yang}}]{Sui:2010ay}%
  \BibitemOpen
  \bibfield  {author} {\bibinfo {author} {\bibfnamefont {Y.-Q.}\ \bibnamefont
  {Sui}}, \bibinfo {author} {\bibfnamefont {Y.-L.}\ \bibnamefont {Wu}},\ and\
  \bibinfo {author} {\bibfnamefont {Y.-B.}\ \bibnamefont {Yang}},\ }\bibfield
  {title} {\bibinfo {title} {{Predictive AdS/QCD Model for Mass Spectra of
  Mesons with Three Flavors}},\ }\href
  {https://doi.org/10.1103/PhysRevD.83.065030} {\bibfield  {journal} {\bibinfo
  {journal} {Phys. Rev. D}\ }\textbf {\bibinfo {volume} {83}},\ \bibinfo
  {pages} {065030} (\bibinfo {year} {2011})},\ \Eprint
  {https://arxiv.org/abs/1012.3518} {arXiv:1012.3518 [hep-ph]} \BibitemShut
  {NoStop}%
\bibitem [{\citenamefont {Kelley}\ \emph {et~al.}(2011)\citenamefont {Kelley},
  \citenamefont {Bartz},\ and\ \citenamefont {Kapusta}}]{Kelley:2010mu}%
  \BibitemOpen
  \bibfield  {author} {\bibinfo {author} {\bibfnamefont {T.~M.}\ \bibnamefont
  {Kelley}}, \bibinfo {author} {\bibfnamefont {S.~P.}\ \bibnamefont {Bartz}},\
  and\ \bibinfo {author} {\bibfnamefont {J.~I.}\ \bibnamefont {Kapusta}},\
  }\bibfield  {title} {\bibinfo {title} {{Pseudoscalar Mass Spectrum in a
  Soft-Wall Model of AdS/QCD}},\ }\href
  {https://doi.org/10.1103/PhysRevD.83.016002} {\bibfield  {journal} {\bibinfo
  {journal} {Phys. Rev. D}\ }\textbf {\bibinfo {volume} {83}},\ \bibinfo
  {pages} {016002} (\bibinfo {year} {2011})},\ \Eprint
  {https://arxiv.org/abs/1009.3009} {arXiv:1009.3009 [hep-ph]} \BibitemShut
  {NoStop}%
\bibitem [{\citenamefont {Li}\ \emph {et~al.}(2013)\citenamefont {Li},
  \citenamefont {Huang},\ and\ \citenamefont {Yan}}]{Li:2012ay}%
  \BibitemOpen
  \bibfield  {author} {\bibinfo {author} {\bibfnamefont {D.}~\bibnamefont
  {Li}}, \bibinfo {author} {\bibfnamefont {M.}~\bibnamefont {Huang}},\ and\
  \bibinfo {author} {\bibfnamefont {Q.-S.}\ \bibnamefont {Yan}},\ }\bibfield
  {title} {\bibinfo {title} {{A dynamical soft-wall holographic QCD model for
  chiral symmetry breaking and linear confinement}},\ }\href
  {https://doi.org/10.1140/epjc/s10052-013-2615-3} {\bibfield  {journal}
  {\bibinfo  {journal} {Eur. Phys. J. C}\ }\textbf {\bibinfo {volume} {73}},\
  \bibinfo {pages} {2615} (\bibinfo {year} {2013})},\ \Eprint
  {https://arxiv.org/abs/1206.2824} {arXiv:1206.2824 [hep-th]} \BibitemShut
  {NoStop}%
\bibitem [{\citenamefont {Fang}\ \emph {et~al.}(2019)\citenamefont {Fang},
  \citenamefont {Wu},\ and\ \citenamefont {Zhang}}]{Fang:2019lmd}%
  \BibitemOpen
  \bibfield  {author} {\bibinfo {author} {\bibfnamefont {Z.}~\bibnamefont
  {Fang}}, \bibinfo {author} {\bibfnamefont {Y.-L.}\ \bibnamefont {Wu}},\ and\
  \bibinfo {author} {\bibfnamefont {L.}~\bibnamefont {Zhang}},\ }\bibfield
  {title} {\bibinfo {title} {{Octet meson spectra and chiral phase diagram in
  the improved soft-wall AdS/QCD model}},\ }\href
  {https://doi.org/10.1103/PhysRevD.100.054008} {\bibfield  {journal} {\bibinfo
   {journal} {Phys. Rev. D}\ }\textbf {\bibinfo {volume} {100}},\ \bibinfo
  {pages} {054008} (\bibinfo {year} {2019})},\ \Eprint
  {https://arxiv.org/abs/1904.04695} {arXiv:1904.04695 [hep-ph]} \BibitemShut
  {NoStop}%
\bibitem [{\citenamefont {Li}\ and\ \citenamefont {Huang}(2013)}]{Li:2013oda}%
  \BibitemOpen
  \bibfield  {author} {\bibinfo {author} {\bibfnamefont {D.}~\bibnamefont
  {Li}}\ and\ \bibinfo {author} {\bibfnamefont {M.}~\bibnamefont {Huang}},\
  }\bibfield  {title} {\bibinfo {title} {{Dynamical holographic QCD model for
  glueball and light meson spectra}},\ }\href
  {https://doi.org/10.1007/JHEP11(2013)088} {\bibfield  {journal} {\bibinfo
  {journal} {JHEP}\ }\textbf {\bibinfo {volume} {11}},\ \bibinfo {pages}
  {088}},\ \Eprint {https://arxiv.org/abs/1303.6929} {arXiv:1303.6929 [hep-ph]}
  \BibitemShut {NoStop}%
\bibitem [{\citenamefont {Chelabi}\ \emph
  {et~al.}(2016{\natexlab{a}})\citenamefont {Chelabi}, \citenamefont {Fang},
  \citenamefont {Huang}, \citenamefont {Li},\ and\ \citenamefont
  {Wu}}]{Chelabi:2015gpc}%
  \BibitemOpen
  \bibfield  {author} {\bibinfo {author} {\bibfnamefont {K.}~\bibnamefont
  {Chelabi}}, \bibinfo {author} {\bibfnamefont {Z.}~\bibnamefont {Fang}},
  \bibinfo {author} {\bibfnamefont {M.}~\bibnamefont {Huang}}, \bibinfo
  {author} {\bibfnamefont {D.}~\bibnamefont {Li}},\ and\ \bibinfo {author}
  {\bibfnamefont {Y.-L.}\ \bibnamefont {Wu}},\ }\bibfield  {title} {\bibinfo
  {title} {{Chiral Phase Transition in the Soft-Wall Model of AdS/QCD}},\
  }\href {https://doi.org/10.1007/JHEP04(2016)036} {\bibfield  {journal}
  {\bibinfo  {journal} {JHEP}\ }\textbf {\bibinfo {volume} {04}},\ \bibinfo
  {pages} {036}},\ \Eprint {https://arxiv.org/abs/1512.06493} {arXiv:1512.06493
  [hep-ph]} \BibitemShut {NoStop}%
\bibitem [{\citenamefont {Fang}\ \emph {et~al.}(2018)\citenamefont {Fang},
  \citenamefont {Wu},\ and\ \citenamefont {Zhang}}]{Fang:2018vkp}%
  \BibitemOpen
  \bibfield  {author} {\bibinfo {author} {\bibfnamefont {Z.}~\bibnamefont
  {Fang}}, \bibinfo {author} {\bibfnamefont {Y.-L.}\ \bibnamefont {Wu}},\ and\
  \bibinfo {author} {\bibfnamefont {L.}~\bibnamefont {Zhang}},\ }\bibfield
  {title} {\bibinfo {title} {{Chiral Phase Transition with 2+1 quark flavors in
  an improved soft-wall AdS/QCD Model}},\ }\href
  {https://doi.org/10.1103/PhysRevD.98.114003} {\bibfield  {journal} {\bibinfo
  {journal} {Phys. Rev. D}\ }\textbf {\bibinfo {volume} {98}},\ \bibinfo
  {pages} {114003} (\bibinfo {year} {2018})},\ \Eprint
  {https://arxiv.org/abs/1805.05019} {arXiv:1805.05019 [hep-ph]} \BibitemShut
  {NoStop}%
\bibitem [{\citenamefont {Bartz}\ and\ \citenamefont
  {Kapusta}(2014)}]{Bartz:2014oba}%
  \BibitemOpen
  \bibfield  {author} {\bibinfo {author} {\bibfnamefont {S.~P.}\ \bibnamefont
  {Bartz}}\ and\ \bibinfo {author} {\bibfnamefont {J.~I.}\ \bibnamefont
  {Kapusta}},\ }\bibfield  {title} {\bibinfo {title} {{Dynamical three-field
  AdS/QCD model}},\ }\href {https://doi.org/10.1103/PhysRevD.90.074034}
  {\bibfield  {journal} {\bibinfo  {journal} {Phys. Rev. D}\ }\textbf {\bibinfo
  {volume} {90}},\ \bibinfo {pages} {074034} (\bibinfo {year} {2014})},\
  \Eprint {https://arxiv.org/abs/1406.3859} {arXiv:1406.3859 [hep-ph]}
  \BibitemShut {NoStop}%
\bibitem [{\citenamefont {Chelabi}\ \emph
  {et~al.}(2016{\natexlab{b}})\citenamefont {Chelabi}, \citenamefont {Fang},
  \citenamefont {Huang}, \citenamefont {Li},\ and\ \citenamefont
  {Wu}}]{Chelabi:2015cwn}%
  \BibitemOpen
  \bibfield  {author} {\bibinfo {author} {\bibfnamefont {K.}~\bibnamefont
  {Chelabi}}, \bibinfo {author} {\bibfnamefont {Z.}~\bibnamefont {Fang}},
  \bibinfo {author} {\bibfnamefont {M.}~\bibnamefont {Huang}}, \bibinfo
  {author} {\bibfnamefont {D.}~\bibnamefont {Li}},\ and\ \bibinfo {author}
  {\bibfnamefont {Y.-L.}\ \bibnamefont {Wu}},\ }\bibfield  {title} {\bibinfo
  {title} {{Realization of chiral symmetry breaking and restoration in
  holographic QCD}},\ }\href {https://doi.org/10.1103/PhysRevD.93.101901}
  {\bibfield  {journal} {\bibinfo  {journal} {Phys. Rev. D}\ }\textbf {\bibinfo
  {volume} {93}},\ \bibinfo {pages} {101901} (\bibinfo {year}
  {2016}{\natexlab{b}})},\ \Eprint {https://arxiv.org/abs/1511.02721}
  {arXiv:1511.02721 [hep-ph]} \BibitemShut {NoStop}%
\bibitem [{\citenamefont {Li}\ \emph {et~al.}(2017)\citenamefont {Li},
  \citenamefont {Huang}, \citenamefont {Yang},\ and\ \citenamefont
  {Yuan}}]{Li:2016gfn}%
  \BibitemOpen
  \bibfield  {author} {\bibinfo {author} {\bibfnamefont {D.}~\bibnamefont
  {Li}}, \bibinfo {author} {\bibfnamefont {M.}~\bibnamefont {Huang}}, \bibinfo
  {author} {\bibfnamefont {Y.}~\bibnamefont {Yang}},\ and\ \bibinfo {author}
  {\bibfnamefont {P.-H.}\ \bibnamefont {Yuan}},\ }\bibfield  {title} {\bibinfo
  {title} {{Inverse Magnetic Catalysis in the Soft-Wall Model of AdS/QCD}},\
  }\href {https://doi.org/10.1007/JHEP02(2017)030} {\bibfield  {journal}
  {\bibinfo  {journal} {JHEP}\ }\textbf {\bibinfo {volume} {02}},\ \bibinfo
  {pages} {030}},\ \Eprint {https://arxiv.org/abs/1610.04618} {arXiv:1610.04618
  [hep-th]} \BibitemShut {NoStop}%
\bibitem [{\citenamefont {Bartz}\ and\ \citenamefont
  {Jacobson}(2016)}]{Bartz:2016ufc}%
  \BibitemOpen
  \bibfield  {author} {\bibinfo {author} {\bibfnamefont {S.~P.}\ \bibnamefont
  {Bartz}}\ and\ \bibinfo {author} {\bibfnamefont {T.}~\bibnamefont
  {Jacobson}},\ }\bibfield  {title} {\bibinfo {title} {{Chiral Phase Transition
  and Meson Melting from AdS/QCD}},\ }\href
  {https://doi.org/10.1103/PhysRevD.94.075022} {\bibfield  {journal} {\bibinfo
  {journal} {Phys. Rev. D}\ }\textbf {\bibinfo {volume} {94}},\ \bibinfo
  {pages} {075022} (\bibinfo {year} {2016})},\ \Eprint
  {https://arxiv.org/abs/1607.05751} {arXiv:1607.05751 [hep-ph]} \BibitemShut
  {NoStop}%
\bibitem [{\citenamefont {Chen}\ \emph {et~al.}(2019)\citenamefont {Chen},
  \citenamefont {Li},\ and\ \citenamefont {Huang}}]{Chen:2018vty}%
  \BibitemOpen
  \bibfield  {author} {\bibinfo {author} {\bibfnamefont {X.}~\bibnamefont
  {Chen}}, \bibinfo {author} {\bibfnamefont {D.}~\bibnamefont {Li}},\ and\
  \bibinfo {author} {\bibfnamefont {M.}~\bibnamefont {Huang}},\ }\bibfield
  {title} {\bibinfo {title} {{Criticality of QCD in a holographic QCD model
  with critical end point}},\ }\href
  {https://doi.org/10.1088/1674-1137/43/2/023105} {\bibfield  {journal}
  {\bibinfo  {journal} {Chin. Phys. C}\ }\textbf {\bibinfo {volume} {43}},\
  \bibinfo {pages} {023105} (\bibinfo {year} {2019})},\ \Eprint
  {https://arxiv.org/abs/1810.02136} {arXiv:1810.02136 [hep-ph]} \BibitemShut
  {NoStop}%
\bibitem [{\citenamefont {Fang}\ \emph {et~al.}(2021)\citenamefont {Fang},
  \citenamefont {Li},\ and\ \citenamefont {Wu}}]{Fang:2021ucy}%
  \BibitemOpen
  \bibfield  {author} {\bibinfo {author} {\bibfnamefont {Z.}~\bibnamefont
  {Fang}}, \bibinfo {author} {\bibfnamefont {Y.-Y.}\ \bibnamefont {Li}},\ and\
  \bibinfo {author} {\bibfnamefont {Y.-L.}\ \bibnamefont {Wu}},\ }\bibfield
  {title} {\bibinfo {title} {{QCD phase diagram with a background magnetic
  field in an improved soft-wall AdS/QCD model}},\ }\href
  {https://doi.org/10.1140/epjc/s10052-021-09311-5} {\bibfield  {journal}
  {\bibinfo  {journal} {Eur. Phys. J. C}\ }\textbf {\bibinfo {volume} {81}},\
  \bibinfo {pages} {545} (\bibinfo {year} {2021})}\BibitemShut {NoStop}%
\bibitem [{\citenamefont {Liu}\ \emph {et~al.}(2024)\citenamefont {Liu},
  \citenamefont {Peng}, \citenamefont {Wu},\ and\ \citenamefont
  {Fang}}]{Liu:2023pbt}%
  \BibitemOpen
  \bibfield  {author} {\bibinfo {author} {\bibfnamefont {X.-Y.}\ \bibnamefont
  {Liu}}, \bibinfo {author} {\bibfnamefont {X.-C.}\ \bibnamefont {Peng}},
  \bibinfo {author} {\bibfnamefont {Y.-L.}\ \bibnamefont {Wu}},\ and\ \bibinfo
  {author} {\bibfnamefont {Z.}~\bibnamefont {Fang}},\ }\bibfield  {title}
  {\bibinfo {title} {{Holographic study on QCD phase transition and phase
  diagram with two flavors}},\ }\href
  {https://doi.org/10.1103/PhysRevD.109.054032} {\bibfield  {journal} {\bibinfo
   {journal} {Phys. Rev. D}\ }\textbf {\bibinfo {volume} {109}},\ \bibinfo
  {pages} {054032} (\bibinfo {year} {2024})},\ \Eprint
  {https://arxiv.org/abs/2312.01346} {arXiv:2312.01346 [hep-ph]} \BibitemShut
  {NoStop}%
\bibitem [{\citenamefont {Shen}\ \emph
  {et~al.}(2026{\natexlab{a}})\citenamefont {Shen}, \citenamefont {Liu},
  \citenamefont {Wu}, \citenamefont {Wu},\ and\ \citenamefont
  {Fang}}]{Shen:2025yrn}%
  \BibitemOpen
  \bibfield  {author} {\bibinfo {author} {\bibfnamefont {J.-Y.}\ \bibnamefont
  {Shen}}, \bibinfo {author} {\bibfnamefont {X.-Y.}\ \bibnamefont {Liu}},
  \bibinfo {author} {\bibfnamefont {J.-R.}\ \bibnamefont {Wu}}, \bibinfo
  {author} {\bibfnamefont {Y.-L.}\ \bibnamefont {Wu}},\ and\ \bibinfo {author}
  {\bibfnamefont {Z.}~\bibnamefont {Fang}},\ }\bibfield  {title} {\bibinfo
  {title} {{Phase structure of 2+1-flavor QCD from an Einstein-dilaton-flavor
  holographic model}},\ }\href {https://doi.org/10.1007/JHEP06(2026)030}
  {\bibfield  {journal} {\bibinfo  {journal} {JHEP}\ }\textbf {\bibinfo
  {volume} {06}},\ \bibinfo {pages} {030}},\ \Eprint
  {https://arxiv.org/abs/2511.19127} {arXiv:2511.19127 [hep-ph]} \BibitemShut
  {NoStop}%
\bibitem [{\citenamefont {Liu}\ \emph {et~al.}(2025)\citenamefont {Liu},
  \citenamefont {Wu},\ and\ \citenamefont {Fang}}]{Liu:2024efy}%
  \BibitemOpen
  \bibfield  {author} {\bibinfo {author} {\bibfnamefont {X.-Y.}\ \bibnamefont
  {Liu}}, \bibinfo {author} {\bibfnamefont {Y.-L.}\ \bibnamefont {Wu}},\ and\
  \bibinfo {author} {\bibfnamefont {Z.}~\bibnamefont {Fang}},\ }\bibfield
  {title} {\bibinfo {title} {{Exploring QCD phase transitions and neutron star
  properties via holographic models}},\ }\href
  {https://doi.org/10.1140/epjc/s10052-025-14728-3} {\bibfield  {journal}
  {\bibinfo  {journal} {Eur. Phys. J. C}\ }\textbf {\bibinfo {volume} {85}},\
  \bibinfo {pages} {1010} (\bibinfo {year} {2025})},\ \Eprint
  {https://arxiv.org/abs/2412.15149} {arXiv:2412.15149 [hep-ph]} \BibitemShut
  {NoStop}%
\bibitem [{\citenamefont {Shen}\ \emph {et~al.}(2025)\citenamefont {Shen},
  \citenamefont {Liu}, \citenamefont {Wu}, \citenamefont {Wu},\ and\
  \citenamefont {Fang}}]{Shen:2025zkj}%
  \BibitemOpen
  \bibfield  {author} {\bibinfo {author} {\bibfnamefont {J.-Y.}\ \bibnamefont
  {Shen}}, \bibinfo {author} {\bibfnamefont {X.-Y.}\ \bibnamefont {Liu}},
  \bibinfo {author} {\bibfnamefont {J.-R.}\ \bibnamefont {Wu}}, \bibinfo
  {author} {\bibfnamefont {Y.-L.}\ \bibnamefont {Wu}},\ and\ \bibinfo {author}
  {\bibfnamefont {Z.}~\bibnamefont {Fang}},\ }\bibfield  {title} {\bibinfo
  {title} {{Toward a holographic realization of the 2+1-flavor QCD phase
  structure}},\ }\href {https://doi.org/10.1103/3plt-wlt7} {\bibfield
  {journal} {\bibinfo  {journal} {Phys. Rev. D}\ }\textbf {\bibinfo {volume}
  {112}},\ \bibinfo {pages} {L111504} (\bibinfo {year} {2025})},\ \Eprint
  {https://arxiv.org/abs/2511.11273} {arXiv:2511.11273 [hep-ph]} \BibitemShut
  {NoStop}%
\bibitem [{\citenamefont {Liu}\ \emph {et~al.}(2026)\citenamefont {Liu},
  \citenamefont {Wu},\ and\ \citenamefont {Fang}}]{Liu:2026cpr}%
  \BibitemOpen
  \bibfield  {author} {\bibinfo {author} {\bibfnamefont {X.-Y.}\ \bibnamefont
  {Liu}}, \bibinfo {author} {\bibfnamefont {Y.-L.}\ \bibnamefont {Wu}},\ and\
  \bibinfo {author} {\bibfnamefont {Z.}~\bibnamefont {Fang}},\ }\bibfield
  {title} {\bibinfo {title} {{From {\ensuremath{\eta}}$^{′}$ physics to the
  Columbia plot in a U(3) holographic QCD model}},\ }\href
  {https://doi.org/10.1007/JHEP10(2026)007} {\bibfield  {journal} {\bibinfo
  {journal} {JHEP}\ }\textbf {\bibinfo {volume} {10}},\ \bibinfo {pages}
  {007}},\ \Eprint {https://arxiv.org/abs/2603.12616} {arXiv:2603.12616
  [hep-ph]} \BibitemShut {NoStop}%
\bibitem [{\citenamefont {Grigoryan}\ and\ \citenamefont
  {Radyushkin}(2007)}]{Grigoryan:2007wn}%
  \BibitemOpen
  \bibfield  {author} {\bibinfo {author} {\bibfnamefont {H.~R.}\ \bibnamefont
  {Grigoryan}}\ and\ \bibinfo {author} {\bibfnamefont {A.~V.}\ \bibnamefont
  {Radyushkin}},\ }\bibfield  {title} {\bibinfo {title} {{Pion form-factor in
  chiral limit of hard-wall AdS/QCD model}},\ }\href
  {https://doi.org/10.1103/PhysRevD.76.115007} {\bibfield  {journal} {\bibinfo
  {journal} {Phys. Rev. D}\ }\textbf {\bibinfo {volume} {76}},\ \bibinfo
  {pages} {115007} (\bibinfo {year} {2007})},\ \Eprint
  {https://arxiv.org/abs/0709.0500} {arXiv:0709.0500 [hep-ph]} \BibitemShut
  {NoStop}%
\bibitem [{\citenamefont {Brodsky}\ \emph {et~al.}(2011)\citenamefont
  {Brodsky}, \citenamefont {Cao},\ and\ \citenamefont
  {de~Teramond}}]{Brodsky:2011xx}%
  \BibitemOpen
  \bibfield  {author} {\bibinfo {author} {\bibfnamefont {S.~J.}\ \bibnamefont
  {Brodsky}}, \bibinfo {author} {\bibfnamefont {F.-G.}\ \bibnamefont {Cao}},\
  and\ \bibinfo {author} {\bibfnamefont {G.~F.}\ \bibnamefont {de~Teramond}},\
  }\bibfield  {title} {\bibinfo {title} {{Meson Transition Form Factors in
  Light-Front Holographic QCD}},\ }\href
  {https://doi.org/10.1103/PhysRevD.84.075012} {\bibfield  {journal} {\bibinfo
  {journal} {Phys. Rev. D}\ }\textbf {\bibinfo {volume} {84}},\ \bibinfo
  {pages} {075012} (\bibinfo {year} {2011})},\ \Eprint
  {https://arxiv.org/abs/1105.3999} {arXiv:1105.3999 [hep-ph]} \BibitemShut
  {NoStop}%
\bibitem [{\citenamefont {Zuo}\ and\ \citenamefont {Huang}(2012)}]{Zuo:2011sk}%
  \BibitemOpen
  \bibfield  {author} {\bibinfo {author} {\bibfnamefont {F.}~\bibnamefont
  {Zuo}}\ and\ \bibinfo {author} {\bibfnamefont {T.}~\bibnamefont {Huang}},\
  }\bibfield  {title} {\bibinfo {title} {{Photon-to-pion transition form factor
  and pion distribution amplitude from holographic QCD}},\ }\href
  {https://doi.org/10.1140/epjc/s10052-011-1813-0} {\bibfield  {journal}
  {\bibinfo  {journal} {Eur. Phys. J. C}\ }\textbf {\bibinfo {volume} {72}},\
  \bibinfo {pages} {1813} (\bibinfo {year} {2012})},\ \Eprint
  {https://arxiv.org/abs/1105.6008} {arXiv:1105.6008 [hep-ph]} \BibitemShut
  {NoStop}%
\bibitem [{\citenamefont {Grigoryan}\ and\ \citenamefont
  {Radyushkin}(2008)}]{Grigoryan:2008up}%
  \BibitemOpen
  \bibfield  {author} {\bibinfo {author} {\bibfnamefont {H.~R.}\ \bibnamefont
  {Grigoryan}}\ and\ \bibinfo {author} {\bibfnamefont {A.~V.}\ \bibnamefont
  {Radyushkin}},\ }\bibfield  {title} {\bibinfo {title} {{Anomalous Form Factor
  of the Neutral Pion in Extended AdS/QCD Model with Chern-Simons Term}},\
  }\href {https://doi.org/10.1103/PhysRevD.77.115024} {\bibfield  {journal}
  {\bibinfo  {journal} {Phys. Rev. D}\ }\textbf {\bibinfo {volume} {77}},\
  \bibinfo {pages} {115024} (\bibinfo {year} {2008})},\ \Eprint
  {https://arxiv.org/abs/0803.1143} {arXiv:0803.1143 [hep-ph]} \BibitemShut
  {NoStop}%
\bibitem [{\citenamefont {Leutgeb}\ \emph {et~al.}(2019)\citenamefont
  {Leutgeb}, \citenamefont {Mager},\ and\ \citenamefont
  {Rebhan}}]{Leutgeb:2019zpq}%
  \BibitemOpen
  \bibfield  {author} {\bibinfo {author} {\bibfnamefont {J.}~\bibnamefont
  {Leutgeb}}, \bibinfo {author} {\bibfnamefont {J.}~\bibnamefont {Mager}},\
  and\ \bibinfo {author} {\bibfnamefont {A.}~\bibnamefont {Rebhan}},\
  }\bibfield  {title} {\bibinfo {title} {{Pseudoscalar transition form factors
  and the hadronic light-by-light contribution to the anomalous magnetic moment
  of the muon from holographic QCD}},\ }\href
  {https://doi.org/10.1103/PhysRevD.104.059903} {\bibfield  {journal} {\bibinfo
   {journal} {Phys. Rev. D}\ }\textbf {\bibinfo {volume} {100}},\ \bibinfo
  {pages} {094038} (\bibinfo {year} {2019})},\ \bibinfo {note} {[Erratum:
  Phys.Rev.D 104, 059903 (2021)]},\ \Eprint {https://arxiv.org/abs/1906.11795}
  {arXiv:1906.11795 [hep-ph]} \BibitemShut {NoStop}%
\bibitem [{\citenamefont {Colangelo}\ \emph {et~al.}(2023)\citenamefont
  {Colangelo}, \citenamefont {Giannuzzi},\ and\ \citenamefont
  {Nicotri}}]{Colangelo:2023een}%
  \BibitemOpen
  \bibfield  {author} {\bibinfo {author} {\bibfnamefont {P.}~\bibnamefont
  {Colangelo}}, \bibinfo {author} {\bibfnamefont {F.}~\bibnamefont
  {Giannuzzi}},\ and\ \bibinfo {author} {\bibfnamefont {S.}~\bibnamefont
  {Nicotri}},\ }\bibfield  {title} {\bibinfo {title} {{\(\pi^0\), \(\eta\),
  \(\eta'\) two-photon transition form factors in the holographic soft-wall
  model and contributions to \((g-2)_\mu\)}},\ }\href
  {https://doi.org/10.1016/j.physletb.2023.137878} {\bibfield  {journal}
  {\bibinfo  {journal} {Phys. Lett. B}\ }\textbf {\bibinfo {volume} {840}},\
  \bibinfo {pages} {137878} (\bibinfo {year} {2023})},\ \Eprint
  {https://arxiv.org/abs/2301.06456} {arXiv:2301.06456 [hep-ph]} \BibitemShut
  {NoStop}%
\bibitem [{\citenamefont {Cappiello}\ \emph {et~al.}(2011)\citenamefont
  {Cappiello}, \citenamefont {Cata},\ and\ \citenamefont
  {D'Ambrosio}}]{Cappiello:2010uy}%
  \BibitemOpen
  \bibfield  {author} {\bibinfo {author} {\bibfnamefont {L.}~\bibnamefont
  {Cappiello}}, \bibinfo {author} {\bibfnamefont {O.}~\bibnamefont {Cata}},\
  and\ \bibinfo {author} {\bibfnamefont {G.}~\bibnamefont {D'Ambrosio}},\
  }\bibfield  {title} {\bibinfo {title} {{The hadronic light by light
  contribution to the \((g-2)_\mu\) with holographic models of QCD}},\ }\href
  {https://doi.org/10.1103/PhysRevD.83.093006} {\bibfield  {journal} {\bibinfo
  {journal} {Phys. Rev. D}\ }\textbf {\bibinfo {volume} {83}},\ \bibinfo
  {pages} {093006} (\bibinfo {year} {2011})},\ \Eprint
  {https://arxiv.org/abs/1009.1161} {arXiv:1009.1161 [hep-ph]} \BibitemShut
  {NoStop}%
\bibitem [{\citenamefont {Hoferichter}\ \emph {et~al.}(2014)\citenamefont
  {Hoferichter}, \citenamefont {Kubis}, \citenamefont {Leupold}, \citenamefont
  {Niecknig},\ and\ \citenamefont {Schneider}}]{Hoferichter:2014vra}%
  \BibitemOpen
  \bibfield  {author} {\bibinfo {author} {\bibfnamefont {M.}~\bibnamefont
  {Hoferichter}}, \bibinfo {author} {\bibfnamefont {B.}~\bibnamefont {Kubis}},
  \bibinfo {author} {\bibfnamefont {S.}~\bibnamefont {Leupold}}, \bibinfo
  {author} {\bibfnamefont {F.}~\bibnamefont {Niecknig}},\ and\ \bibinfo
  {author} {\bibfnamefont {S.~P.}\ \bibnamefont {Schneider}},\ }\bibfield
  {title} {\bibinfo {title} {{Dispersive analysis of the pion transition form
  factor}},\ }\href {https://doi.org/10.1140/epjc/s10052-014-3180-0} {\bibfield
   {journal} {\bibinfo  {journal} {Eur. Phys. J. C}\ }\textbf {\bibinfo
  {volume} {74}},\ \bibinfo {pages} {3180} (\bibinfo {year} {2014})},\ \Eprint
  {https://arxiv.org/abs/1410.4691} {arXiv:1410.4691 [hep-ph]} \BibitemShut
  {NoStop}%
\bibitem [{\citenamefont {Melnikov}\ and\ \citenamefont
  {Vainshtein}(2004)}]{Melnikov:2003xd}%
  \BibitemOpen
  \bibfield  {author} {\bibinfo {author} {\bibfnamefont {K.}~\bibnamefont
  {Melnikov}}\ and\ \bibinfo {author} {\bibfnamefont {A.}~\bibnamefont
  {Vainshtein}},\ }\bibfield  {title} {\bibinfo {title} {{Hadronic
  light-by-light scattering contribution to the muon anomalous magnetic moment
  revisited}},\ }\href {https://doi.org/10.1103/PhysRevD.70.113006} {\bibfield
  {journal} {\bibinfo  {journal} {Phys. Rev. D}\ }\textbf {\bibinfo {volume}
  {70}},\ \bibinfo {pages} {113006} (\bibinfo {year} {2004})},\ \Eprint
  {https://arxiv.org/abs/hep-ph/0312226} {arXiv:hep-ph/0312226} \BibitemShut
  {NoStop}%
\bibitem [{\citenamefont {Jegerlehner}\ and\ \citenamefont
  {Nyffeler}(2009)}]{Jegerlehner:2009ry}%
  \BibitemOpen
  \bibfield  {author} {\bibinfo {author} {\bibfnamefont {F.}~\bibnamefont
  {Jegerlehner}}\ and\ \bibinfo {author} {\bibfnamefont {A.}~\bibnamefont
  {Nyffeler}},\ }\bibfield  {title} {\bibinfo {title} {{The Muon g-2}},\ }\href
  {https://doi.org/10.1016/j.physrep.2009.04.003} {\bibfield  {journal}
  {\bibinfo  {journal} {Phys. Rept.}\ }\textbf {\bibinfo {volume} {477}},\
  \bibinfo {pages} {1} (\bibinfo {year} {2009})},\ \Eprint
  {https://arxiv.org/abs/0902.3360} {arXiv:0902.3360 [hep-ph]} \BibitemShut
  {NoStop}%
\bibitem [{\citenamefont {Knecht}\ and\ \citenamefont
  {Nyffeler}(2002)}]{Knecht:2001qf}%
  \BibitemOpen
  \bibfield  {author} {\bibinfo {author} {\bibfnamefont {M.}~\bibnamefont
  {Knecht}}\ and\ \bibinfo {author} {\bibfnamefont {A.}~\bibnamefont
  {Nyffeler}},\ }\bibfield  {title} {\bibinfo {title} {{Hadronic light by light
  corrections to the muon g-2: The Pion pole contribution}},\ }\href
  {https://doi.org/10.1103/PhysRevD.65.073034} {\bibfield  {journal} {\bibinfo
  {journal} {Phys. Rev. D}\ }\textbf {\bibinfo {volume} {65}},\ \bibinfo
  {pages} {073034} (\bibinfo {year} {2002})},\ \Eprint
  {https://arxiv.org/abs/hep-ph/0111058} {arXiv:hep-ph/0111058} \BibitemShut
  {NoStop}%
\bibitem [{\citenamefont {Nyffeler}(2016)}]{Nyffeler:2016gnb}%
  \BibitemOpen
  \bibfield  {author} {\bibinfo {author} {\bibfnamefont {A.}~\bibnamefont
  {Nyffeler}},\ }\bibfield  {title} {\bibinfo {title} {{Precision of a
  data-driven estimate of hadronic light-by-light scattering in the muon
  \(g-2\): Pseudoscalar-pole contribution}},\ }\href
  {https://doi.org/10.1103/PhysRevD.94.053006} {\bibfield  {journal} {\bibinfo
  {journal} {Phys. Rev. D}\ }\textbf {\bibinfo {volume} {94}},\ \bibinfo
  {pages} {053006} (\bibinfo {year} {2016})},\ \Eprint
  {https://arxiv.org/abs/1602.03398} {arXiv:1602.03398 [hep-ph]} \BibitemShut
  {NoStop}%
\bibitem [{\citenamefont {Masjuan}\ and\ \citenamefont
  {Sanchez-Puertas}(2017)}]{Masjuan:2017tvw}%
  \BibitemOpen
  \bibfield  {author} {\bibinfo {author} {\bibfnamefont {P.}~\bibnamefont
  {Masjuan}}\ and\ \bibinfo {author} {\bibfnamefont {P.}~\bibnamefont
  {Sanchez-Puertas}},\ }\bibfield  {title} {\bibinfo {title}
  {{Pseudoscalar-pole contribution to the \((g_{\mu}-2)\): a rational
  approach}},\ }\href {https://doi.org/10.1103/PhysRevD.95.054026} {\bibfield
  {journal} {\bibinfo  {journal} {Phys. Rev. D}\ }\textbf {\bibinfo {volume}
  {95}},\ \bibinfo {pages} {054026} (\bibinfo {year} {2017})},\ \Eprint
  {https://arxiv.org/abs/1701.05829} {arXiv:1701.05829 [hep-ph]} \BibitemShut
  {NoStop}%
\bibitem [{\citenamefont {Hoferichter}\ \emph {et~al.}(2018)\citenamefont
  {Hoferichter}, \citenamefont {Hoid}, \citenamefont {Kubis}, \citenamefont
  {Leupold},\ and\ \citenamefont {Schneider}}]{Hoferichter:2018kwz}%
  \BibitemOpen
  \bibfield  {author} {\bibinfo {author} {\bibfnamefont {M.}~\bibnamefont
  {Hoferichter}}, \bibinfo {author} {\bibfnamefont {B.-L.}\ \bibnamefont
  {Hoid}}, \bibinfo {author} {\bibfnamefont {B.}~\bibnamefont {Kubis}},
  \bibinfo {author} {\bibfnamefont {S.}~\bibnamefont {Leupold}},\ and\ \bibinfo
  {author} {\bibfnamefont {S.~P.}\ \bibnamefont {Schneider}},\ }\bibfield
  {title} {\bibinfo {title} {{Dispersion relation for hadronic light-by-light
  scattering: pion pole}},\ }\href {https://doi.org/10.1007/JHEP10(2018)141}
  {\bibfield  {journal} {\bibinfo  {journal} {JHEP}\ }\textbf {\bibinfo
  {volume} {10}},\ \bibinfo {pages} {141}},\ \Eprint
  {https://arxiv.org/abs/1808.04823} {arXiv:1808.04823 [hep-ph]} \BibitemShut
  {NoStop}%
\bibitem [{\citenamefont {Bijnens}\ and\ \citenamefont
  {Relefors}(2016)}]{Bijnens:2016hgx}%
  \BibitemOpen
  \bibfield  {author} {\bibinfo {author} {\bibfnamefont {J.}~\bibnamefont
  {Bijnens}}\ and\ \bibinfo {author} {\bibfnamefont {J.}~\bibnamefont
  {Relefors}},\ }\bibfield  {title} {\bibinfo {title} {{Pion light-by-light
  contributions to the muon $g-2$}},\ }\href
  {https://doi.org/10.1007/JHEP09(2016)113} {\bibfield  {journal} {\bibinfo
  {journal} {JHEP}\ }\textbf {\bibinfo {volume} {09}},\ \bibinfo {pages}
  {113}},\ \Eprint {https://arxiv.org/abs/1608.01454} {arXiv:1608.01454
  [hep-ph]} \BibitemShut {NoStop}%
\bibitem [{\citenamefont {Aoyama}\ \emph {et~al.}(2020)\citenamefont {Aoyama}
  \emph {et~al.}}]{Aoyama:2020ynm}%
  \BibitemOpen
  \bibfield  {author} {\bibinfo {author} {\bibfnamefont {T.}~\bibnamefont
  {Aoyama}} \emph {et~al.},\ }\bibfield  {title} {\bibinfo {title} {{The
  anomalous magnetic moment of the muon in the Standard Model}},\ }\href
  {https://doi.org/10.1016/j.physrep.2020.07.006} {\bibfield  {journal}
  {\bibinfo  {journal} {Phys. Rept.}\ }\textbf {\bibinfo {volume} {887}},\
  \bibinfo {pages} {1} (\bibinfo {year} {2020})},\ \Eprint
  {https://arxiv.org/abs/2006.04822} {arXiv:2006.04822 [hep-ph]} \BibitemShut
  {NoStop}%
\bibitem [{\citenamefont {Hong}\ \emph {et~al.}(2010)\citenamefont {Hong},
  \citenamefont {Kim},\ and\ \citenamefont {Matsuzaki}}]{Hong:2009jv}%
  \BibitemOpen
  \bibfield  {author} {\bibinfo {author} {\bibfnamefont {D.~K.}\ \bibnamefont
  {Hong}}, \bibinfo {author} {\bibfnamefont {D.}~\bibnamefont {Kim}},\ and\
  \bibinfo {author} {\bibfnamefont {S.}~\bibnamefont {Matsuzaki}},\ }\bibfield
  {title} {\bibinfo {title} {{Holographic calculation of hadronic contributions
  to muon g-2}},\ }\href {https://doi.org/10.1103/PhysRevD.81.073005}
  {\bibfield  {journal} {\bibinfo  {journal} {Phys. Rev. D}\ }\textbf {\bibinfo
  {volume} {81}},\ \bibinfo {pages} {073005} (\bibinfo {year} {2010})},\
  \Eprint {https://arxiv.org/abs/0911.0560} {arXiv:0911.0560 [hep-ph]}
  \BibitemShut {NoStop}%
\bibitem [{\citenamefont {Shen}\ \emph
  {et~al.}(2026{\natexlab{b}})\citenamefont {Shen}, \citenamefont {Peng},
  \citenamefont {Dai},\ and\ \citenamefont {Fang}}]{Shen:2026bko}%
  \BibitemOpen
  \bibfield  {author} {\bibinfo {author} {\bibfnamefont {J.-Y.}\ \bibnamefont
  {Shen}}, \bibinfo {author} {\bibfnamefont {W.-Y.}\ \bibnamefont {Peng}},
  \bibinfo {author} {\bibfnamefont {L.-Y.}\ \bibnamefont {Dai}},\ and\ \bibinfo
  {author} {\bibfnamefont {Z.}~\bibnamefont {Fang}},\ }\bibfield  {title}
  {\bibinfo {title} {{Hadronic vacuum polarization and light-by-light
  scattering in representative infrared-improved soft-wall holographic QCD
  models}},\ }\href {https://doi.org/10.1140/epjc/s10052-026-16431-3}
  {\bibfield  {journal} {\bibinfo  {journal} {Eur. Phys. J. C}\ }\textbf
  {\bibinfo {volume} {86}},\ \bibinfo {pages} {1261} (\bibinfo {year}
  {2026}{\natexlab{b}})},\ \Eprint {https://arxiv.org/abs/2602.23590}
  {arXiv:2602.23590 [hep-ph]} \BibitemShut {NoStop}%
\bibitem [{\citenamefont {Behrend}\ \emph {et~al.}(1991)\citenamefont {Behrend}
  \emph {et~al.}}]{CELLO:1990klc}%
  \BibitemOpen
  \bibfield  {author} {\bibinfo {author} {\bibfnamefont {H.~J.}\ \bibnamefont
  {Behrend}} \emph {et~al.} (\bibinfo {collaboration} {CELLO}),\ }\bibfield
  {title} {\bibinfo {title} {{A Measurement of the \(\pi^0\), \(\eta\) and
  \(\eta'\) electromagnetic form-factors}},\ }\href
  {https://doi.org/10.1007/BF01549692} {\bibfield  {journal} {\bibinfo
  {journal} {Z. Phys. C}\ }\textbf {\bibinfo {volume} {49}},\ \bibinfo {pages}
  {401} (\bibinfo {year} {1991})}\BibitemShut {NoStop}%
\bibitem [{\citenamefont {Gronberg}\ \emph {et~al.}(1998)\citenamefont
  {Gronberg} \emph {et~al.}}]{CLEO:1997fho}%
  \BibitemOpen
  \bibfield  {author} {\bibinfo {author} {\bibfnamefont {J.}~\bibnamefont
  {Gronberg}} \emph {et~al.} (\bibinfo {collaboration} {CLEO}),\ }\bibfield
  {title} {\bibinfo {title} {{Measurements of the meson - photon transition
  form-factors of light pseudoscalar mesons at large momentum transfer}},\
  }\href {https://doi.org/10.1103/PhysRevD.57.33} {\bibfield  {journal}
  {\bibinfo  {journal} {Phys. Rev. D}\ }\textbf {\bibinfo {volume} {57}},\
  \bibinfo {pages} {33} (\bibinfo {year} {1998})},\ \Eprint
  {https://arxiv.org/abs/hep-ex/9707031} {arXiv:hep-ex/9707031} \BibitemShut
  {NoStop}%
\bibitem [{\citenamefont {Aubert}\ \emph {et~al.}(2009)\citenamefont {Aubert}
  \emph {et~al.}}]{BaBar:2009rrj}%
  \BibitemOpen
  \bibfield  {author} {\bibinfo {author} {\bibfnamefont {B.}~\bibnamefont
  {Aubert}} \emph {et~al.} (\bibinfo {collaboration} {BaBar}),\ }\bibfield
  {title} {\bibinfo {title} {{Measurement of the $\gamma \gamma^* \to \pi^0$
  transition form factor}},\ }\href
  {https://doi.org/10.1103/PhysRevD.80.052002} {\bibfield  {journal} {\bibinfo
  {journal} {Phys. Rev. D}\ }\textbf {\bibinfo {volume} {80}},\ \bibinfo
  {pages} {052002} (\bibinfo {year} {2009})},\ \Eprint
  {https://arxiv.org/abs/0905.4778} {arXiv:0905.4778 [hep-ex]} \BibitemShut
  {NoStop}%
\bibitem [{\citenamefont {Uehara}\ \emph {et~al.}(2012)\citenamefont {Uehara}
  \emph {et~al.}}]{Belle:2012wwz}%
  \BibitemOpen
  \bibfield  {author} {\bibinfo {author} {\bibfnamefont {S.}~\bibnamefont
  {Uehara}} \emph {et~al.} (\bibinfo {collaboration} {Belle}),\ }\bibfield
  {title} {\bibinfo {title} {{Measurement of $\gamma \gamma^* \to \pi^0$
  transition form factor at Belle}},\ }\href
  {https://doi.org/10.1103/PhysRevD.86.092007} {\bibfield  {journal} {\bibinfo
  {journal} {Phys. Rev. D}\ }\textbf {\bibinfo {volume} {86}},\ \bibinfo
  {pages} {092007} (\bibinfo {year} {2012})},\ \Eprint
  {https://arxiv.org/abs/1205.3249} {arXiv:1205.3249 [hep-ex]} \BibitemShut
  {NoStop}%
\bibitem [{\citenamefont {Redmer}(2018)}]{Redmer:2018uew}%
  \BibitemOpen
  \bibfield  {author} {\bibinfo {author} {\bibfnamefont {C.~F.}\ \bibnamefont
  {Redmer}} (\bibinfo {collaboration} {BESIII}),\ }\bibfield  {title} {\bibinfo
  {title} {{Measurement of meson transition form factors at BESIII}},\ }in\
  \href@noop {} {\emph {\bibinfo {booktitle} {{13th Conference on the
  Intersections of Particle and Nuclear Physics}}}}\ (\bibinfo {year} {2018})\
  \Eprint {https://arxiv.org/abs/1810.00654} {arXiv:1810.00654 [hep-ex]}
  \BibitemShut {NoStop}%
\bibitem [{\citenamefont {Gubser}\ and\ \citenamefont
  {Nellore}(2008)}]{Gubser:2008ny}%
  \BibitemOpen
  \bibfield  {author} {\bibinfo {author} {\bibfnamefont {S.~S.}\ \bibnamefont
  {Gubser}}\ and\ \bibinfo {author} {\bibfnamefont {A.}~\bibnamefont
  {Nellore}},\ }\bibfield  {title} {\bibinfo {title} {{Mimicking the QCD
  equation of state with a dual black hole}},\ }\href
  {https://doi.org/10.1103/PhysRevD.78.086007} {\bibfield  {journal} {\bibinfo
  {journal} {Phys. Rev. D}\ }\textbf {\bibinfo {volume} {78}},\ \bibinfo
  {pages} {086007} (\bibinfo {year} {2008})},\ \Eprint
  {https://arxiv.org/abs/0804.0434} {arXiv:0804.0434 [hep-th]} \BibitemShut
  {NoStop}%
\bibitem [{\citenamefont {DeWolfe}\ \emph {et~al.}(2011)\citenamefont
  {DeWolfe}, \citenamefont {Gubser},\ and\ \citenamefont
  {Rosen}}]{DeWolfe:2010he}%
  \BibitemOpen
  \bibfield  {author} {\bibinfo {author} {\bibfnamefont {O.}~\bibnamefont
  {DeWolfe}}, \bibinfo {author} {\bibfnamefont {S.~S.}\ \bibnamefont
  {Gubser}},\ and\ \bibinfo {author} {\bibfnamefont {C.}~\bibnamefont
  {Rosen}},\ }\bibfield  {title} {\bibinfo {title} {{A holographic critical
  point}},\ }\href {https://doi.org/10.1103/PhysRevD.83.086005} {\bibfield
  {journal} {\bibinfo  {journal} {Phys. Rev. D}\ }\textbf {\bibinfo {volume}
  {83}},\ \bibinfo {pages} {086005} (\bibinfo {year} {2011})},\ \Eprint
  {https://arxiv.org/abs/1012.1864} {arXiv:1012.1864 [hep-th]} \BibitemShut
  {NoStop}%
\bibitem [{\citenamefont {Gursoy}\ and\ \citenamefont
  {Kiritsis}(2008)}]{Gursoy:2007cb}%
  \BibitemOpen
  \bibfield  {author} {\bibinfo {author} {\bibfnamefont {U.}~\bibnamefont
  {Gursoy}}\ and\ \bibinfo {author} {\bibfnamefont {E.}~\bibnamefont
  {Kiritsis}},\ }\bibfield  {title} {\bibinfo {title} {{Exploring improved
  holographic theories for QCD: Part I}},\ }\href
  {https://doi.org/10.1088/1126-6708/2008/02/032} {\bibfield  {journal}
  {\bibinfo  {journal} {JHEP}\ }\textbf {\bibinfo {volume} {02}},\ \bibinfo
  {pages} {032}},\ \Eprint {https://arxiv.org/abs/0707.1324} {arXiv:0707.1324
  [hep-th]} \BibitemShut {NoStop}%
\bibitem [{\citenamefont {Cai}\ \emph {et~al.}(2012)\citenamefont {Cai},
  \citenamefont {He},\ and\ \citenamefont {Li}}]{Cai:2012xh}%
  \BibitemOpen
  \bibfield  {author} {\bibinfo {author} {\bibfnamefont {R.-G.}\ \bibnamefont
  {Cai}}, \bibinfo {author} {\bibfnamefont {S.}~\bibnamefont {He}},\ and\
  \bibinfo {author} {\bibfnamefont {D.}~\bibnamefont {Li}},\ }\bibfield
  {title} {\bibinfo {title} {{A hQCD model and its phase diagram in
  Einstein-Maxwell-Dilaton system}},\ }\href
  {https://doi.org/10.1007/JHEP03(2012)033} {\bibfield  {journal} {\bibinfo
  {journal} {JHEP}\ }\textbf {\bibinfo {volume} {03}},\ \bibinfo {pages}
  {033}},\ \Eprint {https://arxiv.org/abs/1201.0820} {arXiv:1201.0820 [hep-th]}
  \BibitemShut {NoStop}%
\bibitem [{\citenamefont {He}\ \emph {et~al.}(2013)\citenamefont {He},
  \citenamefont {Wu}, \citenamefont {Yang},\ and\ \citenamefont
  {Yuan}}]{He:2013qq}%
  \BibitemOpen
  \bibfield  {author} {\bibinfo {author} {\bibfnamefont {S.}~\bibnamefont
  {He}}, \bibinfo {author} {\bibfnamefont {S.-Y.}\ \bibnamefont {Wu}}, \bibinfo
  {author} {\bibfnamefont {Y.}~\bibnamefont {Yang}},\ and\ \bibinfo {author}
  {\bibfnamefont {P.-H.}\ \bibnamefont {Yuan}},\ }\bibfield  {title} {\bibinfo
  {title} {{Phase Structure in a Dynamical Soft-Wall Holographic QCD Model}},\
  }\href {https://doi.org/10.1007/JHEP04(2013)093} {\bibfield  {journal}
  {\bibinfo  {journal} {JHEP}\ }\textbf {\bibinfo {volume} {04}},\ \bibinfo
  {pages} {093}},\ \Eprint {https://arxiv.org/abs/1301.0385} {arXiv:1301.0385
  [hep-th]} \BibitemShut {NoStop}%
\bibitem [{\citenamefont {Critelli}\ \emph {et~al.}(2017)\citenamefont
  {Critelli}, \citenamefont {Noronha}, \citenamefont {Noronha-Hostler},
  \citenamefont {Portillo}, \citenamefont {Ratti},\ and\ \citenamefont
  {Rougemont}}]{Critelli:2017oub}%
  \BibitemOpen
  \bibfield  {author} {\bibinfo {author} {\bibfnamefont {R.}~\bibnamefont
  {Critelli}}, \bibinfo {author} {\bibfnamefont {J.}~\bibnamefont {Noronha}},
  \bibinfo {author} {\bibfnamefont {J.}~\bibnamefont {Noronha-Hostler}},
  \bibinfo {author} {\bibfnamefont {I.}~\bibnamefont {Portillo}}, \bibinfo
  {author} {\bibfnamefont {C.}~\bibnamefont {Ratti}},\ and\ \bibinfo {author}
  {\bibfnamefont {R.}~\bibnamefont {Rougemont}},\ }\bibfield  {title} {\bibinfo
  {title} {{Critical point in the phase diagram of primordial quark-gluon
  matter from black hole physics}},\ }\href
  {https://doi.org/10.1103/PhysRevD.96.096026} {\bibfield  {journal} {\bibinfo
  {journal} {Phys. Rev. D}\ }\textbf {\bibinfo {volume} {96}},\ \bibinfo
  {pages} {096026} (\bibinfo {year} {2017})},\ \Eprint
  {https://arxiv.org/abs/1706.00455} {arXiv:1706.00455 [nucl-th]} \BibitemShut
  {NoStop}%
\bibitem [{\citenamefont {Gursoy}\ \emph {et~al.}(2009)\citenamefont {Gursoy},
  \citenamefont {Kiritsis}, \citenamefont {Mazzanti},\ and\ \citenamefont
  {Nitti}}]{Gursoy:2009jd}%
  \BibitemOpen
  \bibfield  {author} {\bibinfo {author} {\bibfnamefont {U.}~\bibnamefont
  {Gursoy}}, \bibinfo {author} {\bibfnamefont {E.}~\bibnamefont {Kiritsis}},
  \bibinfo {author} {\bibfnamefont {L.}~\bibnamefont {Mazzanti}},\ and\
  \bibinfo {author} {\bibfnamefont {F.}~\bibnamefont {Nitti}},\ }\bibfield
  {title} {\bibinfo {title} {{Improved Holographic Yang-Mills at Finite
  Temperature: Comparison with Data}},\ }\href
  {https://doi.org/10.1016/j.nuclphysb.2009.05.017} {\bibfield  {journal}
  {\bibinfo  {journal} {Nucl. Phys. B}\ }\textbf {\bibinfo {volume} {820}},\
  \bibinfo {pages} {148} (\bibinfo {year} {2009})},\ \Eprint
  {https://arxiv.org/abs/0903.2859} {arXiv:0903.2859 [hep-th]} \BibitemShut
  {NoStop}%
\bibitem [{\citenamefont {Li}\ \emph {et~al.}(2011)\citenamefont {Li},
  \citenamefont {He}, \citenamefont {Huang},\ and\ \citenamefont
  {Yan}}]{Li:2011hp}%
  \BibitemOpen
  \bibfield  {author} {\bibinfo {author} {\bibfnamefont {D.}~\bibnamefont
  {Li}}, \bibinfo {author} {\bibfnamefont {S.}~\bibnamefont {He}}, \bibinfo
  {author} {\bibfnamefont {M.}~\bibnamefont {Huang}},\ and\ \bibinfo {author}
  {\bibfnamefont {Q.-S.}\ \bibnamefont {Yan}},\ }\bibfield  {title} {\bibinfo
  {title} {{Thermodynamics of deformed AdS$_5$ model with a positive/negative
  quadratic correction in graviton-dilaton system}},\ }\href
  {https://doi.org/10.1007/JHEP09(2011)041} {\bibfield  {journal} {\bibinfo
  {journal} {JHEP}\ }\textbf {\bibinfo {volume} {09}},\ \bibinfo {pages}
  {041}},\ \Eprint {https://arxiv.org/abs/1103.5389} {arXiv:1103.5389 [hep-th]}
  \BibitemShut {NoStop}%
\bibitem [{\citenamefont {Gursoy}\ \emph {et~al.}(2008)\citenamefont {Gursoy},
  \citenamefont {Kiritsis},\ and\ \citenamefont {Nitti}}]{Gursoy:2007er}%
  \BibitemOpen
  \bibfield  {author} {\bibinfo {author} {\bibfnamefont {U.}~\bibnamefont
  {Gursoy}}, \bibinfo {author} {\bibfnamefont {E.}~\bibnamefont {Kiritsis}},\
  and\ \bibinfo {author} {\bibfnamefont {F.}~\bibnamefont {Nitti}},\ }\bibfield
   {title} {\bibinfo {title} {{Exploring improved holographic theories for QCD:
  Part II}},\ }\href {https://doi.org/10.1088/1126-6708/2008/02/019} {\bibfield
   {journal} {\bibinfo  {journal} {JHEP}\ }\textbf {\bibinfo {volume} {02}},\
  \bibinfo {pages} {019}},\ \Eprint {https://arxiv.org/abs/0707.1349}
  {arXiv:0707.1349 [hep-th]} \BibitemShut {NoStop}%
\bibitem [{\citenamefont {Yang}\ and\ \citenamefont
  {Yuan}(2014)}]{Yang:2014bqa}%
  \BibitemOpen
  \bibfield  {author} {\bibinfo {author} {\bibfnamefont {Y.}~\bibnamefont
  {Yang}}\ and\ \bibinfo {author} {\bibfnamefont {P.-H.}\ \bibnamefont
  {Yuan}},\ }\bibfield  {title} {\bibinfo {title} {{A Refined Holographic QCD
  Model and QCD Phase Structure}},\ }\href
  {https://doi.org/10.1007/JHEP11(2014)149} {\bibfield  {journal} {\bibinfo
  {journal} {JHEP}\ }\textbf {\bibinfo {volume} {11}},\ \bibinfo {pages}
  {149}},\ \Eprint {https://arxiv.org/abs/1406.1865} {arXiv:1406.1865 [hep-th]}
  \BibitemShut {NoStop}%
\bibitem [{\citenamefont {Rougemont}\ \emph {et~al.}(2016)\citenamefont
  {Rougemont}, \citenamefont {Critelli},\ and\ \citenamefont
  {Noronha}}]{Rougemont:2015oea}%
  \BibitemOpen
  \bibfield  {author} {\bibinfo {author} {\bibfnamefont {R.}~\bibnamefont
  {Rougemont}}, \bibinfo {author} {\bibfnamefont {R.}~\bibnamefont
  {Critelli}},\ and\ \bibinfo {author} {\bibfnamefont {J.}~\bibnamefont
  {Noronha}},\ }\bibfield  {title} {\bibinfo {title} {{Holographic calculation
  of the QCD crossover temperature in a magnetic field}},\ }\href
  {https://doi.org/10.1103/PhysRevD.93.045013} {\bibfield  {journal} {\bibinfo
  {journal} {Phys. Rev. D}\ }\textbf {\bibinfo {volume} {93}},\ \bibinfo
  {pages} {045013} (\bibinfo {year} {2016})},\ \Eprint
  {https://arxiv.org/abs/1505.07894} {arXiv:1505.07894 [hep-th]} \BibitemShut
  {NoStop}%
\bibitem [{\citenamefont {Karsch}(2002)}]{Karsch:2001vs}%
  \BibitemOpen
  \bibfield  {author} {\bibinfo {author} {\bibfnamefont {F.}~\bibnamefont
  {Karsch}},\ }\bibfield  {title} {\bibinfo {title} {{Lattice results on QCD
  thermodynamics}},\ }\href {https://doi.org/10.1016/S0375-9474(01)01365-3}
  {\bibfield  {journal} {\bibinfo  {journal} {Nucl. Phys. A}\ }\textbf
  {\bibinfo {volume} {698}},\ \bibinfo {pages} {199} (\bibinfo {year}
  {2002})},\ \Eprint {https://arxiv.org/abs/hep-ph/0103314}
  {arXiv:hep-ph/0103314} \BibitemShut {NoStop}%
\bibitem [{\citenamefont {Cherman}\ \emph {et~al.}(2009)\citenamefont
  {Cherman}, \citenamefont {Cohen},\ and\ \citenamefont
  {Werbos}}]{Cherman:2008eh}%
  \BibitemOpen
  \bibfield  {author} {\bibinfo {author} {\bibfnamefont {A.}~\bibnamefont
  {Cherman}}, \bibinfo {author} {\bibfnamefont {T.~D.}\ \bibnamefont {Cohen}},\
  and\ \bibinfo {author} {\bibfnamefont {E.~S.}\ \bibnamefont {Werbos}},\
  }\bibfield  {title} {\bibinfo {title} {{The Chiral condensate in holographic
  models of QCD}},\ }\href {https://doi.org/10.1103/PhysRevC.79.045203}
  {\bibfield  {journal} {\bibinfo  {journal} {Phys. Rev. C}\ }\textbf {\bibinfo
  {volume} {79}},\ \bibinfo {pages} {045203} (\bibinfo {year} {2009})},\
  \Eprint {https://arxiv.org/abs/0804.1096} {arXiv:0804.1096 [hep-ph]}
  \BibitemShut {NoStop}%
\bibitem [{\citenamefont {Navas}\ \emph {et~al.}(2024)\citenamefont {Navas}
  \emph {et~al.}}]{ParticleDataGroup:2024cfk}%
  \BibitemOpen
  \bibfield  {author} {\bibinfo {author} {\bibfnamefont {S.}~\bibnamefont
  {Navas}} \emph {et~al.} (\bibinfo {collaboration} {Particle Data Group}),\
  }\bibfield  {title} {\bibinfo {title} {{Review of particle physics}},\ }\href
  {https://doi.org/10.1103/PhysRevD.110.030001} {\bibfield  {journal} {\bibinfo
   {journal} {Phys. Rev. D}\ }\textbf {\bibinfo {volume} {110}},\ \bibinfo
  {pages} {030001} (\bibinfo {year} {2024})}\BibitemShut {NoStop}%
\bibitem [{\citenamefont {Lepage}\ and\ \citenamefont
  {Brodsky}(1980)}]{Lepage:1980fj}%
  \BibitemOpen
  \bibfield  {author} {\bibinfo {author} {\bibfnamefont {G.~P.}\ \bibnamefont
  {Lepage}}\ and\ \bibinfo {author} {\bibfnamefont {S.~J.}\ \bibnamefont
  {Brodsky}},\ }\bibfield  {title} {\bibinfo {title} {{Exclusive Processes in
  Perturbative Quantum Chromodynamics}},\ }\href
  {https://doi.org/10.1103/PhysRevD.22.2157} {\bibfield  {journal} {\bibinfo
  {journal} {Phys. Rev. D}\ }\textbf {\bibinfo {volume} {22}},\ \bibinfo
  {pages} {2157} (\bibinfo {year} {1980})}\BibitemShut {NoStop}%
\end{thebibliography}%

\end{document}